\documentclass[11pt,a4paper]{article}

\usepackage{xy,amsmath,amssymb,slashed,url,bm,textgreek,upgreek}
\usepackage[table]{xcolor}
\usepackage{bbm,array,amsfonts,wrapfig,lscape,float,mathtools,multirow,longtable}
\usepackage{graphicx}
\usepackage{scalerel}
\usepackage{epstopdf}
\usepackage{comment}
\usepackage{braket}
\usepackage{tikz}
\usepackage{booktabs}
\usepackage{tikz-cd}
\usepackage[safe]{tipa}
\usepackage{ulem}
\usepackage{stmaryrd}
\usepackage{quiver}
\usepackage{mathalpha}
\usepackage{tensor}

\usepackage{amsthm}
\usepackage{hyperref}
\usepackage{enumitem}
\usepackage{mathtools}
\usepackage{tabularx}
\usepackage{float}
\usepackage{quiver}
\usetikzlibrary{arrows.meta, positioning,shapes}

\numberwithin{equation}{subsection}

\usepackage{newtxtext,newtxmath}
\usepackage{xparse}

\NewDocumentCommand{\dslash}{s}{%
  \IfBooleanTF{#1}
    {\big/\mkern-7mu\big/}
    {/\mkern-6mu/}%
}

\font\teneurm=eurm10 \font\seveneurm=eurm7  \font\fiveeurm=eurm5
\newfam\eurmfam
\textfont\eurmfam=\teneurm \scriptfont\eurmfam=\seveneurm
\scriptscriptfont\eurmfam=\fiveeurm

\font\tencmmib=cmmib10 \skewchar\tencmmib='177
\font\sevencmmib=cmmib7 \skewchar\sevencmmib='177
\font\fivecmmib=cmmib5 \skewchar\fivecmmib='177

\newcommand{\G}{\mathcal{G}}
\newcommand{\Z}{\mathbb{Z}}

\newcommand{\R}{\mathbb{R}}

\newcommand{\X}{\mathcal{X}}
\newcommand{\Y}{\mathcal{Y}}
\newcommand{\T}{\mathcal{T}}

\newcommand{\Bnab}[1]{\mathbf{B}^{#1}_{\nabla}U(1)}

\newcommand{\Map}{\mathrm{Map}}

\newcommand{\Dd}{\mathcal{D}}

\newcommand{\Aut}{\mathrm{Aut}}

\newcommand{\B}{\mathbf{B}}

\newcommand{\Disc}{\mathrm{Dsc}}
\newcommand{\Shp}{\mathrm{Shp}}

\newcommand{\Grpd}{\mathrm{Grpd}}
\newcommand{\Grp}{\mathrm{Grp}}

\newcommand{\Fun}{\mathrm{Fun}}

\newcommand{\ev}{\mathrm{ev}}
\newcommand{\const}{\mathrm{const}}
\newcommand{\cofib}{\mathrm{cofib}}
\newcommand{\fib}{\mathrm{fib}}
\newcommand{\Mag}{\mathrm{Mag}}

\newcommand{\Hom}{\mathrm{Hom}}
\newcommand{\coker}{\mathrm{coker}}

\newcommand{\CartSp}{\mathrm{CartSp}}

\newcommand{\Ext}{\mathrm{Ext}}
\newcommand{\DK}{\mathrm{DK}}

\newcommand{\Cinf}{C^\infty}

\allowdisplaybreaks

\newcommand{\shape}{
  \raisebox{1pt}{\rm\normalfont\textesh}
}
\newcommand{\smallshape}{
  \raisebox{1pt}{\rm\scriptsize\textesh}
}
\newcommand{\corho}{\text{\scalebox{-1}[1]{$\rho$}}}

\tikzset{
  no line/.style={draw=none,
    commutative diagrams/every label/.append style={/tikz/auto=false}}}

\theoremstyle{definition}
\newtheorem{theorem}{Theorem}[section]
\newtheorem{proposition}[theorem]{Proposition}
\newtheorem{lemma}[theorem]{Lemma}
\newtheorem{corollary}[theorem]{Corollary}
\newtheorem{definition}[theorem]{Definition}
\newtheorem{remark}[theorem]{Remark}
\newtheorem{example}[theorem]{Example}

\newtheorem{hypothesis}[theorem]{Hypothesis}
\newtheorem*{theorem*}{Theorem}

\newlist{remarkparts}{enumerate}{1}
\setlist[remarkparts,1]{
    label=\textup{(\alph*)}, 
    ref=\theremark(\alph*),  
    leftmargin=*,            
    wide                     
}

\providecommand{\HZ}{H\mathbb{Z}}
\providecommand{\Zt}{\widetilde{\mathbb{Z}}}
\providecommand{\iHom}{\underline{\mathrm{Hom}}}
\providecommand{\Hres}{\mathrm{Hom}^{\mathrm{res}}}
\providecommand{\RHom}{\mathrm{RHom}}
\providecommand{\iRHom}{\underline{\mathrm{RHom}}}
\providecommand{\evt}{\widetilde{\mathrm{ev}}}
\providecommand{\Ghat}{\widehat{\mathcal{G}}}
\providecommand{\UU}{\mathbb{U}}
\providecommand{\UUf}{\mathbb{U}^{\flat}}
\providecommand{\Sdual}{\mathcal{S}^{\vee}}
\newcommand{\Ss}{\mathcal{S}}
\newcommand{\Kk}{\mathcal{K}}
\newcommand{\Nn}{\mathcal{N}}
\newtheorem{conjecture}[theorem]{Conjecture}
\providecommand{\Pic}{\mathrm{Pic}}
\providecommand{\Rep}{\mathrm{Rep}}
\providecommand{\Mod}{\mathrm{Mod}}

\title{
\fontsize{18pt}{20pt}\selectfont\bfseries
Gauging Magnetic Higher-Form Symmetries as Homotopy Limits}

\author[a]{Alonso Perez-Lona}

\affiliation[a]{Max Planck Institute for Mathematics in the Sciences, Inselstraße 22, 04103 Leipzig, Germany}

\emailAdd{perezlona@mis.mpg.de}

\abstract{
We extend our higher-geometric framework for magnetic higher-form symmetries of pre-quantum stacky $\sigma$-models to their gauging, where magnetic symmetries dualize charges against a moduli stack of topological field theories (TFT's). Op-dually to electric gauging as a homotopy quotient, magnetic gauging is a homotopy limit: gauged fields carry a trivialization of the coupled TFT's, constraining topological sectors and introducing new fields without ad hoc Lagrange multipliers. On connected charges, backgrounds are flat whenever the loop object of the target is. Spacetime-dependent backgrounds thus require non-connected charges, such as differential charges, admitting flat and continuous gaugings, the flat one reducing to discrete charges when the dual is discrete. For $H\mathbb{Z}$-linear targets, we prove a duality theorem realizing dual, or quantum, symmetries geometrically: magnetic gauging produces a dual electric symmetry, global in all computed cases, whose gauging recovers a selected sector, and it undoes a flat electric gauging precisely when non-degenerate on the charges. For higher Pontryagin magnetic symmetries, flat-mode gauging (e.g.\ constant $\theta$-angles) is controlled by the truncated Hurewicz map on resolved duals, recovering the invertible dual symmetry $\mathrm{Pic}(\mathrm{Rep}\,G)$ of two-dimensional $G$ gauge theory and reproducing modified topological sectors as the shape of the gauged fields, including higher gauge fields for $\mathbb{R}$-extensions. Iterating these gaugings along the Postnikov tower assembles the duals into non-split higher groups, undoing flat electric gaugings by $(d-1)$-truncated higher groups with abelian $\pi_0$. On differential charges, backgrounds are smooth $\theta$-angles, whose flat and continuous gaugings make a top-degree Chern--Weil current exact and zero, respectively. Physical applications are developed in upcoming work.
}

\begin{document}
\tikzset{Rightarrow/.style={double equal sign distance,>={Implies},->},
triple/.style={-,preaction={draw,Rightarrow}},
quadruple/.style={preaction={draw,Rightarrow,shorten >=0pt},shorten >=1pt,-,double,double
distance=0.2pt}}

\maketitle

\section{Introduction}\label{sec:intro}

In our previous work \cite{Perez-Lona:2025xxm}, invertible \textit{electric} higher-form global symmetries of field theories admitting a pre-quantum description as $\sigma$-models with stacky target $\X$ were realized as higher automorphism bundles, and their gauging as the homotopy quotient $\X\dslash\G$. Then, in \cite{PerezLona:magnetic}, we extended this framework to capture \textit{magnetic} global symmetries. There, the magnetic, or topological, charges of $\X$-valued fields were encoded by the shape $\shape\X$ of the target space $\X$, an $\infty$-groupoid equipped with the discrete topology. Maps of charges $\corho:\shape\X\to\mathsf{Y}$ into discrete pointed objects, called \textit{magnetic co-symmetries}, were observed to be \textit{op}-dual to electric symmetries in the sense of the adjunction $\shape\dashv\flat$ \cite[Section 2.2]{PerezLona:magnetic}. Magnetic symmetry backgrounds were then obtained as the \textit{hom}-duals to these charges against a choice of moduli stack $\T$ of topological field theories (TFT's), together with a reference object $t:\T_0\to\T$ of trivial theories \cite[Definition 3.3]{PerezLona:magnetic}. For higher Pontryagin magnetic symmetries, which dualize the charges against $U(1)$ phases, $\T$ is the stack $\Bnab{d}$ of bundle $(d-1)$-gerbes with connection, which physically encodes bulk topological local Lagrangians.

In the present article, continuing \cite{PerezLona:magnetic}, we extend this framework to the gauging of magnetic symmetries. Our guiding question, anticipated in \cite[Section 2.2]{PerezLona:magnetic}, is how the op-duality between electric symmetries and magnetic co-symmetries appears at the level of their gaugings. A first observation is that electric gauging is a homotopy \textit{colimit}. Another clue is that gauging a discrete abelian global symmetry yields a dual, or quantum, global symmetry, whose gauging returns the original theory \cite[Section 3]{Gaiotto:2014kfa}. Combining these two observations suggests that an op-dual magnetic gauging should be a homotopy \textit{limit}, and that it should undo electric gauging in the same sense. We show that both expectations hold, the second for $\HZ$-linear targets and \textit{flat} electric gaugings, exactly for magnetic symmetries that pair in a non-degenerate way with the charges. The hypotheses we place on $\T$ and on the symmetries are motivated by physical requirements on the gauged theory, such as a global dual symmetry made of characters, couplings linear in the background and composable $\theta$-angles (Remark~\ref{rmk:why-HZ}).

An important consistency check concerning the effects of magnetic gauging is their relation to topological sectors, where several known observations from the physics literature should be recovered. Restricting the sum over topological sectors is traditionally implemented by coupling to Lagrange multiplier fields \cite[Section 2]{Seiberg:2010qd} (see also \cite[Section 4]{Freed:2017rlk}), and is linked to higher groups in modified instanton sums \cite{Tanizaki:2019rbk}. The authors of \cite[Sections 2.1 and 2.2]{Heidenreich:2020pkc} show that gauging a Chern--Weil global symmetry makes the associated current exact, so its closed-manifold integrals vanish and no sectors of nonzero charge remain. Since Chern--Weil currents are the curvatures of differential refinements of characteristic classes and their backgrounds are $\theta$-angles, these are concrete instances of magnetic symmetries (Remark~\ref{rmk:chern-weil-currents}). A second observation is that gauging such a $U(1)$ symmetry admits two inequivalent variants, compared at the level of Lagrangians in \cite[Appendix A]{Dierigl:2026sok}: the \textit{flat} gauging sums only over flat backgrounds \cite[Reference 18]{Antinucci:2024zjp} (see also \cite[Section 1]{Antinucci:2026rsw}), such as constant $\theta$-angles \cite[Footnote 6]{Antinucci:2026wii}, whereas the \textit{full} gauging also sums over spacetime-dependent backgrounds with nonzero field strength. Finally, at the purely topological level, the main construction of \cite[Section 3.1]{Dierigl:2026sok} implements these constraints by replacing the classifying space of the gauge group with the homotopy fiber $Q$ of the corresponding characteristic class. Any general formulation of magnetic gauging should therefore reproduce both the distinction between flat and full gauging and the resulting topological constraints, including the homotopy fiber $Q$, within a single mechanism.

These approaches leave five points open, which also motivate our construction. First, the constraints are imposed theory by theory, through Lagrange multipliers chosen for each case. The article \cite[Section 2]{Seiberg:2010qd} discusses examples rather than a general theory, and as noted in \cite[Appendix A]{Dierigl:2026sok}, imposing the constraint through a Lagrange multiplier requires fixing the spacetime dimension and a Lagrangian. Second, gauge fields are coupled to currents through differential forms that exist only locally \cite[Section 2.1]{Heidenreich:2020pkc}, an imprecision also noted for connection forms in \cite[Footnote 4]{Freed:2017rlk}. The symmetry being gauged is not always sharply defined either, and the authors of \cite[Sections 2.2 and 8]{Heidenreich:2020pkc} call the notion of a $(-1)$-form global symmetry tenuous and ask for a sharper definition of it. At the level of quantum theories, a parameter space is regarded in \cite[Definition 1.1]{Antinucci:2026wii} as a $(-1)$-form symmetry, with theories carrying this symmetry defined as families of theories over it. For $\theta$ in the massless Schwinger model, the classical family is parameterized by the circle of its values \cite[Section 3.2]{Antinucci:2026wii}. Third, the choice between flat and full gauging is made outside the construction, as a choice of Lagrange multiplier \cite[Appendices A.1 and A.2]{Dierigl:2026sok}. Fourth, the homotopy fiber $Q$ is a topological space, while the argued effect of the constraint on the local dynamics goes beyond topology \cite[Section 1]{Dierigl:2026sok}. For the constraint that the first Chern class of a $U(1)$ gauge field vanishes, $Q$ is a point, although the theory still contains topologically trivial gauge fields that need not be flat \cite[Section 3.2]{Dierigl:2026sok}. In \cite[Section 3.2 and Appendix A.1, Footnote 24]{Dierigl:2026sok}, these are related to gauge fields with gauge group $\R$, whose gauge transformations are only small ones. Fifth, a general procedure for gauging magnetic, or solitonic, symmetries is left open in \cite[Section 6.1]{Chen:2023czk}.

We address these points by a single construction within the framework of \cite{PerezLona:magnetic}, working in the cohesive $\infty$-topos $\textbf{H}$ of smooth $\infty$-groupoids for any pointed moduli stack $\T$ of TFT's ($\T_0=*$). Briefly, recall that on discrete charges $\mathsf{Y}$, a magnetic symmetry is a map $i:\Ss\to[\mathsf{Y},\T]_*$, paired with a co-symmetry $\corho:\shape\X\to\mathsf{Y}$, or equivalently $\widehat{\corho}=\corho\circ\eta^{\smallshape}_{\X}:\X\to\mathsf{Y}$ via the unit $\eta^{\smallshape}_{\X}:\X\to\shape\X$ sending a field to its topological charges. To accommodate spacetime-dependent backgrounds, we extend this setup to \textit{continuous refinements} $\Y$ of the charges, such as differential charges, with a refined co-symmetry $\widehat{\corho}:\X\to\Y$ and structure map $i:\Ss\to[\Y,\T]_*$ (Section~\ref{ssec:refined-charges}). The symmetry determines a map $e:\Y\to \Dd$, the \textit{magnetic map}, into a stack $\Dd$ dual to $\Ss$. In general, $\Dd=[\Ss,\T]_*$ (Definition~\ref{def:pointed-kernel}), and for $\HZ$-linear targets $\Dd$ is the $\HZ$-linear dual $\Sdual$ of $\Ss$ (Section~\ref{sec:linear-gauging}). Let $q:=e\circ\widehat{\corho}:\X\to\Dd$. The \textit{gauged fields} are then the homotopy pullback (Definition~\ref{def:gauged-fields} and Lemma~\ref{lem:pasting})
\begin{equation}\label{eq:intro-magnetic-gauging}
    \begin{tikzcd}
    	{\X^{\Ss}} & {*} \\
    	{\X} & {\Dd}
    	\arrow[from=1-1, to=1-2]
    	\arrow[from=1-1, to=2-1]
    	\arrow[from=1-2, to=2-2]
    	\arrow["q"', from=2-1, to=2-2]
    \end{tikzcd}.
\end{equation}
Equivalently, $\X^{\Ss}$ is the pullback of $\widehat{\corho}$ along the \textit{magnetic kernel} $\Kk:=\fib(e)$, the charges on which every background of $\Ss$ produces a trivial theory. A field valued in $\X^{\Ss}$ is an $\X$-valued field $f$ together with a homotopy from $q\circ f$ to the basepoint, that is, a trivialization of the theories that the backgrounds of $\Ss$ produce from the charges of $f$. Gauging thus has two effects. Fields whose charges lie outside $\Kk$ admit no trivialization, so the charges are constrained, and the trivializations form the fibers of $\X^{\Ss}\to\X$, which can carry new fields. In particular, for the flat gauging of a Chern--Weil $\theta$-angle, the new field is the $\R$-valued higher connection that makes the current exact (Remark~\ref{rmk:chern-weil-currents}). The Lagrangian approach of \cite[Appendix A.2]{Dierigl:2026sok} instead adds by hand a differential cochain with this role, in its full gauging.

In summary, our main results are as follows:
\begin{itemize}[nosep]
    \item \textbf{magnetic gauging as a homotopy limit} \eqref{eq:intro-magnetic-gauging}, which universally trivializes the coupled TFT's (Proposition~\ref{prop:trivialization}),
    \item \textbf{a flatness result} (Proposition~\ref{prop:connected-charges-flat}): backgrounds on connected charges are flat whenever $\Omega\T$ is flat, showing that non-flat backgrounds require non-connected charges, such as differential charges, on which gauging is either flat or continuous (Definition~\ref{def:flat-continuous}),
    \item \textbf{a duality theorem} for $\HZ$-linear targets (Theorem~\ref{thm:duality}), physically a geometric incarnation of dual or quantum symmetries: magnetic gauging yields a dual electric symmetry $\Ghat$, global in every computed example (Remark~\ref{rmk:dual-flat}), whose gauging returns the selected sector of the fields, and it undoes, or \textit{un-gauges}, a flat electric gauging exactly when the magnetic symmetry is non-degenerate on the charges,
    \item \textbf{a Hurewicz criterion} for $\T=\Bnab{d}$ (Theorem~\ref{thm:hurewicz}): in the flat mode, the magnetic map of the symmetry dual to the homology of the charges in low degrees is the truncated Hurewicz map on resolved duals (Proposition~\ref{prop:resolved-duals}), so that the magnetic kernel $\Kk$ is trivial precisely when the Hurewicz map is an isomorphism in these degrees, recovering in two dimensions the invertible part $\Pic(\Rep G)$ of the dual symmetry of $G$ gauge theory (Corollary~\ref{cor:hurewicz-BG} and Remark~\ref{rmk:pic-rep}),
    \item \textbf{successive magnetic gaugings} (Proposition~\ref{prop:iterated-gauging}): gauging one homotopy group of connected $d$-truncated charges $\mathsf{Y}$ at a time assembles the dual electric symmetries into a higher group with the extension data of $\mathsf{Y}$, undoing the electric gauging by any flat higher group $\mathsf{H}$ with $d$-truncated delooping $\B\mathsf{H}$, abelian $\pi_0\mathsf{H}$ and finitely generated homotopy groups,
    \item \textbf{constant versus smooth $\theta$} (Theorem~\ref{thm:theta}): the flat and the continuous gauging of the $\theta$-angle of a Chern--Weil current of top degree, for possibly nonabelian gauge fields \cite{FSS12}, are the homotopy fibers of the integral and of the differential class, which make the current exact and zero, respectively.
\end{itemize}
Together, these results address the five open points raised above. The homotopy limit provides a single construction for all targets and symmetries (first and fifth points), with the choice between flat and continuous gauging built directly into it (third point), and with flat gauging on refined charges reducing to the flat mode whenever the dual is discrete (Proposition~\ref{prop:flat-refined}). On differential charges in dimensions $d\ge2$, the backgrounds are computed rather than postulated, turning out to be precisely the \textit{smooth $\theta$-angles} (Proposition~\ref{prop:differential-backgrounds}), which addresses the second point. Addressing the fourth point, in the flat mode the space $Q$ of \cite{Dierigl:2026sok} is recovered as the shape of the gauged fields, which themselves can be \textit{higher gauge fields for extensions by $\R$} (Proposition~\ref{prop:modified-sectors} and Example~\ref{ex:c1-extensions}).

Further consequences follow from this analysis. For Chern--Weil currents in general, the flat and continuous gaugings can share the same shape, meaning the same underlying topological data, while producing different gauged fields (Example~\ref{ex:maxwell-two-gaugings}). In a more specialized setting, gauging the constant $\theta$-angle of four-dimensional gauge theory through the underlying gerbe yields String 2-connections (Proposition~\ref{prop:theta-gerbe} and Remark~\ref{rmk:string-connections}). Moreover, for $\T=\Bnab{d}$ and a discrete group $\mathsf{H}$ with finitely generated homotopy groups, the flat electric gaugings by $\mathsf{H}$ that a single $\HZ$-linear magnetic symmetry un-gauges are precisely those for which $\B\mathsf{H}$ underlies a connective, $d$-truncated $\HZ$-module (Theorem~\ref{thm:duality}(4) and Proposition~\ref{prop:ungauging-pontryagin}), whereas iterating the gauging drops this module condition (Proposition~\ref{prop:iterated-gauging}).

Some clarifying comments on two terms that carry more than one meaning in this article are in order. The first is \textit{dual}. Besides the \textit{op}-duality and the \textit{hom}-duality introduced in \cite{PerezLona:magnetic}, gauging uses the hom-duality a second time in a more refined way, namely $\HZ$-linearly: the dual $\Sdual$ of a magnetic symmetry $\Ss$ is its dual against $\T$ \textit{as an $\HZ$-module}, computed either derived or on a resolution (Definitions~\ref{def:derived-dual} and~\ref{def:resolved-dual}). Its loop object is the dual electric symmetry $\Ghat$, the quantum symmetry of the gauged theory. The second term that needs some disambiguation is \textit{flat}. An object $\mathcal{A}$ of $\textbf{H}$ is flat if the counit $\epsilon^\flat_{\mathcal{A}}:\flat\mathcal{A}\to\mathcal{A}$ is an equivalence, that is, if $\mathcal{A}$ is discrete. A background is flat if it is valued in a flat object. The \textit{flat gauging} of \cite{Antinucci:2024zjp,Dierigl:2026sok} is made precise in Definition~\ref{def:flat-continuous}, whereas the \textit{flat mode} refers to discrete charges as opposed to refined ones. See Table~\ref{tab:modes} for a condensed presentation.

Let us also clarify the scope of the present article. As in \cite{PerezLona:magnetic}, we work pre-quantum, and here we gauge only invertible symmetries. On connected charges, non-invertible symmetries require relative maps or categorical targets, and un-gauging the electric gauging by a higher group with a nonzero Postnikov class \textit{in a single step} requires dualizing objects that are not $\HZ$-modules (Section~\ref{ssec:invertible-boundary}). Moreover, we un-gauge only flat electric gaugings, while recovering all fields after a magnetic gauging, rather than only the selected sector, requires electric gaugings of degree $-1$ (Section~\ref{ssec:stabilization}). We leave these directions to future work, together with non-effective magnetic symmetries and their relation to decomposition (but see Example~\ref{ex:trivially-coacting-gauging} for this last point).

The structure of the present article is as follows. In Section~\ref{sec:gauging}, we review the setup of \cite{PerezLona:magnetic}, distinguish the flat and continuous modes, prove the flatness result, introduce refined charges, and construct magnetic gauging together with its flat and continuous variants for a general moduli stack of TFT's. In Section~\ref{sec:linear-gauging}, we specialize to $\HZ$-linear targets. There, we introduce the derived and the resolved duals and the linear magnetic kernel, compare flat gauging on refined charges with the flat mode, and prove the duality theorem and its corollaries. In Section~\ref{sec:pontryagin-gauging}, we specialize further to higher Pontryagin magnetic symmetries. We compute their duals and magnetic un-gaugings, gauge in the flat mode, where we prove the Hurewicz criterion, compare with modified topological sectors and iterate these gaugings along Postnikov towers, and then gauge on differential charges. Section~\ref{sec:beyond} examines the limitations of invertible $\HZ$-linear gauging, traces sector selection to electric $(-1)$-form symmetries, and collects open questions. Appendix~\ref{app:dk} records Dold--Kan conventions and the Hom-sheaf computations behind Sections~\ref{sec:linear-gauging} and~\ref{sec:pontryagin-gauging}.

\paragraph{Notation.} As in \cite{PerezLona:magnetic}, we work in the cohesive $\infty$-topos
\begin{equation}
    \textbf{H}:= \mathrm{Sh}\left(\mathrm{CartSp},\infty\mathrm{Grpd}\right)
\end{equation}
of smooth $\infty$-groupoids, with shape, flat and sharp modalities $\shape\dashv\flat\dashv\sharp$. Discrete objects are those in the essential image of the functor
\begin{equation}
    \Disc:\infty\Grpd\longrightarrow\textbf{H}
\end{equation}
that equips an $\infty$-groupoid with the discrete topology. It is fully faithful, and it preserves limits, since it is right adjoint to the functor $\Shp$ with $\shape=\Disc\circ\Shp$ \cite[Definition 4.3.1]{Sati_Schreiber_2026}. We write $\mathsf{X}$ for discrete objects and $\X$ for general objects of $\textbf{H}$. An object $\mathcal{A}$ is \textit{$\shape$-contractible} if $\shape\mathcal{A}\cong*$, and \textit{contractible} if $\mathcal{A}\cong*$. Connectivity of morphisms follows the classical convention: $f$ is $n$-connected if its homotopy fibers are $(n-1)$-connected.

The magnetic map $e$ is written $\ev_{\Ss}$ in general, and $\evt_{\Ss}$ for the linear magnetic map under Hypothesis~\ref{hyp:linear-target}, with $\Sdual$ the derived or the resolved dual as specified. Then $\Kk=\fib(\evt_{\Ss})$ and $\Ghat=\Omega\Sdual$.

\section{Gauging magnetic symmetries}\label{sec:gauging}

In this section, we extend the framework of \cite{PerezLona:magnetic} to define the gauging of magnetic symmetries for a general moduli stack of TFT's. As in \cite[Section 3.2]{PerezLona:magnetic}, throughout the section $\T$ is a $d$-truncated object of $\textbf{H}$ with a reference object $t:\T_0\to\T$, and we assume no monoidal structure on $\T$. Our emphasis is on the parallel between the electric and the magnetic side of the op-duality. In Section~\ref{ssec:framework-so-far}, we provide a streamlined summary of the framework of \cite{PerezLona:magnetic}, and in Section~\ref{ssec:modes} we distinguish between the flat and continuous modes of electric gauging. Section~\ref{ssec:flatness} proves that connected charges admit only flat magnetic symmetry backgrounds once $\Omega\T$ is flat, raising the question of how to obtain non-flat backgrounds that couple to field strengths. We answer this in Section~\ref{ssec:refined-charges} by refining the magnetic charges themselves. Section~\ref{ssec:homotopy-limit} then defines magnetic gauging as a homotopy limit that trivializes the coupled TFT's, and introduces its flat and continuous variants. Finally, Section~\ref{ssec:resolutions} explains why duals of flat magnetic symmetries with free factors $\flat U(1)$ must be computed on resolutions, leading into the $\HZ$-linear setting of Section~\ref{sec:linear-gauging}.

\subsection{Review of electric symmetries, magnetic co-symmetries and backgrounds}\label{ssec:framework-so-far}
We recall the parts of the framework of \cite{Perez-Lona:2025xxm,PerezLona:magnetic} that we use. Let us begin with the fields and their electric symmetries. A $\sigma$-model on a smooth manifold $\Sigma$ with target $\X\in\mathrm{ob}\,\textbf{H}$ has fields
\begin{equation}\label{eq:fields}
    \textbf{Fields}(\Sigma,\X):=[\Sigma,\X].
\end{equation}
Here and below, $[-,-]$ is the internal hom of $\textbf{H}$, so that the fields again form a smooth $\infty$-groupoid, a higher stack whose $U$-points, for $U\in\mathrm{ob}\,\CartSp$, are the maps $U\times\Sigma\to\X$. A frequent example is $\X=\B_\nabla G$, the moduli stack of principal $G$-bundles with connection, physically encoding $G$ gauge fields. The higher-form \textit{electric global} symmetries are defined as locally constant maps into the \textit{flat} higher automorphism group,
\begin{equation}\label{eq:electric-symmetries}
    \mathbf{Sym}_e(\Sigma,\X):=[\Sigma,\flat\Aut(\X)],
\end{equation}
which act on the fields through the evaluation map $\flat\Aut(\X)\times\X\to\X$. A homomorphism of discrete group objects $\rho:\mathsf{G}\to\flat\Aut(\X)$ defines a global electric $\mathsf{G}$-symmetry. This morphism deloops to $\B\mathsf{G}\to\B\flat\Aut(\X)\cong\flat\B\Aut(\X)$, and in particular the backgrounds of the $\mathsf{G}$-symmetry are maps $\Sigma\to\B\mathsf{G}$. More generally, an action of a group object $\G$ on $\X$, discrete or not, is a homomorphism $\G\to\Aut(\X)$, which need not factor through $\flat\Aut(\X)$. Such an action is an electric \textit{local} symmetry, not necessarily \textit{global}. Gauging this action amounts to computing the \textit{homotopy quotient} $\X\dslash\G$, which fits into the fiber sequence of stacks
\begin{equation}\label{eq:electric-gauging}
    \X\longrightarrow\X\dslash\G\longrightarrow\B\G,
\end{equation}
exhibiting $\X$ as the total space of a principal $\G$-bundle with base space $\X\dslash\G$. Electric gauging, therefore, is an example of a \textit{homotopy colimit}.

Now, we turn to the magnetic side. The magnetic, or topological, charges of $\X$-valued fields are the maps into the shape $\shape \X$ of the target $\X$,
\begin{equation}\label{eq:magnetic-charges}
    \textbf{MCh}(\Sigma,\X):=[\Sigma,\shape\X].
\end{equation}
The magnetic charge stack can be obtained from the field stack by composing with the $\shape$-unit $\eta^{\smallshape}_{\X}:\X\to\shape\X$. This stack encodes the underlying topological content of the fields. Indeed, since $\Sigma$ is a manifold, we have an equivalence of stacks $\textbf{MCh}(\Sigma,\X)\cong\shape\,\textbf{Fields}(\Sigma,\X)$ \cite[Proposition 2.5]{PerezLona:magnetic} (cf.\ \cite[Proposition 4.3]{Sati:2026scd}). Motivated by the physical duality relation between electric and magnetic symmetries, for a chosen basepoint $x:*\to\X$ a \textit{magnetic co-symmetry} is defined as a map of discrete pointed objects
\begin{equation}\label{eq:co-symmetry}
    \corho:(\shape\X,\mathsf{x})\longrightarrow(\mathsf{Y},\mathsf{y}),\qquad \mathsf{x}:=\eta^{\smallshape}_{\X}\circ x.
\end{equation}
Since every object of $\textbf{H}$ is a co-monoid through its diagonal, $\corho$ encodes a \textit{co-action} of $\mathsf{Y}$ on $\X$.

Electric symmetries and magnetic co-symmetries are therefore \textit{op-dual}: they are controlled by the two halves of the adjunction $\shape\dashv\flat$. Concretely, $\flat\Aut(\X)$ is \textit{terminal} among discrete \textit{actions} on $\X$ \cite[Remark 2.3]{PerezLona:magnetic}. Conversely, on the magnetic side, for $\mathsf{Y}$ discrete, there is an equivalence
\begin{equation}
    \textbf{H}_{*/}(\X,\mathsf{Y})\cong\textbf{H}_{*/}(\shape\X,\mathsf{Y}),
\end{equation}
so $\shape\X$ is \textit{initial} among \textit{discrete co-actions} on $\X$. A global electric symmetry is thus a map \textit{into} the terminal discrete action, and a magnetic co-symmetry a map \textit{out of} the initial discrete co-action.

For a $d$-dimensional theory on $\Sigma$, magnetic symmetries are then obtained by a second dualization, namely by \textit{hom-dualizing} charges against a $d$-truncated moduli stack $\T$ of TFT's in dimension $d$, equipped with a reference object $t:\T_0\to\T$. The reference object is the class of TFT's that we regard as trivial on some physical grounds. Now, both the op- and hom-dualities are contravariant, so the two reversals of variance cancel and magnetic symmetries, like electric ones, are classified by maps into a universal object \cite[Remark 3.5]{PerezLona:magnetic}. The \textit{stack of magnetic symmetry backgrounds} of $\X$ is \cite[Definition 3.3]{PerezLona:magnetic}
\begin{equation}\label{eq:mag}
    \Mag_{(\T,\T_0)}(\X,\mathsf{x}):=[\shape\X,\T]_{\T_0},
\end{equation}
the maps from charges to theories that restrict to $\T_0$-theories at the basepoint $\mathsf{x}$. A background $\Sigma\to\Mag_{(\T,\T_0)}(\X)$ acts on the $\sigma$-model by stacking with the TFT obtained from the canonical evaluation $\shape \X \times \Mag_{(\T,\T_0)}(\X)\to \T$ of charges against backgrounds. On global points, a map $a:\shape\X\to\T$ is a $\T$-valued $\infty$-local system on $\X$. Since morphisms of magnetic charges are large gauge transformations \cite[Remark 3.6]{PerezLona:magnetic},\footnote{In the sense of op.\ cit., these are the gauge transformations that survive passing to shape. They differ from the gauge transformations that do not vanish at infinity, which give the asymptotic symmetries of gauge theories. The article \cite[Footnotes 27 and 55]{Brennan:2026agt} distinguishes the two uses of the term.} magnetic symmetry backgrounds can equivalently be read as $\T$-valued \textit{representations} of large gauge transformations, which for $\T=\Bnab{d}$ are higher one-dimensional representations.

A co-symmetry $\corho$ induces a map of background stacks
\begin{equation}
    [\corho,\T]_{\T_0}:[\mathsf{Y},\T]_{\T_0}\longrightarrow\Mag_{(\T,\T_0)}(\X),
\end{equation}
whose \textit{kernel} relative to the trivial theories $\T_0$ is $[\cofib(\corho),\T]_{\T_0}$, classifying the $\mathsf{Y}$-symmetry backgrounds that act trivially on the $\sigma$-model \cite[Example 3.10]{PerezLona:magnetic}. More generally, dropping the requirement that the symmetry arise from a co-symmetry or act effectively, a \textit{magnetic global symmetry}, or \textit{magnetic symmetry} for short, is any map $\Ss\to\Mag_{(\T,\T_0)}(\X)$ \cite[Definition 3.3 and Remark 3.4(e)]{PerezLona:magnetic}. Following \cite[Section 3.1 and Remark 3.5(ii)]{PerezLona:magnetic}, we call $\Ss$ a \textit{magnetic $k$-form symmetry} when its only nonzero homotopy sheaf is $\pi_{k+1}\Ss$, so that for $\Ss=\B^{k+1}\Disc A$, for instance, its backgrounds on $\Sigma$ are classes in $H^{k+1}(\Sigma;A)$.

From here on, we take $\T_0=*$ and write $\Mag_\T(\X):=[\shape\X,\T]_*$, omitting the basepoint when it is clear. This suffices for theories on closed manifolds \cite[Remark 3.4(b)]{PerezLona:magnetic}, and for a group object $\T$ a general $\T_0$ only adds the factor $\T_0$, independent of the charges, since translation by constant maps gives $[\Y,\T]_{\T_0}\cong\T_0\times[\Y,\T]_*$. For targets that are not group objects, a reference object meeting several components of $\T$ need not split off as a factor, and Section~\ref{ssec:invertible-boundary} explains why non-invertible symmetries require one. Concretely, for pointed objects $\Y$ and $\T$, the pointed internal hom $[\Y,\T]_*$ has as $U$-points the pointed maps $U_+\wedge\Y\to\T$, where $U_+:=U\sqcup*$ is $U$ with a basepoint $*$ adjoined and the smash product is the colimit
\begin{equation}\label{eq:smash}
\mathcal{A}\wedge\Y:=\cofib\left(\mathcal{A}\vee\Y\longrightarrow\mathcal{A}\times\Y\right),\qquad \mathcal{A}\vee\Y:=\mathcal{A}\sqcup_*\Y.
\end{equation}

Higher Pontryagin magnetic symmetries act by stacking with bulk topological theories determined by local Lagrangian densities. For $d\ge1$, their dualizing target is the moduli stack of bundle $(d-1)$-gerbes with connection, pointed at the trivial gerbe with zero connection,
\begin{equation}\label{eq:pontryagin-target}
    \T=\Bnab{d}=\DK_{d+1}(A_d),\qquad A_d=\left[\Z\hookrightarrow\R\xrightarrow{d}\Omega^1\to\cdots\to\Omega^d\right],
\end{equation}
in the \textit{additive} Deligne presentation, with $A_d$ in cochain degrees $0,\dots,d+1$ (see Appendix~\ref{app:dk-conventions}). Its homotopy sheaves are $\pi_d\cong\Disc(U(1))$, $\pi_0\cong\Omega^{d+1}_{\mathrm{cl}}$, and zero otherwise \cite[Lemma 4.9]{PerezLona:magnetic}. Crucially, its loop objects are flat \cite[Remark 4.10]{PerezLona:magnetic}:
\begin{equation}\label{eq:pontryagin-loops}
    \Omega^k\Bnab{d}\cong\flat\B^{d-k}U(1),\qquad 1\le k\le d.
\end{equation}

In what follows, we will use two structural results of \cite{PerezLona:magnetic}. The first, called the \textit{fibration theorem} in op.\ cit., relates magnetic symmetries before and after electric gauging.
\begin{theorem*}[{Fibration theorem \cite[Theorem 3.15]{PerezLona:magnetic}}]
Let a group object $\mathcal{H}$ of $\textbf{H}$ act on a pointed object $(\X,x)$, let $\mathsf{H}:=\shape\mathcal{H}$ be the discrete group object defined by the shape of $\mathcal{H}$, and let $\T$ be a grouplike $E_\infty$-object of $\textbf{H}$, not necessarily $d$-truncated. Write $\bar x$ for the induced point of $\shape(\X\dslash\mathcal{H})$. Then:
\begin{enumerate}[label=(\roman*),nosep]
    \item $\shape(\X\dslash\mathcal{H})\cong(\shape\X)\dslash\mathsf{H}$ and $[\shape(\X\dslash\mathcal{H}),\T]\cong[\shape\X,\T]^{h\mathsf{H}}$.
    \item With $[\shape\X,\T]_{\mathrm{red}}:=\cofib(\T\xrightarrow{\const}[\shape\X,\T])$ formed $\mathsf{H}$-equivariantly in $\Fun(\B\mathsf{H},\Grp_{E_\infty}(\textbf{H}))$, there is a fiber sequence
    \begin{equation}\label{eq:fibration-theorem}
        [\B\mathsf{H},\T]_*\longrightarrow\Mag_\T(\X\dslash\mathcal{H},\bar x)\longrightarrow\left([\shape\X,\T]_{\mathrm{red}}\right)^{h\mathsf{H}}.
    \end{equation}
    \item If the $\mathsf{H}$-action on $\shape\X$ admits a homotopy fixed point $\mathsf{y}$, then $[\shape\X,\T]_{\mathrm{red}}\cong[\shape\X,\T]_{*,\mathsf{y}}$ equivariantly, and this fiber sequence splits as $\Mag_\T(\X\dslash\mathcal{H},\bar x)\cong[\shape\X,\T]_{*,\mathsf{y}}^{h\mathsf{H}}\oplus[\B\mathsf{H},\T]_*$. If $x$ carries a coherent $\mathcal{H}$-equivariant structure, this reads $\Mag_\T(\X\dslash\mathcal{H})\cong\Mag_\T(\X)^{h\mathsf{H}}\oplus[\B\mathsf{H},\T]_*$.
    \item If $\T$ is moreover $d$-truncated, the connective spectrum $\mathbf{M}$ of $[\shape\X,\T]$ has a strongly convergent stable homotopy-fixed-point spectral sequence $E_1^{s,t}=H^s(\mathsf{H},\pi_t\mathbf{M})\Rightarrow\pi_{t-s}(\mathbf{M}^{h\mathsf{H}}_{\mathrm{st}})$, whose abutment is $\pi_{t-s}[\shape(\X\dslash\mathcal{H}),\T]$ for $t-s\ge0$. For $\T=\Bnab{d}$, the row $t=0$ also contains the constant summand $\pi_0\T\cong\Omega^{d+1}_{\mathrm{cl}}$ \cite[Remark 3.34]{PerezLona:magnetic}.
\end{enumerate}
\end{theorem*}
The second result, the \textit{factorization theorem}, computes higher Pontryagin magnetic symmetries explicitly.
\begin{theorem*}[{Factorization theorem \cite[Theorem 4.1]{PerezLona:magnetic}}]
Let $X$ be a pointed connected $\infty$-groupoid. There is a non-canonical equivalence of abelian $\infty$-group stacks
\begin{equation}\label{eq:factorization}
    [\Disc(X),\Bnab{d}]_*\;\cong\;\prod_{n=1}^{d}\B^{d-n}\Disc\left(\widehat{H_n(X;\Z)}\right)
    \;\cong\;\prod_{n=1}^{d}\B^{d-n}\left((\flat U(1))^{r_n}\times\Disc\,\widehat{T_n}\right),
\end{equation}
where the second form assumes $H_n(X;\Z)\cong\Z^{r_n}\oplus T_n$ finitely generated, with $T_n$ finite. In particular, this mapping stack is discrete, hence flat, and its homotopy sheaves are $\pi_{d-n}\cong\widehat{H_n(X;\Z)}$ for $1\le n\le d$.
\end{theorem*}
The first equivalence depends on a splitting of the reduced integral chain complex of $X$, and the second also on a splitting of each $H_n$. Only the homotopy sheaves and the Postnikov filtration are canonical (Remark~\ref{rmk:canonical-sub}). Thus, $\Mag_\T(\Disc X)$ is non-canonically a product of magnetic $(d-n-1)$-form symmetries with groups $\widehat{H_n(X;\Z)}$, $1\le n\le d$. On a closed oriented $\Sigma$, a background class in the $n$-th factor belongs to $H^{d-n}(\Sigma;\widehat{H_n(X;\Z)})$, and it acts on a field by the phase that pairs this class with the charge of the field in $H_n(X;\Z)$, generalizing the cup-product phase of \cite[Equations 3.1.6 and 3.1.8]{PerezLona:magnetic}.

\subsection{Flat and continuous modes of electric gauging}\label{ssec:modes}

Whereas \cite{Perez-Lona:2025xxm} focused on continuous gaugings, we now distinguish systematically between two \textit{modes} of gauging, named after the (co)modalities of $\textbf{H}$ that control them. In the \textit{flat mode}, the symmetry data are discrete: the acting electric group is $\flat$-comodal, and on the magnetic side the charges are $\shape$-modal. In the \textit{continuous mode}, these data are refined to objects that need not be discrete. Note that this distinction of modes is separate from the choice between flat and continuous \textit{gauging} (Definition~\ref{def:flat-continuous}), which arises on the magnetic side whenever the charges are not connected, and in particular in the continuous mode.

Let us first consider an electric gauging by a discrete group action.
\begin{definition}[Flat electric gauging]\label{def:flat-electric-gauging}
Let $\rho:\mathsf{G}\to\flat\Aut(\X)$ be a global electric symmetry, with $\mathsf{G}$ a discrete group object. The \textit{flat}, or \textit{topological}, gauging of $\rho$ is the homotopy quotient $\X\dslash\mathsf{G}$, and the fields of the \textit{topologically $\mathsf{G}$-gauged} theory are
\begin{equation}\label{eq:flat-electric-gauging}
    \textbf{Fields}_{\mathsf{G}}(\Sigma,\X):=[\Sigma,\X\dslash\mathsf{G}],\qquad \X\longrightarrow\X\dslash\mathsf{G}\longrightarrow\B\mathsf{G}.
\end{equation}
\end{definition}
Physically, the gauge parameters $\Sigma\to\mathsf{G}$ are locally constant, so gauging sums over flat $\mathsf{G}$-bundles and adds no local degrees of freedom. Throughout, we take electric symmetries to have non-negative degree: as noted in \cite[Remark 2.1]{PerezLona:magnetic}, electric $(-1)$-form symmetries are encoded by groupoid actions, which we do not gauge here and which enter only in Section~\ref{ssec:stabilization} to account for the selected sector of the duality theorem.

To let the gauge parameters, and with them the gauge transformations of the gauged fields, vary continuously, we must first refine the flat group $\mathsf{G}$.
\begin{definition}[Continuous refinement of an electric symmetry]\label{def:electric-refinement}
Let $\rho:\mathsf{G}\to\flat\Aut(\X)$ be a global electric symmetry. A \textit{continuous refinement} of $\rho$ consists of
\begin{enumerate}[label=(\roman*),nosep]
    \item a group object $\G$ of $\textbf{H}$ with a homomorphism $\gamma:\mathsf{G}\to\G$ such that $\flat\gamma:\mathsf{G}\cong\flat\mathsf{G}\to\flat\G$ is an equivalence, and
    \item an action $\widehat{\rho}:\G\to\Aut(\X)$ extending $\rho$, in the sense that the square
    \begin{equation}\label{eq:electric-refinement-square}
    \begin{tikzcd}
    	{\mathsf{G}} & {\flat\Aut(\X)} \\
    	{\G} & {\Aut(\X)}
    	\arrow["\rho", from=1-1, to=1-2]
    	\arrow["\gamma"', from=1-1, to=2-1]
    	\arrow["{\epsilon^{\flat}_{\Aut(\X)}}", from=1-2, to=2-2]
    	\arrow["{\widehat{\rho}}"', from=2-1, to=2-2]
    \end{tikzcd}
    \end{equation}
    commutes as a square of group objects.
\end{enumerate}
The fields of the \textit{continuously} $\G$-gauged theory are $\textbf{Fields}_{\G}(\Sigma,\X):=[\Sigma,\X\dslash\G]$, with $\X\to\X\dslash\G\to\B\G$.
\end{definition}
A continuous refinement is neither unique nor guaranteed to exist: while the trivial choice $\G=\mathsf{G}$ always recovers flat gauging, the nontrivial refinements are those with $\G$ not discrete, and for a given $\G$ an extension $\widehat{\rho}$ of $\rho$ need not exist.

Crucially, the two modes already differ at the level of magnetic charges. By part (i) of the fibration theorem, the gauged theory carries the canonical co-symmetry
\begin{equation}\label{eq:gauged-cosymmetry}
    \shape(\X\dslash\G)\cong(\shape\X)\dslash\shape\G\longrightarrow\B\shape\G.
\end{equation}
For $\G=U(1)$ acting on $\X$, flat gauging of $\flat U(1)$ produces charges valued in $\B\flat U(1)$, whereas continuous gauging of $U(1)$ produces charges valued in $\B\shape U(1)\cong\B^2\Z$. On the magnetic side, the dual electric symmetry depends on the choice of gauging of the $\theta$-angle in the same way: flat and continuous gauging of $U(1)$ on differential charges produce $\B^{n-1}\Z$ and $\flat\B^{n-2}U(1)$, respectively (Theorem~\ref{thm:theta}(c)).

\begin{remark}[Continuous, smooth and dynamical gauging]\label{rmk:dynamical}
Here, \textit{continuous} only means that $\G$ is a group object of $\textbf{H}$ subject to the refinement conditions, without requiring it to be discrete. The definition therefore includes Lie and higher Lie group refinements alike, with or without connection data. In the physics literature, \textit{dynamical} gauging explicitly requires equipping the gauge field with a connection. For higher groups, this involves connection data on higher bundles, the so-called \textit{adjustments} and their variants, which is subtle already for $2$-groups \cite{Fiorenza:2012tb,Sati:2026scd,waldorf2026adjusted,Rist:2022hci,Kim:2022opr,groupoid-conn,Gagliardo:2025oio,Gagliardo:2026idd} (see also \cite{Bunk:2026bha} and references therein). We do not define strictly connection-valued electric gauging here.\footnote{Partly, this is because a modal characterization of such refinements is unavailable. To what extent modalities can capture them is an interesting question to pursue, even if only on mathematical grounds.} On the magnetic side, by contrast, the only connection-valued charges needed in this article, $\B^{n-1}_\nabla U(1)$, are treated directly in Section~\ref{ssec:differential}.
\end{remark}

\subsection{Flatness of backgrounds on connected charges}\label{ssec:flatness}
On the electric side, the two modes of gauging differ in whether the gauge parameters are locally constant. On the magnetic side, the analogous question is whether the backgrounds can vary over spacetime, as for the constant and the varying $\theta$-angles recalled in the Introduction. We therefore ask which magnetic symmetry backgrounds are flat. For $\T=\Bnab{d}$, the factorization theorem of \cite{PerezLona:magnetic} already answers this for targets with connected \textit{shape}: the mapping stack $\Mag_\T(\X)=[\shape\X,\Bnab{d}]_*$ is discrete whenever $\shape\X$ is connected. The mechanism behind this result, however, is that a pointed map out of the connected charges only sees the higher gauge transformations of the trivial bundle $(d-1)$-gerbe with zero connection \cite[Remark 4.10]{PerezLona:magnetic}. These are classified by the loop stacks $\Omega^k\Bnab{d}\cong\flat\B^{d-k}U(1)$, which are necessarily flat \eqref{eq:pontryagin-loops}. Noting that this argument relies neither on $\T=\Bnab{d}$ nor on the charges being discrete, we now show that the same mechanism holds more generally.

\begin{proposition}[Flatness of backgrounds on connected domains]\label{prop:connected-charges-flat}
Let $\T$ be a pointed object of $\textbf{H}$, so that $\T_0=*$, whose loop object $\Omega\T:=*\times_\T*$ at the basepoint is flat, meaning that the counit $\epsilon^\flat_{\Omega\T}:\flat\Omega\T\to\Omega\T$ is an equivalence. We do not use the $d$-truncatedness of $\T$. Let $\Y$ be a pointed, connected object of $\textbf{H}$, that is, $\tau_{\le0}\Y\cong*$ (note this is a stronger condition than $\tau_{\le0}\shape \Y \cong *$). We do not require $\Y$ to be discrete. Then the map
\begin{equation}\label{eq:connected-charges-flat}
    [\eta^{\smallshape}_{\Y},\T]_*:[\shape\Y,\T]_*\longrightarrow[\Y,\T]_*
\end{equation}
is an equivalence, and both sides are discrete. Explicitly, there is an equivalence, natural in $\Y$,
\begin{equation}\label{eq:connected-formula}
    [\Y,\T]_*\cong\Disc\,\mathrm{Map}_*(\Shp\Y,BH),
\end{equation}
where $H:=\Gamma(\Omega\T) \in \mathrm{ob}\,\infty\mathrm{Grpd}$ is the $\infty$-group of global sections $\Omega\T(*)$ of $\Omega\T$.
\end{proposition}
\begin{proof}
The \textit{neutral component} $\T^\circ$ of $\T$, the stack corresponding to the concordance class of the basepoint of $\T$, is the pullback
\begin{equation}\label{eq:neutral-component}
    \begin{tikzcd}
    	{\T^\circ} & {*} \\
    	{\T} & {\tau_{\le0}\T}
    	\arrow[from=1-1, to=1-2]
    	\arrow[hook, from=1-1, to=2-1]
    	\arrow[hook, from=1-2, to=2-2]
    	\arrow[from=2-1, to=2-2]
    \end{tikzcd}.
\end{equation}
Its bottom map is $1$-connected ($1$-connective in the sense of \cite[Definition 6.5.1.10]{lurie-htt}, as the left factor of the factorization of $\T\to*$ in \cite[Example 5.2.8.16]{lurie-htt}), and its right map is a monomorphism, since $\tau_{\le0}\T$ is $0$-truncated. By base change \cite[Proposition 6.5.1.16(6) and Remark 5.5.6.12]{lurie-htt}, $\T^\circ$ is connected and $\T^\circ\to\T$ is a monomorphism, so $\T^\circ\cong\B\Omega\T\cong\Disc BH$.

Let $U$ be a Cartesian space. By \eqref{eq:smash}, $U_+\wedge\Y\cong(U\times\Y)\sqcup_U*$, and $\tau_{\le0}:\textbf{H}\to\tau_{\le0}\textbf{H}$ preserves colimits and finite products \cite[Proposition 5.5.6.18, Lemma 6.5.1.2]{lurie-htt}, so $\tau_{\le0}(U_+\wedge\Y)\cong\tau_{\le0}U\sqcup_{\tau_{\le0}U}*\cong*$. Every pointed map $U_+\wedge\Y\to\T$ thus factors uniquely through $\T^\circ$, and $[\Y,\T]_*\cong[\Y,\Disc BH]_*$. Since $\shape$ preserves connected objects, the same holds for $\shape\Y$, so \eqref{eq:connected-charges-flat} is identified with $[\eta^{\smallshape}_{\Y},\Disc BH]_*$. Together with the equivalence of $\infty$-groupoids $\Shp(U_+\wedge\Y)\cong\Shp\Y$, the adjunction $\Shp\dashv\Disc$ gives both sides the $U$-points $\mathrm{Map}_*(\Shp\Y,BH)$, independently of $U$. Hence both sides are discrete, the map is an equivalence, and we obtain \eqref{eq:connected-formula}.
\end{proof}
Notice that the first step of the proof does not use the flatness of $\Omega\T$. For \textit{any} pointed object $\mathcal A$ of $\textbf{H}$, the pullback \eqref{eq:neutral-component} with $\mathcal A$ in place of $\T$ thus defines the \textit{neutral component} $\mathcal A^\circ\to\mathcal A$, a monomorphism with $\mathcal A^\circ\cong\B\Omega\mathcal A$ connected. By pasting, a pointed map $g:\mathcal W\to\mathcal A$ factors through $\mathcal A^\circ$ if and only if $\tau\circ g$ is constant at the basepoint, where $\tau:\mathcal A\to\tau_{\le0}\mathcal A$ is the $0$-truncation, and the factorization is then unique. This holds whenever $\mathcal W$ is connected, since $\tau\circ g$ then factors through $\tau_{\le0}\mathcal W\cong*$.

\subsection{Continuous refinements of magnetic co-symmetries}\label{ssec:refined-charges}
Proposition~\ref{prop:connected-charges-flat} raises a puzzle: whenever $\Omega\T$ is flat and the charges are connected, as in the flat mode for connected $\shape\X$ and $\T=\Bnab{d}$, every magnetic symmetry background is automatically flat. How, then, do we obtain non-flat backgrounds that vary over spacetime, such as smoothly varying $\theta$-angles?

To evade Proposition~\ref{prop:connected-charges-flat}, one of its two hypotheses must be relaxed. A first, naive attempt keeps the flat co-symmetry $\corho:\shape\X\to\mathsf{Y}$ fixed and instead changes the dualizing stack $\T$ to one whose loop object is not flat. For higher Pontryagin symmetries, one might try replacing $\Bnab{d}$ by $\B^dU(1)$, whose loop object $\B^{d-1}U(1)$ is not flat, so that Proposition~\ref{prop:connected-charges-flat} no longer forces the backgrounds to be flat. This choice, however, does not produce phases anymore: on a closed $d$-manifold $\Sigma$, we have $\pi_0[\Sigma,\B^dU(1)]\cong H^{d+1}(\Sigma;\Z)=0$.

Instead, we keep the dualizing stack $\T$ fixed and relax the connectedness of the \textit{source} of the hom-dualization. When $\shape\X$ is connected, this cannot be done within discrete charges: any flat-mode co-symmetry $\corho:\shape\X\to\mathsf{Y}$ factors through the connected neutral component $\mathsf{Y}^\circ$. Since $\tau_{\le0}\Y\cong*$ is strictly stronger than $\tau_{\le0}\shape\Y\cong*$ for non-discrete $\Y$, breaking connectedness while preserving the topological charges $\shape\Y\cong\mathsf{Y}$ forces us to leave discrete objects and refine $\mathsf{Y}$ itself, as anticipated in \cite[Section 3.2]{PerezLona:magnetic}. Dually to the continuous refinement of an electric symmetry (Definition~\ref{def:electric-refinement}), which refines the acting group $\mathsf{G}$ along a map $\gamma$ with $\flat\gamma$ an equivalence, we refine $\mathsf{Y}$ along a map $r$ with $\shape r$ an equivalence. This leads to the following definition.

\begin{definition}[Continuous refinement of a magnetic co-symmetry]\label{def:refined-cosymmetry}
Let $\corho:\shape\X\to\mathsf{Y}$ be a magnetic co-symmetry. A \textit{continuous refinement} of $\corho$ consists of
\begin{enumerate}[label=(\roman*),nosep]
    \item a pointed object $(\Y,y)$ of $\textbf{H}$, the \textit{refined charges}, with a pointed map $r:\Y\to\mathsf{Y}$ such that $\shape r:\shape\Y\to\shape\mathsf{Y}\cong\mathsf{Y}$ is an equivalence, called a \textit{continuous refinement} of $\mathsf{Y}$, and
    \item a pointed map $\widehat{\corho}:\X\to\Y$, the \textit{refined co-symmetry}, lifting $\corho$ in the sense that the square
    \begin{equation}\label{eq:refined-cosymmetry-square}
    \begin{tikzcd}
    	\X & \Y \\
    	{\shape\X} & {\mathsf{Y}}
    	\arrow["{\widehat{\corho}}", from=1-1, to=1-2]
    	\arrow["{\eta^{\smallshape}_{\X}}"', from=1-1, to=2-1]
    	\arrow["r", from=1-2, to=2-2]
    	\arrow["\corho"', from=2-1, to=2-2]
    \end{tikzcd}
    \end{equation}
    commutes. The homotopy filling the square is part of the data.
\end{enumerate}
\end{definition}
Since $\mathsf{Y}$ is discrete, $r$ factors uniquely through the unit,
\begin{equation}\label{eq:refinement-factorization}
    r\cong\bar r\circ\eta^{\smallshape}_{\Y},\qquad \bar r:\shape\Y\longrightarrow\mathsf{Y},
\end{equation}
and condition (i) says that $\bar r$ is an equivalence. By naturality of $\eta^{\smallshape}$, the square \eqref{eq:refined-cosymmetry-square} amounts to $\corho\cong\bar r\circ\shape\widehat{\corho}$. As on the electric side, the trivial refinement $\Y=\mathsf{Y}$ with $\widehat{\corho}=\corho\circ\eta^{\smallshape}_{\X}$ recovers the magnetic co-symmetries of \cite{PerezLona:magnetic}, while for a nontrivial refinement of $\mathsf{Y}$ a lift $\widehat{\corho}$ of a given $\corho$ need not exist.

\begin{example}[Classifying stacks and differential refinements]\label{ex:refinements}
\
\begin{enumerate}[label=(\alph*),nosep]
    \item \textit{Classifying stacks.} For a group object $\G$, the unit $r=\eta^{\smallshape}_{\B\G}:\B\G\to\shape\B\G\cong\B\shape\G$ is a continuous refinement of $\B\shape\G$, where the equivalence uses that $\shape$ preserves colimits and finite products. For instance, the continuously gauged theory carries the refined co-symmetry $\X\dslash\G\to\B\G$ lifting its canonical co-symmetry \eqref{eq:gauged-cosymmetry}.
    \item \textit{Differential refinements.} The underlying-class map $I:\B^{n-1}_\nabla U(1)\to\B^n\Z$ is a continuous refinement of $\B^n\Z$, since $\shape\B^{n-1}_\nabla U(1)\cong\B^n\Z$ (Lemma~\ref{lem:I-refinement}). Refined co-symmetries $\X\to\B^{n-1}_\nabla U(1)$ are differential refinements of integral characteristic classes of the fields \cite{FSS12}. This is the case of Section~\ref{ssec:differential}.
\end{enumerate}
\end{example}

Since $\eta^{\smallshape}_{\X}:\X\to\shape\X$ is itself a continuous refinement, applying $[-,\T]_*$ to \eqref{eq:refined-cosymmetry-square} yields a commutative square of background stacks,
\begin{equation}\label{eq:refined-backgrounds}
\begin{tikzcd}
	{[\mathsf{Y},\T]_*} & {\Mag_\T(\X)=[\shape\X,\T]_*} \\
	{[\Y,\T]_*} & {[\X,\T]_*}
	\arrow["{[\corho,\T]_*}", from=1-1, to=1-2]
	\arrow["{[r,\T]_*}"', from=1-1, to=2-1]
	\arrow["{[\eta^{\smallshape}_{\X},\T]_*}", from=1-2, to=2-2]
	\arrow["{[\widehat{\corho},\T]_*}"', from=2-1, to=2-2]
\end{tikzcd}.
\end{equation}
Because $[r,\T]_*$ need not be an equivalence, the bottom row $[\Y,\T]_*$ can contain backgrounds not present in the flat mode $[\mathsf{Y},\T]_*$. We define continuously refined magnetic symmetries on this bottom row.

\begin{definition}[Continuously refined magnetic symmetry]\label{def:refined-symmetry}
Let $r:\Y\to\mathsf{Y}$ be a continuous refinement. A \textit{continuously refined magnetic symmetry} on $\Y$ is a pointed object $\Ss$ of $\textbf{H}$ with a pointed map $i:\Ss\to[\Y,\T]_*$, called the \textit{structure map}. It is \textit{of flat type} if $i$ factors as $\Ss\xrightarrow{i_0}[\mathsf{Y},\T]_*\xrightarrow{[r,\T]_*}[\Y,\T]_*$. The factorization $(i_0,\,[r,\T]_*\circ i_0\cong i)$ is taken to be part of the data defining a symmetry of flat type.
\end{definition}
Symmetries of flat type are simply the magnetic symmetries of \cite{PerezLona:magnetic} pulled back to the refined charges, and for the derived dual refining the charges alone does not alter their gauging (Proposition~\ref{prop:flat-refined}(a)). New gaugings arise only from symmetries that are not of flat type. The basic example is a smoothly varying $\theta$-angle: the Beilinson--Deligne product \cite{beilinsonHigherRegulatorsValues1985} defines a structure map $U(1)\to[\B^{d-1}_\nabla U(1),\Bnab{d}]_*$ from the smooth circle, whose restriction to the constant angles $\flat U(1)$ is of flat type (Proposition~\ref{prop:smooth-theta}).

\begin{remark}[Non-flat backgrounds and non-connected charges]\label{rmk:field-strengths}
Even after refining the source, Proposition~\ref{prop:connected-charges-flat} still constrains which refinements produce new backgrounds. Let $\Omega\T$ be flat, and let $r:\Y\to\mathsf{Y}$ be a continuous refinement \textit{with $\Y$ connected}. Under the identification $\bar r:\shape\Y\cong\mathsf{Y}$ of \eqref{eq:refinement-factorization}, the map $r$ is the unit $\eta^{\smallshape}_{\Y}$, so $[r,\T]_*:[\mathsf{Y},\T]_*\to[\Y,\T]_*$ is an equivalence by Proposition~\ref{prop:connected-charges-flat}, and $[\Y,\T]_*$ remains flat. A continuous refinement therefore produces backgrounds beyond those of the flat mode only if $\Y$ is not connected, that is, only if its sheaf of connected components $\pi_0\Y$ is nontrivial. Of the two refinements in Example~\ref{ex:refinements}, the classifying stacks $\B\G\to\B\shape\G$ are connected and give nothing new, as in $[\B U(1),\Bnab{d}]_*\cong[\B^2\Z,\Bnab{d}]_*$. The differential refinement, by contrast, is not connected: for $n\ge2$, $\pi_0\B^{n-1}_\nabla U(1)\cong\Omega^n_{\mathrm{cl}}$ via curvature, and for $n=1$, $\B^0_\nabla U(1)$ is the smooth circle. The sheaf $\pi_0\Y$ assigns to a Cartesian space $U$ the gauge equivalence classes of $\Y$-valued charges on $U$, so its sections are local gauge invariants: the field strengths for differential charges, while the topological sectors appear only globally, through $\shape\Y\cong\mathsf{Y}$. On differential charges, backgrounds of flat type thus couple to the topological sectors, while backgrounds that are not of flat type, whether non-flat or flat such as the Chern--Simons levels (Remark~\ref{rmk:grady-sati}), couple to the gauge-invariant field strengths.
\end{remark}

\subsection{Magnetic gauging as a homotopy limit}\label{ssec:homotopy-limit}
Having fixed the charges, we now define magnetic gauging at the level of pre-quantum fields. Our guiding principle is the following: \textit{Gauging a magnetic symmetry universally trivializes the coupled TFT}, obtained by stacking \cite[Equations 3.2.15 and 3.2.17]{PerezLona:magnetic}, and thereby trivializes the magnetic symmetry action. In terms of magnetic symmetry backgrounds as representations of large gauge transformations, \textit{gauging trivializes the representations coupled to $\Ss$}.

Before turning to the formal construction, let us relate this principle to the path-integral picture of gauging. In physics, gauging is frequently described as summing over the backgrounds of the symmetry in the path integral. This description is only available in the quantum theory, and it establishes \textit{that} the TFT's produced by the backgrounds of $\Ss$ are trivial, for instance by reading the sum of their phases as a delta function supported on the charges on which every background evaluates trivially. By contrast, our realization of the guiding principle is a \textit{pre}-quantum statement (Proposition~\ref{prop:trivialization}). The gauged fields do not merely witness that the TFT's are trivialized, but come equipped with an explicit trivialization. This trivialization thus becomes part of the gauged fields, as exemplified by the $\R$-valued connection produced by the flat gauging of a Chern--Weil $\theta$-angle (Remark~\ref{rmk:chern-weil-currents}). In the Lagrangian approach of \cite[Appendix A.2]{Dierigl:2026sok}, this role is instead played by an extra field, the differential cochain $\check H$, added in the full gauging alongside the Lagrange multiplier that implements the sum over backgrounds.

That being said, in the quantum theory, the two descriptions are expected to agree. Finite path integrals are functorial for correspondences of spaces of fields, which compose by homotopy fiber product \cite[Section 3]{Freed:2009qp}. Quantizing a homotopy pullback of fields thus sums over the homotopy fibers of the projection to the original fields, which are empty when the coupled TFT's are nontrivial and otherwise independent of the field, contributing an overall normalization. In examples, this reproduces the sum over backgrounds up to such normalizations: for discrete $\theta$-angles and discrete torsion in two dimensions through decomposition \cite[Sections 4.2, 5.2 and 6]{Hellerman:2006zs} (cf.\ \cite[Section 4.2]{Perez-Lona:2025add}), and for constant $\theta$-angles in two-dimensional Maxwell theory \cite[Section 4.3.2]{Perez-Lona:2025add}. Establishing this agreement in general requires a path-integral measure and a Fourier-type orthogonality relation for the sum over backgrounds of $\Ss$ against $\T$, which lie beyond our pre-quantum scope here, and we defer hands-on path-integral computations to the upcoming \cite{PerezLona:applications}.

We now realize this guiding principle formally. Op-duality yields the definition, with one subtlety, the choice of the comodule $\Nn$ below. Electric gauging trivializes an action through the homotopy quotient, a homotopy colimit, so we expect magnetic gauging to trivialize a co-action through a \textit{homotopy limit}. A refined co-symmetry $\widehat{\corho}:\X\to\Y$ makes $\X$ a comodule over $\Y$, and so does any (pointed) map $\nu:\Nn\to\Y$. Together they determine the \textit{two-sided cobar construction}, the cosimplicial object $\Omega^\bullet(\X,\Y,\Nn)$ of $\textbf{H}_{*/}$ with
\begin{equation}\label{eq:cobar}
    \Omega^n(\X,\Y,\Nn):=\X\times\Y^{\times n}\times \Nn,
\end{equation}
whose first and last cofaces insert $\widehat{\corho}$ and $\nu$, whose inner cofaces are the \textit{diagonals} of $\Y$, and whose codegeneracies forget factors of $\Y$. Its homotopy limit, the \textit{totalization}, is the homotopy pullback
\begin{equation}\label{eq:cobar-pullback}
    \mathrm{Tot}\,\Omega^\bullet(\X,\Y,\Nn)\cong\X\times_{\Y}\Nn.
\end{equation}
Indeed, in $(\textbf{H}_{*/})^{\mathrm{op}}$ the product becomes the coproduct, and \eqref{eq:cobar} becomes the two-sided bar construction. Its geometric realization is the relative tensor product, which for the coproduct is the pushout. Formally, this follows from \cite[Construction 4.4.2.7, Theorem 4.4.2.8 and Example 5.2.2.4]{lurie2017higher}.

Now, the basepoint $y:*\to\Y$ gives the simplest choice $\Nn=*$, for which \eqref{eq:cobar-pullback} is the homotopy fiber $\fib(\widehat{\corho})$. This is the naive guess for magnetic gauging, but note that it ``gauges'' the co-symmetry itself: a field valued in $\fib(\widehat{\corho})$ is a field together with a trivialization of its $\Y$-valued charge, so it belongs to the sector of trivial charge. Every pointed map $\Y\to\T$ evaluates trivially on it. This totalization therefore trivializes the TFT's of \textit{all} magnetic symmetries defined by $\Y$ at once. We are interested instead in trivializing a \textit{given} symmetry $\Ss$, for which it suffices to take for $\Nn$ the charges on which its backgrounds evaluate to the trivial TFT, even if the charges themselves are nontrivial. These charges form a \textit{kernel}, which we now define.

Fix a refined co-symmetry $\widehat{\corho}:\X\to\Y$ lifting $\corho:\shape\X\to\mathsf{Y}$, with $\Y=\mathsf{Y}$ and $\widehat{\corho}=\corho\circ\eta^{\smallshape}_{\X}$ in the flat mode, and a continuously refined magnetic symmetry $i:\Ss\to[\Y,\T]_*$ on $\Y$. The structure map $i$ and the evaluation $\ev$ define a canonical pairing
\begin{equation}\label{eq:pairing}
    \Y\times \Ss\xrightarrow{\ \mathrm{id}\times i\ }\Y\times[\Y,\T]_*\xrightarrow{\ \ev\ }\T.
\end{equation}
Since $i$ and the maps in $[\Y,\T]_*$ are pointed, the pairing \eqref{eq:pairing} is constant at the basepoint on $\Y\vee\Ss$, so it factors canonically through the smash product \eqref{eq:smash} as $\Y\wedge\Ss\to\T$. The smash--hom adjunction of the closed symmetric monoidal structure on $\textbf{H}_{*/}$ \cite[Example A.3]{PerezLona:magnetic}, which Appendix~\ref{app:dk-spectra} obtains from $\textbf{H}_{*/}\cong\textbf{H}\otimes\infty\mathrm{Grpd}_{*/}$ \cite[Example 4.8.1.21]{lurie2017higher} and the smash product of pointed $\infty$-groupoids \cite[Remark 4.8.2.14]{lurie2017higher},
\begin{equation}\label{eq:smash-hom}
    \textbf{H}_{*/}(\Y,[\Ss,\T]_*)\cong\textbf{H}_{*/}(\Y\wedge \Ss,\T)
\end{equation}
turns this factorization into a pointed map out of $\Y$.

\begin{definition}[Magnetic map and pointed magnetic kernel]\label{def:pointed-kernel}
The \textit{magnetic map} of $(\Ss,i)$ is the pointed map
\begin{equation}\label{eq:magnetic-map}
    \ev_{\Ss}:\Y\longrightarrow[\Ss,\T]_*
\end{equation}
corresponding to the pairing \eqref{eq:pairing} under \eqref{eq:smash-hom}. The \textit{pointed magnetic kernel} is its homotopy fiber
\begin{equation}
    \kappa_*:\Kk_*:=\fib(\ev_{\Ss})\longrightarrow\Y.
\end{equation}
\end{definition}
A field valued in $\Kk_*$ is a $\Y$-valued charge together with a trivialization of the TFT's that all backgrounds of $\Ss$ produce from it.

The pointed case is minimal: when $\Ss$, $\T$ and the structure map carry further structure, the magnetic map can factor through other targets, such as the linear dual of Section~\ref{sec:linear-gauging} (Lemmas~\ref{lem:existence-ev} and~\ref{lem:resolved-ev-factor}). We therefore define the gauged fields for any factorization.

\begin{definition}[Gauged fields]\label{def:gauged-fields}
Let $e:\Y\to\Dd$ and $\varphi:\Dd\to[\Ss,\T]_*$ be pointed maps with $\varphi\circ e\cong\ev_{\Ss}$, a \textit{factorization of the magnetic map}, and let $\kappa:\Kk:=\fib(e)\to\Y$. For $e=\ev_{\Ss}$ and $\varphi=\mathrm{id}$, this is $\kappa_*:\Kk_*\to\Y$. The \textit{$\Ss$-gauged fields} are $\textbf{Fields}^{\Ss}(\Sigma,\X):=[\Sigma,\X^{\Ss}]$, where $\X^{\Ss}$ is the homotopy pullback
\begin{equation}\label{eq:gauged-fields}
\begin{tikzcd}
	{\X^{\Ss}} & {\Kk} \\
	{\X} & {\Y}
	\arrow[from=1-1, to=1-2]
	\arrow[from=1-1, to=2-1]
	\arrow["\kappa", from=1-2, to=2-2]
	\arrow["{\widehat{\corho}}"', from=2-1, to=2-2]
\end{tikzcd},
\end{equation}
that is, the totalization of $\Omega^\bullet(\X,\Y,\Kk)$ by \eqref{eq:cobar-pullback}.
\end{definition}
Concretely, a gauged field $f:\Sigma\to\X^{\Ss}$ consists of
\begin{enumerate}[label=(\roman*),nosep]
    \item a field $f_0:\Sigma\to\X$,
    \item a reference charge $f_1:\Sigma\to \Kk$ in the kernel, and
    \item an equivalence $\widehat{\corho}\circ f_0\cong\kappa\circ f_1$ of $\Y$-valued charges.
\end{enumerate}
In the flat mode, (iii) identifies the topological charge of $f_0$ with one on which $\Ss$ acts trivially.

Taking $e=\mathrm{id}_{\Y}$ and $\varphi=\ev_{\Ss}$ gives $\Kk\cong*$, recovering the naive guess $\fib(\widehat{\corho})$, and in general the basepoint of $\Kk$ induces a map $\fib(\widehat{\corho})\to\X^{\Ss}$. Neither stack is a subobject of $\X$ in general: much like a covering space or the total space of a bundle over its base, each maps to $\X$ by forgetting the data (ii) and (iii).

Note that Definition~\ref{def:gauged-fields} was obtained from op-duality, as the totalization of a cobar construction. The guiding principle asks instead for fields together with a trivialization of the coupled TFT's, which is the universal property of a homotopy fiber. The following lemma shows that the two descriptions agree.

\begin{lemma}[Gauged fields as a homotopy fiber]\label{lem:pasting}
Let $(e,\varphi)$ be a factorization of the magnetic map, and let $q:=e\circ\widehat{\corho}:\X\to\Dd$. Then $\X^{\Ss}\cong\fib(q)$.
\end{lemma}
\begin{proof}
In the diagram
\begin{equation}\label{eq:pasting}
\begin{tikzcd}
	{\X^{\Ss}} & {\Kk} & {*} \\
	{\X} & {\Y} & {\Dd}
	\arrow[from=1-1, to=1-2]
	\arrow[from=1-2, to=1-3]
	\arrow[from=1-1, to=2-1]
	\arrow["\kappa", from=1-2, to=2-2]
	\arrow[from=1-3, to=2-3]
	\arrow["{\widehat{\corho}}"', from=2-1, to=2-2]
	\arrow["e"', from=2-2, to=2-3]
\end{tikzcd},
\end{equation}
the left square is the pullback \eqref{eq:gauged-fields}, and the right square is the pullback defining $\Kk=\fib(e)$. By the pasting law for homotopy pullbacks, the outer rectangle is a pullback.
\end{proof}

Using this fiber description, we confirm that magnetic gauging fulfills our guiding principle.
\begin{proposition}[Universal trivialization of coupled TFT's]\label{prop:trivialization}
Let $(e,\varphi)$ be a factorization of the magnetic map, and let $q:=e\circ\widehat{\corho}$. The coupled TFT
\begin{equation}
    \ell:\X\times \Ss\xrightarrow{\widehat{\corho}\times i}\Y\times[\Y,\T]_*\xrightarrow{\ev}\T
\end{equation}
restricts along $\X^{\Ss}\times \Ss\to\X\times \Ss$ to a map that is canonically null-homotopic. Moreover, $\X^{\Ss}\to\X$ is universal among maps $\mathcal{Z}\to\X$ equipped with a null-homotopy of $\mathcal{Z}\to\X\xrightarrow{q}\Dd$.
\end{proposition}
\begin{proof}
Since $i$ and $\widehat{\corho}$ are pointed, $\ell$ factors through $\X\wedge \Ss$, and its adjoint $\X\to[\Ss,\T]_*$ is $\ev_{\Ss}\circ\widehat{\corho}\cong\varphi\circ q$. By Lemma~\ref{lem:pasting}, $q|_{\X^{\Ss}}$ is canonically null-homotopic, hence so is $\ell|_{\X^{\Ss}\times \Ss}$. The universal property is that of $\fib(q)$.
\end{proof}
For the pointed factorization $e=\ev_{\Ss}$, a null-homotopy of $q|_{\mathcal{Z}}$ corresponds, by \eqref{eq:smash-hom}, to a null-homotopy of $\ell|_{\mathcal{Z}\wedge\Ss}$ for pointed $\mathcal{Z}\to\X$ (and of $\mathcal{Z}_+\wedge\Ss\to\T$ for unpointed $\mathcal{Z}$), so $\X^{\Ss}$ is universal among fields with a trivialization of the coupled TFT.

For a continuously refined magnetic symmetry, it is possible to distinguish two kinds of gauging.
\begin{definition}[Flat and continuous magnetic gauging]\label{def:flat-continuous}
Let $i:\Ss\to[\Y,\T]_*$ be a continuously refined magnetic symmetry on $\Y$, and let $\epsilon^\flat_{\Ss}:\flat \Ss\to \Ss$ be the counit of $\flat$. The \textit{flat gauging} of $(\Ss,i)$ is the gauging of the restricted symmetry $i\circ\epsilon^\flat_{\Ss}:\flat \Ss\to[\Y,\T]_*$. The \textit{continuous gauging} of $(\Ss,i)$ is the gauging of $(\Ss,i)$ itself. For the pointed magnetic maps, $\ev_{\flat \Ss}\cong[\epsilon^\flat_{\Ss},\T]_*\circ\ev_{\Ss}$, and the gauged fields $\X^{\Ss}$ and $\X^{\flat \Ss}$ of the two gaugings fit into the homotopy pullback squares
\begin{equation}\label{eq:flat-continuous}
\begin{tikzcd}
	{\X^{\Ss}} & {\X^{\flat \Ss}} & \X \\
	{\Kk_*} & {\Kk_*^{\flat}} & \Y
	\arrow[from=1-1, to=1-2]
	\arrow[from=1-1, to=2-1]
	\arrow[from=1-2, to=1-3]
	\arrow[from=1-2, to=2-2]
	\arrow["{\widehat{\corho}}", from=1-3, to=2-3]
	\arrow[from=2-1, to=2-2]
	\arrow[from=2-2, to=2-3]
\end{tikzcd},
\end{equation}
where $\Kk_*^\flat:=\fib(\ev_{\flat \Ss})$, and $\Kk_*\to \Kk_*^\flat$ is induced by $[\epsilon^\flat_{\Ss},\T]_*$.
\end{definition}
The flat gauging thus trivializes the TFT's of the locally constant backgrounds, and the continuous gauging those of all backgrounds that are allowed to depend continuously on spacetime.\footnote{We call the second gauging \textit{continuous}, as on the electric side, rather than full or dynamical: it uses all backgrounds of $\Ss$, which need not carry connection data (Remark~\ref{rmk:dynamical}).} The map $\X^{\Ss}\to\X^{\flat \Ss}$ says that a trivialization of the TFT's of all backgrounds restricts to one of the flat backgrounds. For $\Ss=U(1)$ on differential charges, with the Beilinson--Deligne product, the flat gauging uses \textit{constant} $\theta$-angles and the continuous gauging \textit{smoothly varying ones}. The distinction is not merely formal: the gauged fields differ, as we will show in Theorem~\ref{thm:theta} and Example~\ref{ex:maxwell-two-gaugings}.

At first sight, having both flat and continuous variants of gauging within a continuous refinement has no electric counterpart, since the gauging $\X\dslash\G$ of a refined electric symmetry involves no further choice. The asymmetry is, however, traceable to the fact that magnetic symmetries involve a choice of $\T$. On the electric side, $\flat\B\G\cong\B\mathsf{G}$ automatically restricts flat backgrounds to $\mathsf{G}$, so summing over them recovers the flat gauging. On the magnetic side, by contrast, $\flat[r,\T]_*:\flat[\mathsf{Y},\T]_*\to\flat[\Y,\T]_*$ need not be an equivalence, depending on $\T$. When it is an equivalence, any flat $\Ss$ maps into $\flat[\Y,\T]_*\cong\flat[\mathsf{Y},\T]_*$, so it is of flat type. For $\T=\Bnab{d}$, maps from the charges whose composite to the sheaf of curvatures $\pi_0\T\cong\Omega^{d+1}_{\mathrm{cl}}$ is trivial land in the neutral component, where the argument of Proposition~\ref{prop:connected-charges-flat} applies. Structure maps with nonzero curvature are thus the only source of both non-flat backgrounds and failures of the equivalence. If the curvature comes from varying the parameter, as $F\wedge d\theta$ for a smooth $\theta$-angle, it gives the non-flat backgrounds of the continuous gauging, the mirror of a non-flat $\G$. If curvature is already present for constant parameters, as in $k\,F\wedge F$ for the Chern--Simons levels $k$ (Remark~\ref{rmk:grady-sati}), then $\flat[r,\T]_*$ fails to be an equivalence. Such flat backgrounds, which do not pull back from discrete charges, are the only feature on the magnetic side without an electric counterpart.

While conceptually seamless, the gauging construction just described suffers from a significant problem as formulated so far. The magnetic map lands in the stack $[\Ss,\T]_*$ of maps \textit{out of} the magnetic symmetry, so the flat gauging requires \textit{dualizing the flat object} $\flat\Ss$. But maps \textit{out of} $\flat\Ss$ see only the discrete topology. For example, the constant $\theta$-angles are classified by
\begin{equation}
    \flat U(1)\cong\coprod_{\theta\in U(1)}*,
\end{equation}
so $[\flat U(1),\T]_*$ consists of families of maps indexed by the \textit{uncountable set} $U(1)$, imposing no continuity in $\theta$, contrary to physical expectations. We turn next to the scope of this problem and the mechanism needed to resolve it.

\subsection{Resolutions for duals of flat circle symmetries}\label{ssec:resolutions}
This difficulty is not confined to flat gaugings of continuous refinements: by the factorization theorem \eqref{eq:factorization}, higher Pontryagin magnetic symmetries on connected charges are already flat, with free factors $(\flat U(1))^{r_n}$ alongside finite torsion factors $\Disc\,\widehat{T_n}$. Nor does passing from pointed duals to $\HZ$-linear derived duals (Section~\ref{ssec:linear-dual}) cure it. Because maps out of a discrete object $\Disc M$ are computed pointwise from the abstract group $M$ (Lemma~\ref{lem:derived-pointwise-general}), the $\HZ$-linear derived dual of $\flat U(1)$ still contains all abstract characters, not only the continuous ones. The problem is thus localized at the flat circle factors $\flat U(1)$ and their deloopings, both in the flat mode and for the constant parameters of continuous refinements.

We address this by \textit{resolving} the discrete parameters. The flat circle $\flat U(1)$ in particular is presented by the \textit{flat circle complex} of sheaves on $\CartSp$
\begin{equation}
    \UUf=\left[\Z\hookrightarrow\R\xrightarrow{\ d\ }\Omega^1_{\mathrm{cl}}\right],
\end{equation}
whose middle term $\R$ is the sheaf of smooth real functions. Maps \textit{out of} $\UUf$ see only the continuous characters, provided they are computed by the Hom complex of $\UUf$ itself, \textit{without deriving}, that is, without passing to the derived Hom $\iRHom$. Indeed, $\iRHom$ is invariant under quasi-isomorphisms, and since $\UUf$ is quasi-isomorphic to its locally constant subcomplex $[\Z\hookrightarrow\R^\delta]$, it cannot see the smooth term $\R$, so the resolution has no effect. The underived Hom out of $\UUf$ is the resolved dual (Definition~\ref{def:resolved-dual}), computed in Proposition~\ref{prop:resolved-duals}, and avoids this problem.

We finish this section by summarizing the electric and magnetic gaugings in Table~\ref{tab:modes}.
\begin{table}[htbp]
    \centering
    \small
    \setlength{\tabcolsep}{4pt}
    \renewcommand{\arraystretch}{1.3}
    \begin{tabularx}{\textwidth}{|>{\raggedright\arraybackslash}p{2.6cm}|X|X|}
    \hline
     & \textbf{Electric} & \textbf{Magnetic} \\
    \hline
    \multicolumn{3}{|l|}{\textit{Flat mode}} \\
    \hline
    data & $\rho:\mathsf{G}\to\flat\Aut(\X)$ & $\corho:\shape\X\to\mathsf{Y}$, $i:\Ss\to[\mathsf{Y},\T]_*$, factorization $(\Dd,e,\varphi)$ (Definition~\ref{def:gauged-fields})\\
    gauged fields & $\X\dslash\mathsf{G}$ & $\fib(\X\to\Dd)$ \\
    \hline
    \multicolumn{3}{|l|}{\textit{Continuous mode}} \\
    \hline
    refinement & $\gamma:\mathsf{G}\to\G$, $\flat\gamma$ an equivalence & $r:\Y\to\mathsf{Y}$, $\shape r$ an equivalence \\
    lift & $\widehat{\rho}:\G\to\Aut(\X)$ & $\widehat{\corho}:\X\to\Y$ \\
    structure map & none & $i:\Ss\to[\Y,\T]_*$ \\
    choice of gauging & none & flat or continuous (Definition~\ref{def:flat-continuous}) \\
    gauged fields & $\X\dslash\G$ & $\fib(\X\to\Dd)$ \\
    \hline
    \end{tabularx}
    \caption{Modes of electric and magnetic gauging. On the electric side the continuous refinement applies to the symmetry group, and on the magnetic side to the charges. In both modes, different factorizations $(\Dd,e,\varphi)$ of the magnetic map may exist, with the pointed factorization always available. On the magnetic side, the further distinction between flat and continuous gauging also arises in the flat mode whenever $[\mathsf{Y},\T]_*$ is not flat, in particular when $\mathsf{Y}$ is not connected.}
    \label{tab:modes}
\end{table}

\section{Linear magnetic gauging and duality}\label{sec:linear-gauging}
In the previous section, we formulated magnetic gauging for a general pointed target. We now specialize to $\HZ$-linear targets and prove the main structural result on magnetic gauging, the duality theorem. This mirrors \cite[Section 3.4]{PerezLona:magnetic}, where the dualizing stack was specialized to grouplike $E_\infty$-objects for the fibration theorem. Throughout this section and the rest of the article, we assume the following.

\begin{hypothesis}[$\HZ$-linear dualizing stack]\label{hyp:linear-target}
The dualizing stack $\T$ is a connective, $d$-truncated $\HZ$-module in $\textbf{H}$ whose loop object $\Omega\T$ is flat.
\end{hypothesis}

In Section~\ref{ssec:standing-setup}, we motivate $\HZ$-linearity and fix the standing setup. Sections~\ref{ssec:linear-dual} and~\ref{ssec:resolved-dual} introduce the derived dual of a magnetic symmetry and, to address the flat dualization issue flagged in Section~\ref{ssec:resolutions}, the resolved dual. Section~\ref{ssec:kernel} then defines the linear magnetic map and the magnetic kernel, and Section~\ref{ssec:flat-refined} compares flat gauging on refined charges with the gauging of discrete co-symmetries. Finally, Section~\ref{ssec:duality} proves the duality theorem, and Section~\ref{ssec:corollaries} applies it to trivially co-acting symmetries and to the magnetic symmetries of the gauged fields.

\subsection{\texorpdfstring{$\HZ$}{HZ}-linear targets and the dual electric symmetry}\label{ssec:standing-setup}
So far, the target $\T$ needed only a basepoint $\T_0=*$. Asking for an $\HZ$-module structure is a much stronger requirement, which we now motivate physically.

\begin{remark}[Physics motivation of the $\HZ$-linear structure requirement]\label{rmk:why-HZ} Three physical features of gauging motivate the $\HZ$-module structure (the third through the composition law that it provides):
\begin{remarkparts}
    \item \textit{The dual electric symmetry.} Gauging a finite abelian symmetry produces a dual symmetry of the gauged theory, whose group is that of the characters of the original one \cite[Section 3 and Equation 6.2]{Gaiotto:2014kfa}. In our construction, the dual symmetry is the loop object $\Omega\Dd$ of the target of the magnetic map, which acts on $\X^{\Ss}$ (Theorem~\ref{thm:duality}(1)).
For the pointed target $\Dd=[\Ss,\T]_*$, the loops $[\Ss,\Omega\T]_*$ are all pointed maps, not only the characters (Remark~\ref{rmk:which-structure}). Restricting to characters requires a linear structure on $\T$.
    \item \textit{Couplings are linear in the background.} A background field $b$ frequently couples to the charges through a term such as $\int b\cup c$, the cup product of the background with a fixed charge class. Such couplings are $\HZ$-linear. An $E_\infty$-linear dual also allows stable cohomology operations on the background, such as $Sq^2$, but fails biduality against $\Bnab{d}$ (Remark~\ref{rmk:Einfty}).
    \item \textit{Composition of $(-1)$-form symmetries.} Often, though not always, the parameters of magnetic $(-1)$-form symmetries (the elements of $\pi_0\Ss$) can be composed, as for $\theta$-angles. Their backgrounds are parameters, given by global points of the background stack \cite[Remark 3.4(d)]{PerezLona:magnetic}. Gauging requires a composition law: without one, the pointed kernel introduces a spurious independent flat field for each nontrivial parameter (Remark~\ref{rmk:pointed-vs-linear}).
\end{remarkparts}

Flatness of $\Omega\T$ is not automatic for connective $\HZ$-modules. We require it because it makes the dual electric symmetry of the derived dual a \textit{global} symmetry, as a dual symmetry must be (Remark~\ref{rmk:dual-flat}), and because it makes every magnetic symmetry background on connected charges flat (Proposition~\ref{prop:connected-charges-flat}).
\end{remark}

We now fix the standing setup for the rest of the article. Our sole concrete target is $\T=\Bnab{d}=\DK_{d+1}(A_d)$, which satisfies Hypothesis~\ref{hyp:linear-target}: it is a connective $\HZ$-module through $A_d$, $d$-truncated by its homotopy sheaves, and has flat loop object $\Omega\T\cong\flat\B^{d-1}U(1)$ by \eqref{eq:pontryagin-loops}. Keeping a refined co-symmetry $\widehat{\corho}:\X\to\Y$, a continuously refined magnetic symmetry is now a connective $\HZ$-module $\Ss$ equipped with an $\HZ$-linear structure map $i:\Ss\to[\Y,\T]_*$, mirroring how an electric symmetry is a group homomorphism into $\Aut(\X)$. We take $\Ss$ connective because its backgrounds $\Sigma\to\Omega^\infty\Ss$ see only its connective cover. Here, $[\Y,\T]_*$ carries the $\HZ$-module structure of $\tau_{\ge0}\iRHom_{\HZ}(\Zt[\Y],\T)$ via the equivalence \eqref{eq:mapping-stack-linear} of Lemma~\ref{lem:existence-ev}, and for a symmetry of flat type the factorization $i_0$ is likewise taken $\HZ$-linear.

Given a dual $\Sdual$ of $\Ss$, either derived (Definition~\ref{def:derived-dual}) or resolved (Definition~\ref{def:resolved-dual}), we write $\evt_{\Ss}:\Y\to\Sdual$ for the linear magnetic map and $\kappa:\Kk\to\Y$ for its fiber (Section~\ref{ssec:kernel}). We set
\begin{equation}\label{eq:standing-maps}
    c:=[\widehat{\corho},\T]_*\circ i:\Ss\longrightarrow[\X,\T]_*,\qquad q:=\evt_{\Ss}\circ\widehat{\corho}:\X\longrightarrow\Sdual
\end{equation}
for the structure map pulled back to $\X$ and for the composite of the magnetic map with the refined co-symmetry. The gauged fields $\X^{\Ss}:=\X\times_{\Y}\Kk\cong\fib(q)$ are formed as in Definition~\ref{def:gauged-fields} and Lemma~\ref{lem:pasting}, factoring $\ev_{\Ss}$ through the forgetful map $\Sdual\to[\Ss,\T]_*$ for the derived dual, and through $\varpi_{\Ss}$ (Lemma~\ref{lem:resolved-ev-factor}) for the resolved dual with a resolved structure map $i$ (Definition~\ref{def:resolved-coupling}). In both cases, $\Sdual$ is a connective $\HZ$-module, and we single out its neutral component, whose loops act on the gauged fields.

\begin{definition}[Dual electric symmetry and selected sector]\label{def:dual-symmetry}
Let $\tau:\Sdual\to\tau_{\le0}\Sdual$ be the $0$-truncation, and let $j:\B\Ghat\to\Sdual$ be the \textit{neutral component} of $\Sdual$, the pullback of the basepoint of $\tau_{\le0}\Sdual$ along $\tau$, as in \eqref{eq:neutral-component}. We set
\begin{equation}\label{eq:dual-symmetry}
    \Ghat:=\Omega\Sdual,\qquad \Y_0:=\Y\times_{\Sdual}\B\Ghat,\qquad \X_0:=\X\times_{\Sdual}\B\Ghat,
\end{equation}
with the pullbacks along $\evt_{\Ss}$ and $q$, respectively, and write $e_0:\Y_0\to\B\Ghat$ and $q_0:\X_0\to\B\Ghat$ for the restrictions of $\evt_{\Ss}$ and $q$. We call $\Ghat$ the \textit{dual electric symmetry}, $\Y_0$ the \textit{selected charges} and $\X_0$ the \textit{selected sector}.
\end{definition}
As observed after the proof of Proposition~\ref{prop:connected-charges-flat}, $j$ is a monomorphism and $\B\Ghat\cong\B\Omega\Sdual$ is connected, which justifies the notation. The components of $\Sdual$ that the selected sector discards are the parameters of an electric $(-1)$-form symmetry (Section~\ref{ssec:stabilization}).

\subsection{The derived dual}\label{ssec:linear-dual}
We first dualize $\Ss$ by the connective part of its internal derived Hom into $\T$.
\begin{definition}[Derived dual]\label{def:derived-dual}
The \textit{derived dual} of $\Ss$ is $\Sdual:=\tau_{\ge0}\iRHom_{\HZ}(\Ss,\T)$.
\end{definition}

Here, $\iRHom_{\HZ}$ is the internal derived Hom of $\HZ$-modules in $\textbf{H}$, regarded as an object of $\textbf{H}$ through $\Omega^\infty$, where connective $\HZ$-modules are identified with connective complexes of abelian sheaves (Appendix~\ref{app:dk-spectra}). The underline distinguishes it from the ordinary derived Hom $\RHom_\Z$ of complexes of abelian groups.

\begin{remark}[Flatness of the dual electric symmetry]\label{rmk:dual-flat}
In all cases of Section~\ref{sec:pontryagin-gauging}, the dual electric symmetry $\Ghat$ comes from a resolved dual, and its flatness is checked directly (Proposition~\ref{prop:resolved-duals}, Theorem~\ref{thm:theta}). For a general resolved dual, flatness is not automatic, since the homotopy sheaves of $\Ghat$ are then cohomology sheaves of a Hom complex out of a presentation of $\Ss$ (Definition~\ref{def:resolved-dual}), which need not be constant. For the \textit{derived} dual, $\Ghat$ is flat for every connective $\Ss$, although on flat circle symmetries the derived dual is not the physical one (Remark~\ref{rmk:monstrous}). Indeed, write $\Omega\T\cong\Disc N$, regarded as the connective $\HZ$-module $\tau_{\ge0}\Sigma^{-1}\T$. Then
\begin{equation}
    \Ghat\cong\Omega^\infty\tau_{\ge0}\iRHom_{\HZ}(\Ss,\Disc N),\qquad \iRHom_{\HZ}(\Ss,\Disc N)\cong\Disc\,\RHom_\Z(\Shp \Ss,N),
\end{equation}
the first since $\Ss$ is connective, and the second by the adjunction $\Shp\dashv\Disc$, which holds for sheaves valued in any presentable $\infty$-category, in particular in $\HZ$-modules \cite[Proposition 2.6(1) and (3)]{bunke2016differential} (the reference works on manifolds, but the argument is the same on $\CartSp$).
When $\Ghat$ is flat, $\B\Ghat$ is discrete, so the map $\B\Ghat\to\B\Aut(\X^{\Ss})$ classifying its action on the gauged fields factors through $\flat\B\Aut(\X^{\Ss})\cong\B\flat\Aut(\X^{\Ss})$. Flatness of $\Ghat$ thus ensures that the dual action is a global electric symmetry in the sense of \eqref{eq:electric-symmetries}.
\end{remark}

We now show that derived duals of flat symmetries are computed pointwise.

\begin{lemma}[Pointwise derived duals of flat objects]\label{lem:derived-pointwise-general}
Let $M$ be a complex of abelian groups, and let $F$ be a bounded complex of abelian sheaves whose terms are acyclic on every Cartesian space. Then
\begin{equation}
\iRHom_{\HZ}(\Disc M,F)(U)\cong\RHom_\Z(M,F(U)),
\end{equation}
naturally in $U\in\mathrm{ob}\,\CartSp$.
\end{lemma}
\begin{proof}
Since constant presheaves on Cartesian spaces are sheaves, $\Disc M$ is the constant sheaf $\Disc\Z$ with $M$ tensored in pointwise, $\Disc M\cong M\otimes\Disc\Z$. Let $\RHom_{\textbf H}$ denote the derived Hom of complexes of abelian sheaves on $\CartSp$, which is valued in $\HZ$-module spectra (not to be confused with spectrum \textit{objects} in $\textbf{H}$ with $\HZ$-module structure), and $\Zt[U_+]$ the free sheaf of $\HZ$-modules on $U$. Then, naturally in $U$,
\begin{equation*}
\begin{split}
\iRHom_{\HZ}(\Disc M,F)(U)&\cong\RHom_{\textbf H}\left(\Zt[U_+],\iRHom_{\HZ}(\Disc M,F)\right)\\
&\cong\RHom_{\textbf H}\left(\Zt[U_+]\otimes_{\HZ}\Disc M,F\right)\cong\RHom_{\textbf H}\left(M\otimes\Zt[U_+],F\right)\\
&\cong\RHom_\Z\left(M,\RHom_{\textbf H}(\Zt[U_+],F)\right)\cong\RHom_\Z\left(M,R\Gamma(U,F)\right).
\end{split}
\end{equation*}
The outer equivalences are the Yoneda lemma, and the second is the tensor--Hom adjunction. Using $\Disc M\cong M\otimes\Disc\Z$ with the unit $\Disc\Z$ gives the third, while the fourth is the pointwise adjunction between $M\otimes-$ and $\RHom_\Z(M,-)$. Here, $R\Gamma(U,F)$ is the value at $U$ of the sheaf of $\HZ$-modules presented by $F$, which is $F(U)$ since $F$ is bounded with terms acyclic on $U$.
\end{proof}

For flat $\Ss$, the derived dual is discrete if the magnetic $(-1)$-form symmetries do not pair with the non-flat part $\pi_0\T$ of the target, and for $\T=\Bnab{d}$ only then.

\begin{lemma}[Discrete derived duals]\label{lem:discrete-duals}
Let $\T$ satisfy Hypothesis~\ref{hyp:linear-target}, and let $\Ss\cong\Disc M$ be a flat, connective $\HZ$-module. If the sheaf $U\mapsto\Hom_\Z(\pi_0M,\pi_0\T(U))$ vanishes, then the derived dual $\Sdual$ is discrete. This holds in particular if $\pi_0\Ss=0$, or if $\pi_0M$ is torsion and $\pi_0\T$ is a sheaf of torsion-free groups. If $\pi_0\T(*)=0$, as for $\T=\Bnab{d}$, the converse holds.
\end{lemma}
\begin{proof}
By the proof of Proposition~\ref{prop:connected-charges-flat}, $\tau_{\ge1}\T\cong\Disc N$ with $N:=\Gamma(\tau_{\ge1}\T)$, a bounded complex of abelian groups. Constant sheaves are acyclic on Cartesian spaces, so Lemma~\ref{lem:derived-pointwise-general} gives $\iRHom_{\HZ}(\Disc M,\Disc N)(U)\cong\RHom_\Z(M,N)$, independently of $U$ and with identity restriction maps. Hence $\iRHom_{\HZ}(\Ss,\tau_{\ge1}\T)$ is discrete.

We apply $\iRHom_{\HZ}(\Ss,-)$ to the fiber sequence $\tau_{\ge1}\T\to\T\to\pi_0\T$. Since $\Ss$ is connective and $\pi_0\T$ is $0$-truncated, $\iRHom_{\HZ}(\Ss,\pi_0\T)$ has no homotopy sheaves in positive degrees, and its $\pi_0$ is $\mathcal{H}:=\Hom_\Z(\pi_0M,\pi_0\T(-))$. If $\mathcal{H}$ vanishes, the long exact sequence of homotopy sheaves shows that $\tau_{\ge0}\iRHom_{\HZ}(\Ss,\tau_{\ge1}\T)\to\Sdual$ is an equivalence, and $\Sdual$ is discrete. Conversely, let $\pi_0\T(*)=0$, so that $\mathcal{H}(*)=0$. The long exact sequence gives an exact sequence $\pi_0\iRHom_{\HZ}(\Ss,\tau_{\ge1}\T)\to\pi_0\Sdual\to \mathcal{H}\to\pi_{-1}\iRHom_{\HZ}(\Ss,\tau_{\ge1}\T)$ whose outer terms are constant. A map from $\mathcal{H}$ to a constant sheaf factors through $\mathcal{H}(*)=0$, so $\mathcal{H}$ is the cokernel of the first map. If $\Sdual$ is discrete, this is a map of constant sheaves, so $\mathcal{H}$ is constant, and $\mathcal{H}(*)=0$ forces $\mathcal{H}=0$.
\end{proof}

\begin{remark}[Insensitivity of derived duals to topology]\label{rmk:monstrous}
Let $\T=\Bnab{d}$, and let $\B^k\Disc A$ be a flat symmetry, with derived dual computed by Proposition~\ref{prop:derived-pointwise}. For finite $A$, the abstract group is harmless: the dual is $\B^{d-k}\Disc\widehat A$, and biduality holds. For $A=U(1)^\delta$, the dual contains the group $\Hom_\Z(U(1)^\delta,\R/\Z)$ of all \textit{abstract} characters, not necessarily continuous, and for $k\ge1$ biduality fails. The characters expected on physical grounds are only the continuous ones,
\begin{equation}
    \Hom_{\mathrm{cont}}(U(1),\R/\Z)\cong\Z,
\end{equation}
which the dual cannot single out because $\flat\B^kU(1)$ does not remember the topology of $U(1)$. For $k=0$, the constant $\theta$-angle $\flat U(1)$, the sheaf $\Hom_\Z(U(1)^\delta,\Omega^{d+1}_{\mathrm{cl}})$ does not vanish, since $\Omega^{d+1}_{\mathrm{cl}}$ is a sheaf of real vector spaces, and by Lemma~\ref{lem:discrete-duals} the dual is not even discrete. By contrast, the resolved duals of the flat symmetries presented by (i) and (ii) of Definition~\ref{def:resolved-dual}, and of their finite products, are discrete (Proposition~\ref{prop:resolved-duals}). Thus resolutions are needed for reflexivity of $\flat\B^kU(1)$ with $k\ge1$, and for discreteness of the dual of the constant $\theta$-angle.
\end{remark}

\begin{remark}[Linear versus pointed duals]\label{rmk:which-structure}
The pointed dual need not be flat, and its loops are not the characters of $\Ss$. For example, let $\T=\Bnab{d}$ and $\Ss=\Disc\widehat A$ with $A$ finite. By Proposition~\ref{prop:derived-pointwise}(1), the derived dual is $\B^d\Disc A$, whereas the pointed dual is $[\Ss,\T]_*\cong\prod_{\widehat A\setminus0}\Bnab{d}$, which is not even flat, since the components away from the basepoint are unconstrained. The dual symmetry of the pointed dual is $\Omega[\Ss,\T]_*\cong\prod_{\widehat A\setminus0}\flat\B^{d-1}U(1)$, rather than the linear answer $\B^{d-1}\Disc A$ expected from \cite[Section 3 and Equation 6.2]{Gaiotto:2014kfa}. The consequences for gauging are discussed in Remark~\ref{rmk:pointed-vs-linear}.
\end{remark}

\subsection{The resolved dual}\label{ssec:resolved-dual}
To remove the abstract characters of Remark~\ref{rmk:monstrous}, we compute the dual of $\Ss$ on a chosen presentation, \textit{without deriving}, using the Dold--Kan levels of Appendix~\ref{app:dk-conventions}.

\begin{definition}[Resolved dual]\label{def:resolved-dual}
Let $\T\cong\DK_{d+1}(A_\T)$ be presented by a bounded cochain complex of abelian sheaves $A_\T$, concentrated in cochain degrees $\ge0$, at level $d+1$, such as the additive Deligne complex $A_d$ for $\T=\Bnab{d}$ \eqref{eq:pontryagin-target}. Let $\Ss\cong\DK_\ell(P_{\Ss})$ be presented by a bounded complex of abelian sheaves $P_{\Ss}$ at level $\ell\le d+1$. The \textit{resolved dual} of $\Ss$ is
\begin{equation}
    \Hres(\Ss,\T):=\DK_{d+1-\ell}\,\iHom^\bullet(P_{\Ss},A_\T),
\end{equation}
with the underived internal Hom complex. For a finite product of presented factors, it is the product of the resolved duals. We use the following presentations, for $0\le k\le d$:
\begin{enumerate}[label=(\roman*),nosep]
    \item $\flat\B^kU(1)$ by the flat circle complex $\UUf=[\Z\hookrightarrow\R\xrightarrow{d}\Omega^1_{\mathrm{cl}}]$ at level $k+1$,
    \item $\B^k\Disc T$, $T$ finite, by a constant free resolution $P_T=[\Z^a\to\Z^b]$ of $T[-1]$ at level $k+1$,
    \item the smooth $\B^kU(1)$ by the smooth circle complex $\UU=[\Z\hookrightarrow\R]$ at level $k+1$ (see Section~\ref{ssec:differential}).
\end{enumerate}
\end{definition}
We use the level $d+1$ so as to leave room for one resolution step. Under $\DK_{d+1}$, the term of $A_\T$ in cochain degree $d+1-j$ contributes to $\pi_j\T$, so its degree-$0$ term would contribute to $\pi_{d+1}\T=0$. The term $A^0_\T$ itself need not vanish, however, as long as it injects into the degree-$1$ term. In the additive Deligne complex $A_d$ for $\T=\Bnab{d}$, degree $d+1$ holds the $d$-form gauge fields, degree $d+1-j$ ($1\le j\le d-1$) holds their $(d-j)$-form gauge parameters of order $j$, degree $1$ holds the real lifts of the $U(1)$-valued parameters of order $d$, and degree $0$ holds their integer shifts $\Z\hookrightarrow\R$, giving $\pi_d\T\cong H^1(A_d)\cong\Disc(U(1))$. A level-$d$ presentation such as the multiplicative Deligne complex $\left[U(1)\xrightarrow{\frac{1}{2\pi i}d\log}\Omega^1\to\cdots\to\Omega^d\right]$ fits as the special case placed in degrees $1,\dots,d+1$ with $A^0_\T=0$, whereas we fix the additive model $A_d$ (Remark~\ref{rmk:presentation}). Finite factors are likewise presented by resolutions so that resolved duals and resolved structure maps are defined uniformly on products of free and torsion factors.

The resolved dual is the chain-level formula for the connective mapping object, since a map $P_{\Ss}[\ell]\to A_\T[d+1]$ is a degree-$(d+1-\ell)$ cocycle of $\iHom^\bullet(P_{\Ss},A_\T)$. Restricting along $\tau^{\le\ell}P_{\Ss}\subset P_{\Ss}$ and passing from underived to derived maps gives the \textit{comparison map}
\begin{equation}
    \Hres(\Ss,\T)\longrightarrow\Sdual.
\end{equation}
The comparison map is an equivalence when $P_{\Ss}$ is bounded, concentrated in cochain degrees $\le\ell$, and its terms are finite sums of $\Z$. Indeed, the degree bound makes the restriction the identity, and the underived Hom complex out of such a $P_{\Ss}$ computes the derived one (Appendix~\ref{app:dk-conventions}).

\begin{lemma}[Truncation of the duals]\label{lem:res-truncated}
The derived dual $\Sdual$ is $d$-truncated. In Definition~\ref{def:resolved-dual}, let $P_{\Ss}$ be concentrated in cochain degrees $\le\ell$. Then $\Hres(\Ss,\T)$ is $d$-truncated, and the degree bound on $P_{\Ss}$ cannot be dropped. For $\T=\Bnab{d}$ with $d\ge1$, the resolved duals of the presentations (i)--(iii), and of their finite products, are $d$-truncated.
\end{lemma}
\begin{proof}
Let $\mathcal Z$ be a $d$-connected $\HZ$-module. Then $\mathcal Z\otimes_{\HZ}\Ss$ is $d$-connected, since $\Ss$ is connective, and the tensor--Hom adjunction gives
\begin{equation*}
    \Mod_{\HZ}\left(\mathcal Z,\iRHom_{\HZ}(\Ss,\T)\right)\cong\Mod_{\HZ}\left(\mathcal Z\otimes_{\HZ}\Ss,\T\right)\cong*,
\end{equation*}
since $\T$ is $d$-truncated. As $\tau_{\ge d+1}$ is right adjoint to the inclusion of $d$-connected modules, this shows $\tau_{\ge d+1}\iRHom_{\HZ}(\Ss,\T)\cong0$.

The resolved dual is not a derived mapping object, and its truncation needs a separate argument. Write $C:=\iHom^\bullet(P_{\Ss},A_\T)$, so that $\pi_j\Hres(\Ss,\T)\cong H^{d+1-\ell-j}(C)$. For $j\ge d+1$, the degree $m:=d+1-\ell-j$ is at most $-\ell$. By the degree bounds on $P_{\Ss}$ and $A_\T$, $C^m=0$ for $m<-\ell$, and $C^{-\ell}=\iHom(P_{\Ss}^\ell,A_\T^0)$. A cocycle $f$ in $C^{-\ell}$ satisfies $d_A\circ f=0$, and $d_A$ is injective on $A_\T^0$ since $H^0(A_\T)\cong\pi_{d+1}\T=0$, so $f=0$.

For the necessity of the bound, let $d\ge1$, and let $P$ be the constant sheaf $\Z$ in degree $\ell+1$. It presents $\Ss=0$ at level $\ell$, whose derived dual is $*$, but $\iHom^\bullet(P,A_d)\cong A_d[\ell+1]$, so $\pi_{d+1}\Hres(0,\Bnab{d})\cong H^1(A_d)\cong\Disc(U(1))$.

For $\T=\Bnab{d}$, the complexes $P_T$ and $\UU$ sit in degrees $0,1$ at level $k+1\ge1$, and $\UUf$ sits in degrees $0,1,2$ at level $k+1$. This covers every case except $\UUf$ at level $1$, the constant $\theta$-angle, where $\iHom^\bullet(\UUf,A_d)$ is quasi-isomorphic to $\Z[0]$ (Proposition~\ref{prop:resolved-duals}(1)), and the dual is $\B^d\Z$. Finite products are treated factorwise.
\end{proof}

\begin{remark}[Presentation dependence of resolved duals]\label{rmk:presentation}
Resolved duals are not invariant under quasi-isomorphisms, and all statements about resolved duals are relative to the presentations of Definition~\ref{def:resolved-dual}. For instance, $\UUf$ is quasi-isomorphic to its subcomplex $[\Z\hookrightarrow\R^\delta]$ of locally constant functions (Appendix~\ref{app:dk-resolved}). The degree-$0$ cohomology $H^0\iHom^\bullet([\Z\hookrightarrow\R^\delta],A_d)$ consists of \textit{every additive map} $\beta:\R\to\R$ with $\beta(1)\in\Z$, rather than only the integers of Proposition~\ref{prop:resolved-duals}(1). A presentation fixes the local field variables in which the backgrounds of $\Ss$ are written, and the resolved dual keeps only the couplings that are smooth in these variables. In $\UUf$, a constant $\theta$-angle is a smooth real function $\widetilde\theta$, defined up to integer shifts, whose field strength $d\widetilde\theta$ is recorded by $\Omega^1_{\mathrm{cl}}$ and required to vanish, so only the integer multiples of $\widetilde\theta$ couple smoothly. In $[\Z\hookrightarrow\R^\delta]$, $\theta$ is a bare real number, and every additive map is an admissible coupling.

Throughout this article, we therefore fix the additive Deligne model $A_d$ for $\T=\Bnab{d}$, in which the Beilinson--Deligne structure map is presented on the nose (Appendix~\ref{app:dk-pairing}), and we use only presentation (i) for $\flat\B^kU(1)$. Whether the longer de Rham presentation $[\Z\hookrightarrow\R\xrightarrow{d}\Omega^1\to\cdots\to\Omega^k_{\mathrm{cl}}]$ gives the same resolved dual for $k\ge2$ is left open as Conjecture~\ref{conj:presentation}.
\end{remark}

\subsection{The linear magnetic map and the magnetic kernel}\label{ssec:kernel}
In this subsection, we make the magnetic kernel of Section~\ref{ssec:homotopy-limit} precise for $\HZ$-linear symmetries. The \textit{linear magnetic map} $\evt_{\Ss}$ refines the magnetic map \eqref{eq:magnetic-map} through the $\HZ$-linear structure, and sends a charge to the character of $\Ss$ that it defines. It is defined on the refined charges $\Y$, and the magnetic kernel is its fiber. We construct $\evt_{\Ss}$ for the derived dual in Lemma~\ref{lem:existence-ev} and for the resolved dual in Definition~\ref{def:resolved-coupling}, define the magnetic kernel (Definition~\ref{def:magnetic-kernel}), and compare it with the pointed one in Proposition~\ref{prop:linearization}.

\begin{lemma}[Existence of $\evt_{\Ss}$]\label{lem:existence-ev}
Let $\Sdual$ be the derived dual. There is a pointed map $\evt_{\Ss}:\Y\to\Sdual$, natural in $\Y$, whose composite with the forgetful map $\Sdual\to[\Ss,\T]_*$ is the magnetic map $\ev_{\Ss}$ of \eqref{eq:magnetic-map}.
\end{lemma}
\begin{proof}
We use the adjunction $\Zt\dashv\Omega^\infty$ and the Dold--Thom unit $u_\Y:\Y\to\Omega^\infty\Zt[\Y]$ of Appendix~\ref{app:dk-spectra}. We first show that there is an equivalence of pointed objects
\begin{equation}\label{eq:mapping-stack-linear}
    [\Y,\T]_*\cong\Omega^\infty\iRHom_{\HZ}(\Zt[\Y],\T),
\end{equation}
natural in $\Y$. To do this, we compare $U$-points \textit{naturally} in the probing space $U\in\mathrm{ob}\,\CartSp$:
\begin{equation}
\begin{split}
    \textbf{H}(U,[\Y,\T]_*)&\cong\textbf{H}_{*/}(U_+\wedge\Y,\T)\cong\Mod_{\HZ}(\Zt[U_+\wedge\Y],\T)\\
    &\cong\Mod_{\HZ}(\Zt[U_+]\otimes_{\HZ}\Zt[\Y],\T)\cong\Mod_{\HZ}\left(\Zt[U_+],\iRHom_{\HZ}(\Zt[\Y],\T)\right).
\end{split}
\end{equation}
The last term is $\textbf{H}(U,\Omega^\infty\iRHom_{\HZ}(\Zt[\Y],\T))$ by the same adjunction and the Yoneda lemma. This is the $\HZ$-module structure on $[\Y,\T]_*$ that we use, so that the $\HZ$-linear maps $\Ss\to[\Y,\T]_*$ are the maps of $\HZ$-modules $\Ss\to\tau_{\ge0}\iRHom_{\HZ}(\Zt[\Y],\T)$. This truncation and the one in $\Sdual$ do not matter for maps out of $\Ss$ and $\Zt[\Y]$, since these are connective.

Next, the adjunction $\Zt\dashv\Omega^\infty$ and the tensor--Hom adjunction, used twice, give a chain of equivalences of mapping spaces
\begin{equation}\label{eq:transpose-chain}
\begin{split}
    \textbf{H}_{*/}(\Y,\Omega^\infty\Sdual)&\cong\Mod_{\HZ}(\Zt[\Y],\Sdual)\cong\Mod_{\HZ}(\Zt[\Y]\otimes_{\HZ}\Ss,\T)\\
    &\cong\Mod_{\HZ}\left(\Ss,\tau_{\ge0}\iRHom_{\HZ}(\Zt[\Y],\T)\right),
\end{split}
\end{equation}
natural in $\Y$ and in $\Ss$. The structure map $i$ is a point of the last term. Its image $i^t:\Zt[\Y]\to\Sdual$ in the second term is the \textit{transpose} of $i$, adjoint to the pairing
\begin{equation}\label{eq:derived-pairing}
    \Zt[\Y]\otimes_{\HZ}\Ss\xrightarrow{\ 1\otimes i\ }\Zt[\Y]\otimes_{\HZ}\iRHom_{\HZ}(\Zt[\Y],\T)\xrightarrow{\ \mathrm{ev}\ }\T.
\end{equation}
Equivalently, $i^t$ is the biduality map $\Zt[\Y]\to\iRHom_{\HZ}(\iRHom_{\HZ}(\Zt[\Y],\T),\T)$ composed with $i^\vee:=\iRHom_{\HZ}(i,\T)$ and factored through the connective cover. We define the pointed map $\evt_{\Ss}$ as the image of $i$ in the first term of \eqref{eq:transpose-chain},
\begin{equation}\label{eq:evt-derived}
    \evt_{\Ss}:=\Omega^\infty(i^t)\circ u_\Y:\Y\longrightarrow\Sdual.
\end{equation}

The forgetful map $\Sdual\to[\Ss,\T]_*$ is restriction along the counit $\varepsilon_{\Ss}:\Zt[\Ss]\to\Ss$ followed by \eqref{eq:mapping-stack-linear}. Under $\Zt\dashv\Omega^\infty$ and \eqref{eq:Zt-monoidal}, its composite with $\evt_{\Ss}$ corresponds to \eqref{eq:derived-pairing} precomposed with $1\otimes\varepsilon_{\Ss}$, namely $\mathrm{ev}\circ\left(1\otimes(i\circ\varepsilon_{\Ss})\right)$, which also corresponds to the pairing \eqref{eq:pairing} defining $\ev_{\Ss}$ since $i\circ\varepsilon_{\Ss}$ is the adjunct of the pointed map underlying $i$.

Naturality in $\Y$, namely that for a pointed map $f:\Y'\to\Y$ the linear magnetic map of $[f,\T]_*\circ i$ is $\evt_{\Ss}\circ f$, follows from the naturality of \eqref{eq:transpose-chain} in $\Y$ and of $u_\Y$.
\end{proof}

For the resolved dual, let $\Y$ be presented by a pointed simplicial presheaf, with reduced normalized chains $\widetilde\Z_\bullet(\Y)$ and simplicial Dold--Thom unit $u:\Y\to\DK_0\widetilde\Z_\bullet(\Y)$. The chain-level analogues of \eqref{eq:mapping-stack-linear} are the \textit{presentation maps}
\begin{equation}\label{eq:comparison-maps}
    \chi_\Y:\DK_{d+1}\iHom^\bullet\left(\widetilde\Z_\bullet(\Y),A_\T\right)\longrightarrow[\Y,\T]_*,\qquad \varpi_{\Ss}:\Hres(\Ss,\T)\longrightarrow[\Ss,\T]_*,
\end{equation}
adjoint to the evaluation pairings \eqref{eq:presentation-pairing-chi} and \eqref{eq:presentation-pairing-varpi} of Hom complexes.

\begin{definition}[Resolved structure map and resolved magnetic map]\label{def:resolved-coupling}
Let $\T\cong\DK_{d+1}(A_\T)$ and $\Ss\cong\DK_\ell(P_{\Ss})$ be presented as in Definition~\ref{def:resolved-dual}. A \textit{resolved structure map} of $\Ss$ on the charges $\Y$ is a chain map
\begin{equation}\label{eq:resolved-coupling}
    i:P_{\Ss}\longrightarrow\iHom^\bullet\left(\widetilde\Z_\bullet(\Y),A_\T\right)[d+1-\ell]
\end{equation}
such that $\chi_\Y\circ\DK_\ell(i)$, with $\chi_\Y$ the presentation map of \eqref{eq:comparison-maps}, is the structure map $\Ss\to[\Y,\T]_*$. Its \textit{resolved magnetic map} is
\begin{equation}\label{eq:resolved-magnetic-map}
    \evt_{\Ss}:\Y\xrightarrow{\ u\ }\DK_0\widetilde\Z_\bullet(\Y)\xrightarrow{\ \DK_0(i^t)\ }\DK_0\left(\iHom^\bullet(P_{\Ss},A_\T)[d+1-\ell]\right)=\Hres(\Ss,\T),
\end{equation}
where $i^t$ is the transpose of $i$, which exchanges the roles of $P_{\Ss}$ and $\widetilde\Z_\bullet(\Y)$.
\end{definition}

\begin{lemma}[Factorization of $\ev_{\Ss}$ through $\evt_{\Ss}$]\label{lem:resolved-ev-factor}
For a resolved structure map $i$, the resolved magnetic map \eqref{eq:resolved-magnetic-map} satisfies $\varpi_{\Ss}\circ\evt_{\Ss}=\ev_{\Ss}$.
\end{lemma}
\begin{proof}
By naturality of $\mathrm{AW}$, the maps $\varpi_{\Ss}\circ\evt_{\Ss}$ and $\ev_{\Ss}$ are adjoint to pairings $\Y\times \Ss\to\T$ of the form $\DK(\lambda)\circ\mathrm{AW}\circ(u\times\mathrm{id})$. Here, $\lambda:\widetilde\Z_\bullet(\Y)\otimes P_{\Ss}\to A_\T[d+1-\ell]$ is the evaluation pairing composed with $i^t\otimes1$ and with $1\otimes i$, respectively. These two chain-level pairings are equal, by the definition of the transpose.
\end{proof}
On discrete charges, this works cleanly: structure maps come from chain maps.
\begin{lemma}[Cochain model of backgrounds on discrete charges]\label{lem:cochain-model}
Let the terms of $\tau^{\le d+1}A_\T$ be acyclic on Cartesian spaces, as for $A_d$, and let $\mathsf{Y}$ be a pointed connected Kan complex, with reduced cochains $\widetilde C^\bullet(\mathsf{Y};A_\T)$ (Appendix~\ref{app:dk-spectra}). Then the presentation map
\begin{equation}
    \chi_{\Disc\mathsf{Y}}:\DK_{d+1}\widetilde C^\bullet(\mathsf{Y};A_\T)\longrightarrow[\Disc\mathsf{Y},\T]_*
\end{equation}
is an equivalence.
\end{lemma}
\begin{proof}
Since $\widetilde C_\bullet$ is a complex of constant free sheaves, the source has $U$-points
\begin{equation*}
    \DK_{d+1}\Hom^\bullet\left(\widetilde C_\bullet(\mathsf{Y}),A_\T(U)\right),
\end{equation*}
and the target has $U$-points $\Map_*(\mathsf{Y},\T(U))$ \cite[Corollary 4.3]{PerezLona:magnetic}. On $U$-points, $\chi_{\Disc\mathsf{Y}}$ is the map adjoint to evaluation, which is the Dold--Kan equivalence \cite[Equation 4.1.18]{PerezLona:magnetic} applied to the connective complex $(\tau^{\le d+1}A_\T(U))[d+1]$.
\end{proof}
Let $\Ss\cong\DK_\ell(P_{\Ss})$ be presented at level $\ell$. By Lemma~\ref{lem:cochain-model}, every chain map $i:P_{\Ss}\to\widetilde C^\bullet(\mathsf{Y};A_\T)[d+1-\ell]$ is a resolved structure map of $\chi_{\Disc\mathsf{Y}}\circ\DK_\ell(i)$. Conversely, when $P_{\Ss}$ satisfies the condition of Section~\ref{ssec:resolved-dual} (bounded, concentrated in cochain degrees $\le\ell$, with terms finite sums of $\Z$), the comparison map is an equivalence, so every $\HZ$-linear structure map $\Ss\to[\Disc\mathsf{Y},\T]_*$ arises in this way up to homotopy. In that case, $\DK_0(i^t)$ presents the transpose of Lemma~\ref{lem:existence-ev}, so the resolved and derived magnetic maps agree. For $\T=\Bnab{d}$ with presentations (i) and (ii), the free and torsion blocks of Appendix~\ref{app:dk-blocks} supply explicit resolved structure maps, and the resulting map on homotopy sheaves does not depend on the chain-level lift (Lemma~\ref{lem:robust}).

On refined charges $\Y$, by contrast, the presentation map $\chi_\Y$ need not be an equivalence, because $\widetilde\Z_\bullet(\Y)$ is a complex of presheaves and the underived Hom out of it need not compute the mapping stack. Resolved structure maps on refined charges must therefore be constructed explicitly, the main instance being the smooth $\theta$-angle (Proposition~\ref{prop:smooth-theta}). In either case, once a linear magnetic map $\evt_{\Ss}$ is given, its kernel is defined as follows.

\begin{definition}[Magnetic kernel]\label{def:magnetic-kernel}
The \textit{magnetic kernel} of $(\Ss,i)$ is
\begin{equation}
    \Kk:=\fib\left(\evt_{\Ss}:\Y\to\Sdual\right),\qquad \kappa:\Kk\to\Y,
\end{equation}
the homotopy equalizer of $\evt_{\Ss}$ and the constant map at the basepoint. We call $(\Ss,i)$ \textit{non-degenerate on the charges} if $\Kk\cong*$.
\end{definition}
Non-degeneracy on the charges constrains only one side of the pairing \eqref{eq:pairing}, allowing backgrounds that act trivially on all charges, and we reserve the term \textit{perfect} for pairings \textit{both} of whose transposes are equivalences (Proposition~\ref{prop:resolved-duals}(4)). Moreover, non-degeneracy depends on the chosen charges $\Y$, not only on the gauged fields: for the constant $\theta$-angle with $\T=\Bnab{n}$, the magnetic kernel is $\B^{n-1}_\nabla\R$ on the differential charges $\B^{n-1}_\nabla U(1)$ and trivial on $\B^n\Z$, even though the gauged fields agree (Proposition~\ref{prop:flat-refined}(b) and Theorem~\ref{thm:theta}(c)).

Recall that the kernel of an electric symmetry $\rho:\mathsf{G}\to\flat\Aut(\X)$ is a limit, namely the homotopy equalizer of $\rho$ and the constant map at the identity \cite[Section 2.2]{PerezLona:magnetic}. \textit{Op}-duality exchanges electric symmetries with magnetic co-symmetries, and so limits with colimits. On the magnetic charges, the kernel of a co-symmetry $\corho$ is accordingly a colimit, the cokernel $\cofib(\corho)$. The \textit{hom}-duality $[-,\T]_*$, which passes from charges to backgrounds, turns cofibers back into fibers, so the backgrounds acting trivially form the fiber $[\cofib(\corho),\T]_*$ of $[\corho,\T]_*$. In the same way, the charges coupling trivially form the fiber $\Kk$ of $\evt_{\Ss}$, built from the transpose $i^t$ of the structure map, and the magnetic kernel is again a limit. 

The pointed magnetic kernel $\Kk_*$, the fiber of the pointed magnetic map $\ev_{\Ss}$, also has a linear description.

\begin{proposition}[Pointed magnetic symmetries as linear ones]\label{prop:linearization}
Let $\Ss$ be a pointed object of $\textbf{H}$ with a pointed structure map $i:\Ss\to[\Y,\T]_*$. Then $i$ corresponds to an $\HZ$-linear structure map of $\Ss^{\mathrm{lin}}:=\tau_{\le d}\Zt[\Ss]$, the derived dual of $\Ss^{\mathrm{lin}}$ is $[\Ss,\T]_*$, and under this identification the linear magnetic map of $\Ss^{\mathrm{lin}}$ is the magnetic map $\ev_{\Ss}$. In particular, gauging $\Ss$ as a pointed object is equivalent to gauging $\Ss^{\mathrm{lin}}$ $\HZ$-linearly.
\end{proposition}
\begin{proof}
By \eqref{eq:mapping-stack-linear} with $\Ss$ in place of $\Y$, $[\Ss,\T]_*\cong\Omega^\infty\iRHom_{\HZ}(\Zt[\Ss],\T)$. Since $\T$ and $[\Y,\T]_*$ are $d$-truncated and $\Zt[U_+]$ is connective, restriction along $\Zt[\Ss]\to \Ss^{\mathrm{lin}}$ identifies this with the derived dual of $\Ss^{\mathrm{lin}}$, and the adjunct $\Zt[\Ss]\to[\Y,\T]_*$ of $i$ with an $\HZ$-linear structure map $i^{\mathrm{lin}}$ of $\Ss^{\mathrm{lin}}$. Both identifications amount to restriction along the unit $\Ss\to\Omega^\infty \Ss^{\mathrm{lin}}$, so they send the magnetic map of $(\Ss^{\mathrm{lin}},i^{\mathrm{lin}})$ to $\ev_{\Ss}$. The linear map $\evt_{\Ss^{\mathrm{lin}}}$ is therefore identified with $\ev_{\Ss}$, and as a consequence the two kernels agree.
\end{proof}

\begin{remark}[Pointed gauging as gauging of the free linear span]\label{rmk:pointed-vs-linear}
For discrete $\Ss=\Disc\mathsf{S}$, the group $\pi_0\Ss^{\mathrm{lin}}\cong\widetilde H_0(\mathsf{S})$ is free abelian, with one generator for each nontrivial element of $\pi_0\mathsf{S}$ and no relations. A structure map of $\Ss^{\mathrm{lin}}$ is then an \textit{independent} choice for each generator, and gauging trivializes the coupled TFT of \textit{each generator separately}. By contrast, if $\Ss$ is an $\HZ$-module, a linear structure map instead factors through the counit $\Zt[\Ss]\to\Ss$, which identifies $[a]+[b]$ with $[a+b]$, so the trivializations are required to be compatible with the composition of parameters. In particular, for $\Ss=\Disc\widehat A$ with $A$ finite and $\T=\Bnab{d}$, gauging $\Ss$ as a pointed object introduces one flat field, a torsor for $\flat\B^{d-1}U(1)$, for each nontrivial element of $\widehat A$, the spurious degrees of freedom anticipated in \cite[Remark 3.7]{PerezLona:magnetic}. It is for this reason that we use the linear kernel throughout.
\end{remark}

\begin{remark}[Homotopy sheaves of the magnetic kernel]\label{rmk:kernel-homotopy}
The fiber sequence $\Kk\to\Y\to\Sdual$ gives, for $k\ge1$, short exact sequences of homotopy sheaves
\begin{equation}
0\to\coker\left(\pi_{k+1}\Y\to\pi_{k+1}\Sdual\right)\to\pi_k\Kk\to\ker\left(\pi_k\Y\to\pi_k\Sdual\right)\to0.
\end{equation}
For $k=0$, the same sequence is exact as a sequence of pointed sheaves. The dual $\Sdual$ is $d$-truncated by Lemma~\ref{lem:res-truncated} (under its hypotheses in the resolved case). Hence $\pi_k\Kk\cong\pi_k\Y$ for $k>d$, and $\pi_d\Kk\to\pi_d\Y$ is injective. For discrete charges $\Y=\Disc\mathsf{Y}$, the truncation $\tau_{\le d}\mathsf{Y}$ is obtained from $\mathsf{Y}$, one component at a time, by attaching cells of dimension at least $d+2$, so by cellular approximation the homotopy classes of maps $\Sigma\to\mathsf{Y}$ and $\Sigma\to\tau_{\le d}\mathsf{Y}$ agree on a spacetime $\Sigma$ of dimension $d$ \cite[Example 4.16 and Theorem 4.8]{hatcher2002algebraic}. The homotopy that the kernel keeps above degree $d$ is therefore invisible to the topological sectors on $d$-dimensional spacetimes, and no background acts on it.

In particular, $\Kk\cong*$ requires the selected charges $\Y_0$ to be $d$-truncated and $\pi_k(\evt_{\Ss})$ to be an isomorphism for all $k\ge1$, though not a bijection on $\pi_0$. More precisely, by Theorem~\ref{thm:duality}(1), $\Kk\cong*$ if and only if $\evt_{\Ss}$ restricts to an equivalence $\Y_0\cong\B\Ghat$. This is the mechanism behind Theorems~\ref{thm:duality}(3) and~\ref{thm:hurewicz}(c).
\end{remark}

So far, we have mostly focused on $\Y$. Although built from the charges $\Y$, the gauged fields should depend only on how $\Ss$ couples to $\X$ itself, that is, on the pulled-back structure map $c$.
\begin{lemma}[$\X$-level reduction]\label{lem:X-level}
Let $c:\Ss\to[\X,\T]_*$ be the structure map \eqref{eq:standing-maps} pulled back to $\X$.
\begin{enumerate}[label=(\alph*),nosep]
    \item Let $\Sdual$ be the derived dual, and let $\evt^{\X}_c:\X\to\Sdual$ be the linear magnetic map of $(\Ss,c)$ with charges $\X$, given by Lemma~\ref{lem:existence-ev} with $\X$ in place of $\Y$. Then $\evt^{\X}_c\cong\evt_{\Ss}\circ\widehat{\corho}=q$. Hence $\X^{\Ss}$ depends only on $c$.
    \item Let $\Sdual$ be the resolved dual, and let $\widehat{\corho}$ be presented by a map of pointed simplicial presheaves into the presentation of $\Y$ on which the resolved structure map $i$ is defined. Write $\widehat{\corho}_\bullet:=\widetilde\Z_\bullet(\widehat{\corho})$. Then $\widehat{\corho}_\bullet^*\circ i$ is a resolved structure map of $c$, its resolved magnetic map is $\evt_{\Ss}\circ\widehat{\corho}=q$ on the nose, and $\X^{\Ss}$ depends only on $\widehat{\corho}_\bullet^*\circ i$.
\end{enumerate}
\end{lemma}
\begin{proof}
(a) By the naturality in $\Y$ of Lemma~\ref{lem:existence-ev}, applied to $\widehat{\corho}:\X\to\Y$, the linear magnetic map of $c=[\widehat{\corho},\T]_*\circ i$ is $\evt_{\Ss}\circ\widehat{\corho}$, so $\evt^{\X}_c\cong\evt_{\Ss}\circ\widehat{\corho}=q$. By Lemma~\ref{lem:pasting}, $\X^{\Ss}\cong\fib(q)\cong\fib(\evt^{\X}_c)$, which depends only on $c$.

(b) By naturality of $\chi$ (Appendix~\ref{app:dk-spectra}), $\widehat{\corho}_\bullet^*\circ i$ is a resolved structure map of $c$. Its transpose is $i^t\circ\widehat{\corho}_\bullet$, and naturality of the Dold--Thom unit gives $\DK_0(i^t\circ\widehat{\corho}_\bullet)\circ u_\X=\evt_{\Ss}\circ\widehat{\corho}$. Then use Lemma~\ref{lem:pasting} as in (a).
\end{proof}

\subsection{Flat gauging on refined charges}\label{ssec:flat-refined}
We now compare gauging on refined charges with gauging in the flat mode, on discrete charges. We fix a continuous refinement $r:\Y\to\mathsf{Y}$ and a refined co-symmetry $\widehat{\corho}$ lifting $\corho$. Recall that $r$ is the unit $\eta^{\smallshape}_{\Y}$ under the identification $\bar r:\shape\Y\cong\mathsf{Y}$ of \eqref{eq:refinement-factorization}.

\begin{proposition}[Flat gauging on refined charges]\label{prop:flat-refined}
Let $i:\Ss\to[\Y,\T]_*$ be a continuously refined magnetic symmetry on $\Y$, with dual $\Sdual$ and magnetic map $\evt_{\Ss}:\Y\to\Sdual$.
\begin{enumerate}[label=(\alph*),nosep]
    \item For the derived dual, $\evt_{\Ss}$ factors through $r$ if and only if $i$ is of flat type. More precisely, factorizations of the two kinds
    \begin{equation}\label{eq:flat-refined-factorizations}
        \evt_{\Ss}\cong\bar e\circ r\qquad\text{and}\qquad i\cong[r,\T]_*\circ i_0
    \end{equation}
    correspond to each other, with $\bar e$ the magnetic map of $(\Ss,i_0)$ on $\mathsf{Y}$. For such factorizations, let $\Kk_0$ be the magnetic kernel of $(\Ss,i_0)$. Then
    \begin{equation}\label{eq:flat-refined-kernel}
        \Kk\cong\Y\times_{\mathsf{Y}}\Kk_0,\qquad \X^{\Ss}\cong\X\times_{\mathsf{Y}}\Kk_0,
    \end{equation}
    with $\X\to\mathsf{Y}$ the map $\corho\circ\eta^{\smallshape}_{\X}$, so that the gauged fields of $(\widehat{\corho},i)$ and of $(\corho,i_0)$ agree.
    \item For the derived or the resolved dual, if $\Sdual$ is discrete, then $\evt_{\Ss}$ factors through $r$ as $\evt_{\Ss}\cong\bar e\circ r$, and the factorization is unique: precomposition with $r$ is an equivalence $\textbf{H}_{*/}(\mathsf{Y},\Sdual)\cong\textbf{H}_{*/}(\Y,\Sdual)$, so the $\infty$-groupoid of pairs of $\bar e$ and a homotopy $\bar e\circ r\cong\evt_{\Ss}$ is contractible. Moreover,
    \begin{equation}\label{eq:flat-refined}
        \X^{\Ss}\cong\X\times_{\smallshape\X}\fib\left(\shape\X\xrightarrow{\ \corho\ }\mathsf{Y}\xrightarrow{\ \bar e\ }\Sdual\right),
    \end{equation}
    which are the gauged fields of the flat-mode gauging with co-symmetry $\corho$ and magnetic map $\bar e$. For the derived dual, $i$ is then of flat type.
    \item Let $\epsilon^\flat_{\Ss}:\flat \Ss\to \Ss$ be the counit, and for the resolved dual let $i\circ\epsilon^\flat_{\Ss}$ be given by a resolved structure map, as for smooth $\theta$ (Proposition~\ref{prop:smooth-theta}). If the dual $(\flat\Ss)^\vee$ of $\flat \Ss$ is discrete, then the gauged fields $\X^{\flat\Ss}$ of the flat gauging of $(\Ss,i)$ are those of the flat-mode gauging of $\corho$,
    \begin{equation}\label{eq:flat-refined-flat}
        \X^{\flat\Ss}\cong\X\times_{\smallshape\X}\fib\left(\shape\X\xrightarrow{\ \corho\ }\mathsf{Y}\xrightarrow{\ \bar e^\flat\ }(\flat\Ss)^\vee\right),
    \end{equation}
    where $\bar e^\flat$ is the factorization of (b) for the magnetic symmetry $(\flat \Ss,i\circ\epsilon^\flat_{\Ss})$. For the derived dual, $(\flat\Ss)^\vee$ is discrete when $\Hom_\Z(\pi_0\Gamma \Ss,\pi_0\T)$ vanishes (Lemma~\ref{lem:discrete-duals}).
\end{enumerate}
\end{proposition}
\begin{proof}
(a) The map $\evt_{\Ss}$ is the image of $i$ under \eqref{eq:transpose-chain}. By the naturality of this chain in the charges, applied to $r$, factorizations of $\evt_{\Ss}$ through $r$ correspond to factorizations of $i$ through $[r,\T]_*$, and the transpose of $i_0$ is the magnetic map of $(\Ss,i_0)$ on $\mathsf{Y}$. Pasting the fiber square of $\bar e$ with the square $\evt_{\Ss}\cong\bar e\circ r$ gives $\Kk\cong\Y\times_{\mathsf{Y}}\Kk_0$, and then $\X\times_{\Y}\Kk\cong\X\times_{\mathsf{Y}}\Kk_0$, the pullback along $r\circ\widehat{\corho}\cong\corho\circ\eta^{\smallshape}_{\X}$ by \eqref{eq:refined-cosymmetry-square}.

(b) Since $\Sdual$ is discrete, precomposition with $\eta^{\smallshape}_{\Y}$ is an equivalence $\textbf{H}_{*/}(\shape\Y,\Sdual)\cong\textbf{H}_{*/}(\Y,\Sdual)$, pointed because $\shape*\cong*$. Under $\bar r$, this is the equivalence of the statement, and $\bar e$ is the preimage of $\evt_{\Ss}$. Then
\begin{equation}
    q=\evt_{\Ss}\circ\widehat{\corho}\cong\bar e\circ r\circ\widehat{\corho}\cong\bar e\circ\corho\circ\eta^{\smallshape}_{\X}.
\end{equation}
By Lemma~\ref{lem:pasting}, $\X^{\Ss}\cong\fib(q)$, which is the pullback of $\fib(\bar e\circ\corho)\to\shape\X$ along $\eta^{\smallshape}_{\X}:\X\to\shape\X$. This is \eqref{eq:flat-refined}. In the flat mode, the same object is the gauged fields of the flat-mode gauging with magnetic map $\bar e$. For the derived dual, part (a) shows that $i$ is of flat type.

(c) This is (b) applied to the magnetic symmetry $(\flat \Ss,i\circ\epsilon^\flat_{\Ss})$. Lemma~\ref{lem:discrete-duals} applies to the derived dual since $\flat \Ss\cong\Disc\Gamma \Ss$.
\end{proof}

For instance, part (b) applies to the constant $\theta$-angle $\flat U(1)$ with the resolved dual, on the differential charges $\B^{n-1}_\nabla U(1)$ with $\T=\Bnab{n}$, where the magnetic map is $I\cong r$ and $\bar e=\mathrm{id}_{\B^n\Z}$. We will see this explicitly in Theorem~\ref{thm:theta}.

\subsection{The duality theorem}\label{ssec:duality}
Gauging a global symmetry produces a dual, or ``quantum'', global symmetry of the gauged theory, whose distinctive property is that its gauging returns the original theory. This was originally observed for orbifolds of two-dimensional theories by a finite abelian group $G$ \cite{Vafa:1989ih}, and particularly in the setting of the string orbifolds of \cite{Dixon:1985jw}, where the dual symmetry is the Pontryagin dual $\widehat G$ (see also \cite[Section 2.1]{Bhardwaj:2017xup}).
More generally, for a discrete abelian $p$-form symmetry in $d$ dimensions, the dual symmetry is a $(d-p-2)$-form symmetry \cite[Section 3]{Gaiotto:2014kfa}.
For a nonabelian finite group $G$ in two dimensions, several consistency checks indicate that the dual global symmetry still exists but is no longer invertible, and is instead parameterized by the fusion category $\Rep(G)$ of complex representations of $G$. This has been argued in general terms (e.g.\ \cite[Sections 2.2 and 3.4.4]{Bhardwaj:2017xup}), and through partition function computations \cite{Banerjee:2026mnx,Chen:2026cqz}.

The purpose of this subsection is to construct this dual symmetry for magnetic gauging with $\HZ$-linear targets, realized by the electric symmetry $\Ghat$ of Definition~\ref{def:dual-symmetry}, which is global whenever it is flat (Remark~\ref{rmk:dual-flat}). We show that \textit{electric gauging by the dual symmetry undoes magnetic gauging} up to the selected sector $\X_0$, and that \textit{magnetic gauging undoes a flat electric gauging exactly when the magnetic symmetry is non-degenerate on the charges}, making precise the role of non-degeneracy anticipated in \cite[Footnote 2]{PerezLona:magnetic}.
\begin{theorem}[Duality theorem for linear magnetic gauging]\label{thm:duality}
Let $\widehat{\corho}:\X\to\Y$ be a refined co-symmetry, and let $i:\Ss\to[\Y,\T]_*$ be a continuously refined magnetic symmetry. Let $\Sdual$ be either the derived dual, with $\evt_{\Ss}$ as in Lemma~\ref{lem:existence-ev}, or the resolved dual, with $\evt_{\Ss}$ as in Definition~\ref{def:resolved-coupling}. Only the pointed map $\evt_{\Ss}$ is used. Then the following hold.
\begin{enumerate}[label=(\arabic*)]
    \item \textit{Dual symmetry and sector selection.} The map $\kappa:\Kk\to\Y$ factors through the selected charges $\Y_0$ of Definition~\ref{def:dual-symmetry}, and $\Kk\to\Y_0$ is pulled back from the principal $\Ghat$-bundle $*\to\B\Ghat$ along $e_0$. The map $\X^{\Ss}\to\X_0$ is the projection of the total space of a principal $\Ghat$-bundle to its base space. That is, there is a fiber sequence
    \begin{equation}
      \X^{\Ss}\longrightarrow\X_0\xrightarrow{\ q_0\ }\B\Ghat,
    \end{equation}
    so that $\Ghat$ acts on $\X^{\Ss}$ with $\X^{\Ss}\dslash\Ghat\cong\X_0$. If $\Ghat$ is flat, as in all cases of Section~\ref{sec:pontryagin-gauging} (Remark~\ref{rmk:dual-flat}), this is a global electric symmetry of the gauged fields. If $\Y$ is connected, if $\Sdual$ is connected, or if $\Sdual$ is discrete and $\shape\X$ is connected, then $\X_0=\X$.
    \item \textit{Discrete dual.} If $\Sdual$ is discrete, let $\bar q:\shape\X\to\Sdual$ be the factorization $q\cong\bar q\circ\eta^{\smallshape}_{\X}$ through the unit. Then the shape of the gauged fields is
    \begin{equation}
        \shape(\X^{\Ss})\cong\fib\left(\bar q:\shape\X\longrightarrow\Sdual\right).
    \end{equation}
    \item \textit{Round trip.} Assume the flat mode, $\Y=\mathsf{Y}$ discrete. Let a flat $\mathsf{H}$ act on a nonempty $\mathcal{Z}$, let $\X=\mathcal{Z}\dslash\mathsf{H}$ carry its canonical co-symmetry $\mathcal{Z}\dslash\mathsf{H}\to\B\mathsf{H}=\mathsf{Y}$, and let $i:\Ss\to[\B\mathsf{H},\T]_*$ be an $\HZ$-linear magnetic symmetry on the charges $\B\mathsf{H}$, with dual and magnetic map as above. Then the following are equivalent:
    \begin{enumerate}[label=(\roman*),nosep]
        \item the canonical map $\mathcal{Z}\to(\mathcal{Z}\dslash\mathsf{H})^{\Ss}$, induced by the basepoint of $\Kk$, is an equivalence,
        \item $(\Ss,i)$ is non-degenerate on the charges, $\Kk\cong*$,
        \item the restriction $e_0:\B\mathsf{H}\to\B\Ghat$ of the magnetic map is an equivalence.
    \end{enumerate}
    When they hold, we say that $(\Ss,i)$ \textit{un-gauges} the electric gauging by $\mathsf{H}$.
    \item \textit{Existence.} Assume the flat mode, and for the resolved dual assume presentations as in Lemma~\ref{lem:res-truncated}. If some $\HZ$-linear $\Ss$ satisfies the equivalent conditions of (3), then $\B\mathsf{H}$ underlies a connective, $d$-truncated $\HZ$-module. For $\T=\Bnab{d}$, a converse for finitely generated homotopy groups is Proposition~\ref{prop:ungauging-pontryagin}.
\end{enumerate}
The equivalences $\X^{\Ss}\dslash\Ghat\cong\X_0$ of (1) and $\shape(\X^{\Ss})\cong\fib(\bar q)$ of (2) are induced by the canonical maps.
\end{theorem}
\begin{proof}
\textit{(1)} The map $\Y_0\to\Y$ is a monomorphism, as a base change of $j$. The basepoint of $\Sdual$ factors through $j$, so by the pasting law
\begin{equation}
    \Kk=\Y\times_{\Sdual}*\cong\Y_0\times_{\B\Ghat}*.
\end{equation}
Thus $\kappa$ factors as $\Kk\to\Y_0\hookrightarrow\Y$, and $\Kk\to\Y_0$ is the pullback of $*\to\B\Ghat$ along $e_0$. In the same way, $\X^{\Ss}\cong\X\times_{\Sdual}*\cong\X_0\times_{\B\Ghat}*=\fib(q_0)$. Since $*\to\B\Ghat$ is a $\Ghat$-principal $\infty$-bundle, so is its pullback $\X^{\Ss}\to\X_0$, and the canonical map $\X^{\Ss}\dslash\Ghat\to\X_0$ is an equivalence \cite[Proposition 3.11 and Definition 3.4]{Nikolaus:2014pb}.

The monomorphism $\X_0\to\X$ is an equivalence if and only if $q$ factors through $j$, that is, if and only if $\tau\circ q:\X\to\tau_{\le0}\Sdual$ is constant at the basepoint, with $\tau:\Sdual\to\tau_{\le0}\Sdual$ the $0$-truncation. If $\Y$ is connected, then $\evt_{\Ss}$ factors through $j$, by the observation after the proof of Proposition~\ref{prop:connected-charges-flat}, hence so does $q=\evt_{\Ss}\circ\widehat{\corho}$. If $\Sdual$ is connected, then $\tau_{\le0}\Sdual\cong*$. If $\Sdual$ is discrete, then so is $\tau_{\le0}\Sdual$, and the pointed map $\tau\circ q$ factors through $\tau_{\le0}\shape\X$, which is $*$ when $\shape\X$ is connected. In all three cases $\X_0=\X$.

\textit{(2)} By Lemma~\ref{lem:pasting}, $\X^{\Ss}\cong\X\times_{\Sdual}*$. The shape functor $\Shp$ preserves fiber products over a discrete object \cite[Lemma 9.1.5]{SatiSchreiber2026}, hence so does $\shape=\Disc\circ\Shp$. Since $\shape\Sdual\cong\Sdual$, $\shape*\cong*$ and $\shape q$ is identified with $\bar q$, this gives $\shape(\X^{\Ss})\cong\shape\X\times_{\Sdual}*=\fib(\bar q)$.

\textit{(3)} Let $p:\X\to\B\mathsf{H}$ be the canonical co-symmetry, so that $\mathcal{Z}\cong\X\times_{\B\mathsf{H}}*$ by \eqref{eq:flat-electric-gauging}. Since $\mathcal{Z}(U)\neq\emptyset$ for some $U\in\mathrm{ob}\,\CartSp$, restriction along a point $*\to U$ gives a global point $z:*\to\mathcal{Z}$. The canonical map of (i) is the pullback along $p$ of the basepoint $b:*\to \Kk$, regarded as a map over $\B\mathsf{H}$,
\begin{equation}
    \phi:\mathcal{Z}\cong\X\times_{\B\mathsf{H}}*\longrightarrow\X\times_{\B\mathsf{H}}\Kk=\X^{\Ss}.
\end{equation}
Since $\B\mathsf{H}$ is connected, $\Y_0=\B\mathsf{H}$ and $\evt_{\Ss}\cong j\circ e_0$, with $e_0$ the map in (iii). The map $j$ is a monomorphism through which the basepoint factors, so $\Kk\cong\fib(e_0)$, and there is a long fiber sequence
\begin{equation}\label{eq:puppe}
    \mathsf{H}\xrightarrow{\ \Omega e_0\ }\Ghat\longrightarrow \Kk\xrightarrow{\ \kappa\ }\B\mathsf{H}\xrightarrow{\ e_0\ }\B\Ghat.
\end{equation}
(iii)$\Rightarrow$(ii) is immediate. (ii)$\Rightarrow$(iii): if $\Kk\cong*$, then $\Omega e_0$ is an equivalence, hence so is $e_0\cong\B\Omega e_0$. (ii)$\Rightarrow$(i): if $\Kk\cong*$, then $b$ is an equivalence, and so is its pullback $\phi$. (i)$\Rightarrow$(iii): the map $\phi$ lies over $\X$. Let $s:\mathcal{Z}\to\X$ be the canonical map, so that $p\circ s$ factors through the basepoint of $\B\mathsf{H}$. Over the global point $s(z)$, the fibers of $\phi$ are $*\times_{\B\mathsf{H}}*\cong\mathsf{H}$ and $*\times_{\B\mathsf{H}}\Kk\cong\Ghat$, and by \eqref{eq:puppe} the induced map is $\Omega e_0$. If $\phi$ is an equivalence, so is $\Omega e_0$, and hence $e_0$.

\textit{(4)} Let $M$ be the connective $\HZ$-module with $\Sdual\cong\Omega^\infty M$. The functor $\Omega^\infty$ takes the fiber sequence $\tau_{\ge1}M\to M\to\tau_{\le0}M$ to the fiber of $\tau$, so $\B\Ghat\cong\Omega^\infty\tau_{\ge1}M$. If (3) holds, then $\B\mathsf{H}\cong\B\Ghat$ underlies the connective $\HZ$-module $\tau_{\ge1}M$. It is $d$-truncated, since $M$ is (Lemma~\ref{lem:res-truncated}).
\end{proof}

Even outside the round trip of part (3), non-degeneracy on the charges gives $\X^{\Ss}\cong\X\times_{\Y}*=\fib(\widehat{\corho})$, the constrained theory of trivial charge equipped with a trivialization (as in Proposition~\ref{prop:modified-sectors}(a) and Theorem~\ref{thm:theta}(d)). Unlike the other parts of the theorem, non-degeneracy is a property of the pairing rather than a formal consequence of the definitions. In the flat-mode applications of Sections~\ref{ssec:topological} and~\ref{ssec:modified-sectors}, the discreteness hypothesis of part (2) will be supplied by Proposition~\ref{prop:resolved-duals}.

\begin{remark}[Postnikov obstruction to the $\HZ$-linear round trip]\label{rmk:delooping-count}
Theorem~\ref{thm:duality}(4) restricts the electric gaugings that an $\HZ$-linear magnetic gauging can undo. Let $\mathsf{H}$ be flat, and suppose that some $\HZ$-linear $\Ss$ satisfies the conditions of Theorem~\ref{thm:duality}(3). Then $\B\mathsf{H}$ underlies a connective, $d$-truncated $\HZ$-module $M$. Since $\B\mathsf{H}$ is flat, $M$ is the constant sheaf of an $\HZ$-module in $\infty\Grpd$, that is, of a complex of abelian groups. Such complexes are formal, so that, non-canonically,
\begin{equation}\label{eq:delooping-count}
    M\cong\prod_{n=1}^d\Sigma^nH(M_n),\qquad \B\mathsf{H}\cong\prod_{n=1}^d\B^n\Disc M_n,
\end{equation}
with $M_n=\pi_nM$ abelian. For a flat $2$-group $\mathsf{H}$, condition \eqref{eq:delooping-count} says that $\pi_0\mathsf{H}$ is abelian, that it acts trivially on $\pi_1\mathsf{H}$, and that the Postnikov class of $\B\mathsf{H}$ in $H^3(B\pi_0\mathsf{H};\pi_1\mathsf{H})$ vanishes.

By \eqref{eq:delooping-count}, $\mathsf{H}$ is in particular a grouplike $E_\infty$-group. For $d\ge1$, since $\mathsf{H}$ is $(d-1)$-truncated, an $E_{d+1}$-structure on $\mathsf{H}$ is already an $E_\infty$-structure, by \cite[Corollary 5.1.1.7]{lurie2017higher} applied to the $(d-1)$-truncated objects of $\textbf{H}$, a $d$-category. Hence $d+1$ deloopings of $\mathsf{H}$ are necessary for the $\HZ$-linear round trip. They are not sufficient, since an infinite loop object can have nonzero Postnikov classes, while the product decomposition requires all of them to vanish. For instance, let $d\ge3$ and
\begin{equation}
    \B\mathsf{H}:=\Disc\fib\left(Sq^2:K(\Z_2,2)\longrightarrow K(\Z_2,4)\right).
\end{equation}
Its nonzero homotopy groups are $\pi_2\B\mathsf{H}\cong\pi_3\B\mathsf{H}\cong\Z_2$, so $\mathsf{H}$ consists of a $\Z_2$ $1$-form symmetry and a $\Z_2$ $2$-form symmetry, whose backgrounds $C_2$ and $C_3$ satisfy $\delta C_3=Sq^2C_2$. For $d=4$, this is the $3$-group symmetry of $\Z_2$ gauge theory with a fermionic Wilson line \cite[Section 8.1, Equations 115--116]{Barkeshli:2022edm}, with the background $B_2$ of op.\ cit.\ set to zero. Since $Sq^2$ is a stable operation, $\B\mathsf{H}$ is an infinite loop object. Its Postnikov class $Sq^2\iota_2=\iota_2^2$ is nonzero, so $\B\mathsf{H}$ does not split as in \eqref{eq:delooping-count}, and no single $\HZ$-linear magnetic gauging undoes the electric gauging by $\mathsf{H}$.

Successive gaugings avoid the obstruction (Section~\ref{ssec:iterated}), while Section~\ref{ssec:invertible-boundary} discusses $E_\infty$-linear duals and dualizing objects that are not $\HZ$-modules.
\end{remark}

\begin{remark}[Dual symmetries of finite abelian gaugings]\label{rmk:quantum-symmetries}
For $\T=\Bnab{d}$, let $\mathsf{H}=\B^p\Disc A$ ($0\le p\le d-1$) be a global electric $p$-form symmetry with $A$ finite abelian. Its electric gauging $\mathcal{Z}\dslash\mathsf{H}$ carries the co-symmetry to $\B^{p+1}\Disc A$, and $\Ss=\B^{d-p-1}\Disc\widehat A$ has derived dual $\B^{p+1}\Disc A$ (Proposition~\ref{prop:derived-pointwise}(1)). We take the $\HZ$-linear structure map adjoint to the cup-product pairing $\B^{p+1}\Disc A\otimes_{\HZ}\B^{d-p-1}\Disc\widehat A\to\flat\B^dU(1)\hookrightarrow\Bnab{d}$ induced by $A\otimes\widehat A\to U(1)$. Its transpose is the biduality map, which is an equivalence since the pairing is perfect (more than condition (iii) of Theorem~\ref{thm:duality}(3) requires), so $\Ss$ un-gauges the electric gauging by $\mathsf{H}$. In the degree convention of \eqref{eq:factorization}, $\Ss$ is a magnetic $(d-p-2)$-form symmetry, as is the dual symmetry of an invertible $p$-form symmetry in $d$ dimensions. For a nonabelian finite group $G$, by contrast, no $\HZ$-linear $\Ss$ un-gauges $\Disc G$ (Theorem~\ref{thm:duality}(4) and Corollary~\ref{cor:hurewicz-BG}).
\end{remark}

\subsection{Trivially co-acting symmetries and magnetic symmetries after gauging}\label{ssec:corollaries}
We draw two consequences of the duality theorem: one computes the gauging of a magnetic symmetry whose structure map is trivial on the fields, and the other relates the magnetic symmetries of the selected sector to those of the gauged fields and to the magnetic symmetries dual to $\Ghat$.
\begin{corollary}[Trivially co-acting magnetic symmetries]\label{cor:trivially-coacting}
Let $\Sdual$ be the derived dual. If the structure map $c$ pulled back to $\X$ is null-homotopic as an $\HZ$-linear map, then $\X^{\Ss}\cong\X\times\Ghat$. The same holds for the resolved dual when $\widehat{\corho}$ is presented as in Lemma~\ref{lem:X-level}(b) and the resolved structure map $\widehat{\corho}_\bullet^*\circ i$ is null-homotopic.
\end{corollary}
\begin{proof}
By Lemma~\ref{lem:X-level}, $q$ is null-homotopic, so $\X^{\Ss}\cong\fib(q)\cong\X\times\Omega\Sdual=\X\times\Ghat$ by Lemma~\ref{lem:pasting}.
\end{proof}

\begin{example}[Gauging a trivially co-acting co-symmetry and decomposition]\label{ex:trivially-coacting-gauging}
Let $\corho:\shape\X\to *\to\mathsf{Y}$ factor through the point, in the flat mode, as the trivially co-acting co-symmetries of \cite[Definition 2.13]{PerezLona:magnetic} do. Then $\widehat{\corho}=\corho\circ\eta^{\smallshape}_{\X}$ factors through $*$, so $c$ is null for every $\Ss$, and the previous corollary applies. For $\Ghat\not\cong*$, $\X^{\Ss}\cong\X\times\Ghat$ is not $\X$: gauging a symmetry that acts trivially introduces a decoupled $\Ghat$-valued field. This is the op-dual of the electric statement that gauging a trivially acting $\mathsf{G}$ gives $\X\dslash\mathsf{G}\cong\X\times\B\mathsf{G}$, which is the setting of decomposition \cite{Hellerman:2006zs}. On the magnetic side, this decomposition is visible directly on the fields: when $\Ghat$ is flat (as for the derived dual, Remark~\ref{rmk:dual-flat}), translation by representatives of $\pi_0\Ghat$ gives a non-canonical equivalence $\X\times\Ghat\cong\coprod_{\pi_0\Ghat}\left(\X\times\Ghat_0\right)$, where $\Ghat_0$ is the neutral component. For $\pi_0\Ghat\cong\pi_1\Sdual\neq0$, the gauged theory is thus a disjoint union of copies of one theory, as in decomposition. This happens, for instance, for the magnetic $(d-2)$-form symmetry $\B^{d-1}\Disc\widehat A$ with $A$ finite, whose dual electric symmetry is $\Disc A$.
\end{example}

Next, recall that the fibration theorem expresses the magnetic symmetries of an electric gauging $\X\dslash\mathcal{H}$ in terms of the $\shape\mathcal{H}$-invariant ones of $\X$ and those dual to $\mathcal{H}$, namely $[\B\shape\mathcal{H},\T]_*$. By Theorem~\ref{thm:duality}(1), the selected sector $\X_0\cong\X^{\Ss}\dslash\Ghat$ is itself an electric gauging of the gauged fields by the dual electric symmetry, so the fibration theorem applies directly to it.
\begin{corollary}[Magnetic symmetries after magnetic gauging]\label{cor:mag-after}
Let $\bar x$ be the point of $\shape\X_0$ induced by the basepoint of $\X^{\Ss}$. There is a fiber sequence
\begin{equation}\label{eq:mag-after}
    [\B\shape\Ghat,\T]_*\longrightarrow\Mag_\T(\X_0,\bar x)\longrightarrow\left([\shape\X^{\Ss},\T]_{\mathrm{red}}\right)^{h\smallshape\Ghat}.
\end{equation}
It splits if $\shape\X_0\to\B\shape\Ghat$ admits a section. It continues to the right as a fiber sequence
\begin{equation}\label{eq:mag-after-continued}
    \Mag_\T(\X_0,\bar x)\longrightarrow\left([\shape\X^{\Ss},\T]_{\mathrm{red}}\right)^{h\smallshape\Ghat}\xrightarrow{\ \partial\ }\iHom_{\Grp}(\shape\Ghat,\T),
\end{equation}
where $\iHom_{\Grp}(\shape\Ghat,\T)$ is the stack of homomorphisms of group objects $\shape\Ghat\to\T$, not necessarily $\HZ$-linear. If $\pi_0\partial=0$, for instance if the sequence splits, the third term of \eqref{eq:mag-after} is the homotopy quotient $\Mag_\T(\X_0,\bar x)\dslash[\B\shape\Ghat,\T]_*$. If $\Y$ is connected, as in the flat mode with $\Y=\mathsf{Y}=\B\mathsf{H}$, then $\X_0=\X$. In the round trip of Theorem~\ref{thm:duality}(3), the fiber sequence \eqref{eq:mag-after} is \eqref{eq:fibration-theorem} for $\mathcal{Z}\dslash\mathsf{H}$.
\end{corollary}
\begin{proof}
Apply the fibration theorem to the principal action of $\Ghat$ on $\X^{\Ss}$, using $\X^{\Ss}\dslash\Ghat\cong\X_0$ (Theorem~\ref{thm:duality}(1)). A section of $\shape\X_0\cong\shape\X^{\Ss}\dslash\shape\Ghat\to\B\shape\Ghat$ is a homotopy fixed point of the $\shape\Ghat$-action on $\shape\X^{\Ss}$, which gives the splitting by part (iii) of the fibration theorem.

For the continuation, $\T\to[\shape\X^{\Ss},\T]\to[\shape\X^{\Ss},\T]_{\mathrm{red}}$ is a fiber--cofiber sequence of $\HZ$-modules with $\shape\Ghat$-action, and both $(-)^{h\smallshape\Ghat}$ and $\Omega^\infty$ preserve fiber sequences. Splitting off $\T$, \eqref{eq:mag-after} is $\Omega^\infty$ of a fiber sequence $\mathcal{A}\to \mathcal{B}\to \mathcal{C}$ of $\HZ$-modules with $\mathcal{A}\cong\iRHom_{\HZ}(\Zt[\B\shape\Ghat],\T)$, whose rotation $\mathcal{B}\to \mathcal{C}\to\Sigma \mathcal{A}$ yields \eqref{eq:mag-after-continued}: by \eqref{eq:mapping-stack-linear} for $\Sigma\T$, $\Omega^\infty\Sigma \mathcal{A}\cong[\B\shape\Ghat,\Omega^\infty\Sigma\T]_*\cong\iHom_{\Grp}(\shape\Ghat,\T)$ since $\Omega^\infty\Sigma\T\cong\B\T$ is connected. When $\pi_0\partial=0$ (in particular when \eqref{eq:mag-after} splits), $\pi_0\mathcal{B}\to\pi_0\mathcal{C}$ is surjective, so $\tau_{\ge0}\mathcal{C}\cong\cofib(\tau_{\ge0}\mathcal{A}\to\tau_{\ge0}\mathcal{B})$, and $\Omega^\infty$ sends this cofiber to the homotopy quotient.

If $\Y$ is connected, then $\X_0=\X$ by Theorem~\ref{thm:duality}(1). In the round trip, $\X^{\Ss}\cong\mathcal{Z}$ and $\Ghat\cong\mathsf{H}$.
\end{proof}
Concretely, a global point $a$ of $([\shape\X^{\Ss},\T]_{\mathrm{red}})^{h\smallshape\Ghat}$ is a magnetic symmetry background of $\X^{\Ss}$, up to constant TFT's, equipped with $\shape\Ghat$-invariance data. Its image $\partial a$ is the homomorphism $\chi_a:\shape\Ghat\to\T$ measuring the constant shift under the action, that is, $g^*a\cong a+\chi_a(g)$, and $a$ lifts to $\Mag_\T(\X_0,\bar x)$ precisely when $\chi_a$ is trivial. Physically, once the background $a$ is turned on, each $g$ in $\shape\Ghat$ preserves the gauged theory only up to stacking with the field-independent invertible TFT $\chi_a(g)$. Turning on $a$ thus induces a 't Hooft anomaly $\partial a$ for $\Ghat$, which depends linearly on $a$ (since $\partial$ is $\HZ$-linear) and therefore reflects a mixed anomaly between $\Ghat$ and the magnetic symmetry: the backgrounds of $\X^{\Ss}$ that descend to the electric gauging $\X_0$ are precisely those without this mixed anomaly. For $\T=\Bnab{d}$, the global sections of $\B\T\cong\Omega^\infty\Sigma\T$ form $K(U(1),d+1)$, so the components of the global points of $\iHom_{\Grp}(\shape\Ghat,\T)\cong[\B\shape\Ghat,\B\T]_*$ are the classes in $H^{d+1}(B\shape\Ghat;U(1))$, the cohomological anomalies of $\shape\Ghat$ in $d$ dimensions (group cohomology when $\shape\Ghat$ is an ordinary discrete group). We return to the mixed anomalies recorded by the extension \eqref{eq:mag-after} in Section~\ref{ssec:further}.

\section{Higher Pontryagin gauging}\label{sec:pontryagin-gauging}
In this section, we specialize the $\HZ$-linear targets of Section~\ref{sec:linear-gauging} to higher Pontryagin magnetic symmetries, with $\T=\Bnab{d}$ in the additive Deligne presentation \eqref{eq:pontryagin-target}, as in \cite[Section 4]{PerezLona:magnetic}. As explained in \cite[Remark 3.11]{PerezLona:magnetic}, this is a physically distinguished target because its weights on closed $d$-manifolds are holonomies, so that the flatness of magnetic backgrounds is derived rather than imposed. Section~\ref{ssec:pontryagin-duals} computes the derived and resolved duals of the higher Pontryagin magnetic symmetries \eqref{eq:factorization} and uses them to un-gauge electric gaugings. In Section~\ref{ssec:topological}, we gauge in the flat mode, showing that the magnetic map of the symmetry dual to the low-degree homology of the charges is the truncated Hurewicz map, and that the dual electric symmetry is the global symmetry $\Ghat$ with $\pi_{n-1}\Ghat\cong H_n$. The magnetic kernel is therefore trivial, so that in the round-trip setting this gauging undoes an electric gauging, exactly when the Hurewicz map is an isomorphism in these degrees, a condition we call the \textit{Hurewicz criterion}. Section~\ref{ssec:modified-sectors} compares this flat-mode gauging with the modified topological sectors of \cite{Dierigl:2026sok}, and Section~\ref{ssec:iterated} iterates these gaugings along the Postnikov tower of the charges. Finally, Section~\ref{ssec:differential} shows that the magnetic symmetry backgrounds on the differential charges $\B^{n-1}_\nabla U(1)$ ($n\ge2$) are the smooth $\theta$-angles (Proposition~\ref{prop:differential-backgrounds}), and proves that gauging constant and smoothly varying $\theta$-angles yields the homotopy fibers of the integral and differential classes, respectively (Theorem~\ref{thm:theta}).

\subsection{Duals against \texorpdfstring{$\Bnab{d}$}{BdU(1)} and magnetic un-gauging}\label{ssec:pontryagin-duals}
We begin by computing the derived and resolved duals against $\Bnab{d}$ used throughout the rest of the article (Propositions~\ref{prop:derived-pointwise} and~\ref{prop:resolved-duals}), supplying in particular the calculation behind Remark~\ref{rmk:monstrous}. Using the resolved duals, Proposition~\ref{prop:ungauging-pontryagin} constructs magnetic un-gaugings for higher Pontryagin targets, and Remark~\ref{rmk:Einfty} closes by comparing $\HZ$-linear with $E_\infty$-linear duals.

\begin{proposition}[Pointwise algebraic derived duals]\label{prop:derived-pointwise}
Let $\T=\Bnab{d}$, let $A$ be an abelian group, and let $0\le k\le d$. Then, naturally in $U\in\mathrm{ob}\,\CartSp$,
\begin{equation*}
    \iRHom_{\HZ}(\B^k\Disc A,\T)(U)\cong\RHom_\Z\left(A[k],A_d(U)[d+1]\right),
\end{equation*}
and:
\begin{enumerate}[label=(\arabic*),nosep]
    \item If $A$ is finite, $\tau_{\ge0}\iRHom_{\HZ}(\B^k\Disc A,\T)\cong\B^{d-k}\Disc\widehat A$, and biduality holds.
    \item If $A=U(1)^\delta$, so that $\B^k\Disc A=\B^k\flat U(1)$, the dual contains $\Hom_\Z(U(1)^\delta,\R/\Z)$ in degree $d-k$, and for $k\ge1$ biduality fails.
\end{enumerate}
\end{proposition}
\begin{proof}
The first statement is Lemma~\ref{lem:derived-pointwise-general} with $M=A[k]$ and $F=A_d[d+1]$, whose terms are acyclic on every Cartesian space.

For $\T=\Bnab{d}$ and $U$ contractible, $A_d(U)\cong\R/\Z[-1]\oplus M_U[-(d+1)]$ with $M_U:=\Omega^d(U)/d\Omega^{d-1}(U)$, non-canonically, by formality of complexes of abelian groups. Both $\R/\Z$ and $M_U$ are divisible, hence injective, so no $\Ext$ terms appear, and
\begin{equation}\label{eq:homotopy-gps-nonneg-trunc-magsym}
    \pi_j\,\tau_{\ge0}\iRHom_{\HZ}(\B^k\Disc A,\T)(U)\cong
    \begin{cases}
        \Hom_\Z(A,\R/\Z), & j=d-k,\\
        \Hom_\Z(A,M_U), & j=0,\ k=0,\\
        0, & \text{otherwise.}
    \end{cases}
\end{equation}
The summand $\R/\Z[-1]$ contributes in degree $j=d-k$, and $M_U[-(d+1)]$ in degree $j=-k$, which survives only for $k=0$.

(1) If $A$ is finite, then $\Hom(A,M_U)=0$, the dual is $\B^{d-k}\Disc\widehat A$, constant in $U$, and biduality holds pointwise by Pontryagin duality for finite groups.
(2) For $k\ge1$, \eqref{eq:homotopy-gps-nonneg-trunc-magsym} gives the derived dual $\B^{d-k}\Disc E$ with $E:=\Hom_\Z(U(1)^\delta,\R/\Z)$, and, applied once more, a double dual with $\pi_k\cong\Hom_\Z(E,\R/\Z)$. For an infinite abelian group $B$, $\left|\Hom_\Z(B,\R/\Z)\right|=2^{|B|}$ \cite[Item 24.47]{HewittRoss:1963}.
Hence $\pi_k$ of the double dual has cardinality $2^{2^{\mathfrak c}}>\mathfrak c=|U(1)|$, and the biduality map is not surjective on $\pi_k$.
\end{proof}

For the free factors $\B^{d-n}\flat U(1)$ of \eqref{eq:factorization}, we therefore use instead the resolved duals, which keep only the continuous characters, as expected on physical grounds. They are computed as follows.
\begin{proposition}[Resolved duals against $\Bnab{d}$]\label{prop:resolved-duals}
Let $n\ge1$ and $0\le k\le d$.
\begin{enumerate}[label=(\arabic*),nosep]
    \item $\iHom^\bullet(\UUf,A_n)$ is quasi-isomorphic to $\Z[0]$, through $1\mapsto\iota$, with $\iota:\UUf\hookrightarrow A_n$ the canonical inclusion.
    \item $\Hres(\flat\B^kU(1),\Bnab{d})\cong\B^{d-k}\Z$, and $\Hres(\B^k\Ss,\T)\cong\Omega^k\Hres(\Ss,\T)$ for $\ell+k\le d+1$, with $\B^k\Ss$ presented at level $\ell+k$ when $\Ss$ is presented at level $\ell$ by a complex $P_{\Ss}$ with $H^j(P_{\Ss})=0$ for $j>\ell$.
    \item For $T$ finitely generated torsion, $\Hres(\B^k\Disc T,\Bnab{d})\cong\B^{d-k}\Disc\Hom(T,U(1))$, which agrees with the derived dual.
    \item For $\Ss=\prod_{n=1}^d\B^{d-n}\left((\flat U(1))^{r_n}\times\Disc\widehat{T_n}\right)$, $\Hres(\Ss,\Bnab{d})\cong\prod_n\Disc\left(B^n(\Z^{r_n}\oplus T_n)\right)$, and the pairing, induced by $\iota$ on the free factors and by evaluation on the torsion factors, is perfect.
\end{enumerate}
\end{proposition}
\begin{proof}
Part (1) is proven in Appendix~\ref{app:dk-flat-circle} by explicit primitives, and parts (2)--(4) in Appendix~\ref{app:dk-resolved}.
\end{proof}
By (2) and (3), $(\flat\Ss)^\vee$ is discrete whenever $\flat\Ss$ is presented by (i) or (ii) of Definition~\ref{def:resolved-dual}, or by a finite product of these, so Proposition~\ref{prop:flat-refined}(c) applies. The perfectness in part (4) says that resolved duality is reflexive on these symmetries: $\Ss$ is the resolved dual of $\Hres(\Ss,\Bnab{d})$, with $\B^n\Z$ presented by $\Z$ at level $n$, realizing continuous Pontryagin duality between $U(1)$ and $\Z$ in families. Using these resolved duals, we next obtain a converse to Theorem~\ref{thm:duality}(4) for $\T=\Bnab{d}$ with finitely generated homotopy groups.
\begin{proposition}[Magnetic un-gauging for higher Pontryagin targets]\label{prop:ungauging-pontryagin}
Let $\T=\Bnab{d}$, $\mathsf{H}$ flat and $\mathsf{Y}=\B\mathsf{H}$. Let $\varphi:\B\mathsf{H}\xrightarrow{\cong}\Omega^\infty M$ with $M$ a connective, $d$-truncated $\HZ$-module with finitely generated homotopy, and choose isomorphisms $\pi_nM\cong\Z^{r_n}\oplus T_n$ with $T_n$ finite. Then the magnetic symmetry
\begin{equation}
    \Ss:=\prod_{n=1}^d\B^{d-n}\left((\flat U(1))^{r_n}\times\Disc\widehat{T_n}\right),
\end{equation}
with the resolved dual and the structure map constructed in the proof, un-gauges the electric gauging by $\mathsf{H}$ (Theorem~\ref{thm:duality}(3)).
\end{proposition}
\begin{proof}
Since $\B\mathsf{H}$ is connected, $\pi_0M=0$. By Remark~\ref{rmk:delooping-count}, $M$ is constant, and non-canonically $M\cong\prod_{n=1}^d\Sigma^nH(\pi_nM)$. Let $F_M$ be the corresponding direct sum of the complexes $F$ of the free and torsion blocks of Appendix~\ref{app:dk-blocks}, which presents $M$. Let $\varphi^{\mathrm{ad}}:\Zt[\B\mathsf{H}]\to M$ be the adjunct of $\varphi$ under $\Zt\dashv\Omega^\infty$, and let $\widetilde C_\bullet$ be the reduced normalized chain complex of $\B\mathsf{H}$. Under these Dold--Kan presentations, $\varphi^{\mathrm{ad}}$ is a chain map $p:\widetilde C_\bullet\to F_M$. The triangle identity $\Omega^\infty(\varphi^{\mathrm{ad}})\circ u=\varphi$ then says that the diagram
\begin{equation}\label{eq:ungauging-triangle}
\begin{tikzcd}[column sep=large]
    \B\mathsf{H} \arrow[r,"u"] \arrow[rr,bend right=20,"\varphi"'] & \DK_0\widetilde C_\bullet \arrow[r,"\DK_0(p)"] & \DK_0F_M\cong\Omega^\infty M
\end{tikzcd}
\end{equation}
commutes.

We present $\Ss$ by $P_{\Ss}=\bigoplus_n\left((\UUf)^{r_n}\oplus P_{\widehat{T_n}}\right)$, with the $n$-th summand at level $d-n+1$, and let $b$ be the sum of the free and torsion blocks with $F_M$ in place of $F$. The structure map is $i:=p^*\circ b$, with $p^*$ the precomposition with $p$. Its transpose is $i^t=b^t\circ p$, where $b^t$ presents the perfect pairing of Proposition~\ref{prop:resolved-duals}(4), so
\begin{equation}
    \evt_{\Ss}=\DK_0(b^t)\circ\DK_0(p)\circ u.
\end{equation}
The composite $\DK_0(p)\circ u$ is $\varphi$ by \eqref{eq:ungauging-triangle}, and $\DK_0(b^t):M\to\Hres(\Ss,\T)$ is the biduality map, an equivalence because the pairing is perfect. Since $\pi_0\Hres(\Ss,\T)=\pi_0M=0$, $\evt_{\Ss}$ lands in the neutral component $\B\Ghat$, and its restriction $e_0:\B\mathsf{H}\to\B\Ghat$ is an equivalence, which is condition (iii) of Theorem~\ref{thm:duality}(3).
\end{proof}
The symmetry $\Ss$ of the proposition is the product of the Pontryagin dual magnetic symmetries \cite[Remark 4.15(2)]{PerezLona:magnetic} of the homotopy groups of $\B\mathsf{H}$. Each free summand $\Z$ of $\pi_n\B\mathsf{H}$ contributes a flat circle $\B^{d-n}\flat U(1)$, as for the compact boson (Example~\ref{ex:c1-extensions}), and each finite summand its character group. As in \eqref{eq:factorization}, this product decomposition depends on $\varphi$ and on the chosen isomorphisms $\pi_nM\cong\Z^{r_n}\oplus T_n$.

\begin{remark}[$E_\infty$-linear duals against $\Bnab{d}$]\label{rmk:Einfty}
The symmetries of this article are $\HZ$-linear. A grouplike $E_\infty$-symmetry can, in addition, couple the charges to stable cohomology operations of the background, and its dual is the \textit{$E_\infty$-linear dual}. For an $\HZ$-module $\Ss$, it is the dual of the underlying connective spectrum, $\tau_{\ge0}\iRHom_{\mathbb{S}}(\Ss,\T)\cong\tau_{\ge0}\iRHom_{\HZ}(\HZ\wedge \Ss,\T)$. It differs from the $\HZ$-linear dual through the stable cohomology operations of positive degree, which mod $2$ are recorded by $\pi_*(\HZ\wedge H\mathbb{F}_2)$. Since $\pi_2(\HZ\wedge H\mathbb{F}_2)\cong\mathbb{F}_2$, for $d\ge2$ the pointwise computation of Proposition~\ref{prop:derived-pointwise} shows that the $E_\infty$-linear dual of $\Disc\widehat{\Z_2}$ against $\Bnab{d}$ contains an additional $\Z_2$ in degree $d-2$, which corresponds to $Sq^2$. This class is a coupling of the charges to $Sq^2$ of the background. Whereas the $\HZ$-linear dual is $\B^d\Disc\Z_2$, biduality fails for the $E_\infty$-linear one: the class in degree $d-2$ contributes $\Hom(\Z_2,\R/\Z)$ to $\pi_2$ of the double dual, while $\pi_2\Disc\widehat{\Z_2}=0$. We expect biduality and un-gauging to extend to grouplike $E_\infty$-symmetries only for a dualizing object that is not an $\HZ$-module (Section~\ref{ssec:invertible-boundary}).
\end{remark}

\subsection{The Hurewicz criterion for flat-mode gauging}\label{ssec:topological}
We now turn to gauging higher Pontryagin magnetic symmetries in the flat mode. By the factorization theorem \eqref{eq:factorization}, their backgrounds see the magnetic charges only through their integral homology, although the charges are a homotopy type. We therefore expect the magnetic map to be the Hurewicz map, and the magnetic kernel to consist of the homotopy that homology misses.
\begin{theorem}[Hurewicz criterion]\label{thm:hurewicz}
Let $\T=\Bnab{d}$ and $1\le m\le d$. Let $\X$ be such that $\shape\X$ is connected and its integral homology groups $H_n:=H_n(\shape\X;\Z)$ are finitely generated for $n\le m$. Here and below, products and sums over $n\le m$ run over $1\le n\le m$. We gauge in the flat mode, with the co-symmetry given by the truncation $\shape\X\to\mathsf{Y}:=\tau_{\le m}\shape\X$, and consider the magnetic symmetry
\begin{equation}
    \Ss_m:=\tau_{\ge d-m}\Mag_\T(\X)\subset[\mathsf{Y},\T]_*,
\end{equation}
with dual $\Ss_m^\vee:=\Hres(\Ss_m,\T)$ computed on any splitting of $\Ss_m$ into the factors of Definition~\ref{def:resolved-dual}. Then the following hold.
\begin{enumerate}[label=(\alph*)]
    \item There are equivalences
    \begin{equation}
        \Ss_m^\vee\cong\tau_{\le m}\Zt[\shape\X]\cong\prod_{n\le m}\Disc(B^nH_n),
    \end{equation}
    and the magnetic map $\evt$ is the truncated Hurewicz map.
    \item The dual electric symmetry is
    \begin{equation}
        \Ghat\cong\prod_{n\le m}\Disc(B^{n-1}H_n),
    \end{equation}
    where the equivalence underlies an equivalence of $\HZ$-modules. It is a product of global electric $(n-1)$-form symmetries, each dual to a magnetic $(d-n-1)$-form symmetry.
    \item The magnetic kernel is trivial, $\Kk\cong*$, if and only if the Hurewicz map $\pi_n\to H_n$ is an isomorphism for all $n\le m$.
\end{enumerate}
The first equivalence in (a) is induced by the adjunct of $\evt$ under $\Zt\dashv\Omega^\infty$. The second equivalence in (a) and the product decomposition in (b) are non-canonical, while the homotopy sheaves $\pi_{n-1}\Ghat\cong H_n$ are canonical (Remark~\ref{rmk:canonical-sub}).
\end{theorem}
We prove Theorem~\ref{thm:hurewicz} in three steps, keeping its notation and hypotheses and writing $t:\shape\X\to\mathsf{Y}$ for the truncation. The symmetry $\Ss_m$ is defined through the backgrounds on all of $\shape\X$, while its gauging uses the charges $\mathsf{Y}$. Lemma~\ref{lem:truncated-charges} identifies $\Ss_m$ canonically with backgrounds on $\mathsf{Y}$, Lemma~\ref{lem:hurewicz-structure-map} presents its structure map at chain level, and Lemma~\ref{lem:hurewicz-magnetic-map} computes the resulting magnetic map.

\begin{lemma}[Backgrounds on the truncated charges]\label{lem:truncated-charges}
\begin{enumerate}[label=(\roman*),nosep]
    \item $H_n(t)$ is an isomorphism for $n\le m$ and surjective for $n=m+1$. In particular, $\tau_{\le m}\Zt[t]:\tau_{\le m}\Zt[\shape\X]\to\tau_{\le m}\Zt[\mathsf{Y}]$ is an equivalence.
    \item The restriction $t^*:[\mathsf{Y},\T]_*\to\Mag_\T(\X)$ is an isomorphism on $\pi_j$ for $j\ge d-m$ and, when $m<d$, injective on $\pi_{d-m-1}$. Hence $\tau_{\ge d-m}(t^*)$ is a canonical equivalence $\tau_{\ge d-m}[\mathsf{Y},\T]_*\cong\Ss_m$, and the inclusion $\Ss_m\subset[\mathsf{Y},\T]_*$ of the theorem is its inverse followed by the connective cover.
\end{enumerate}
\end{lemma}
\begin{proof}
(i) The truncation is an isomorphism on $\pi_n$ for $n\le m$, and $\pi_{m+1}\mathsf{Y}=0$, so $t$ is $(m+1)$-connected. Hence $H_n(t)$ is an isomorphism for $n\le m$ and surjective for $n=m+1$. Since $\pi_n\Zt[\mathsf{W}]\cong\widetilde H_n(\mathsf{W})$, $\tau_{\le m}\Zt[t]$ is an isomorphism on all homotopy sheaves.

(ii) By the factorization theorem, $\pi_{d-n}[\mathsf{W},\T]_*\cong\widehat{H_n(\mathsf{W};\Z)}$ for $1\le n\le d$, naturally in the pointed connected $\mathsf{W}$, and all other homotopy sheaves vanish. Hence $\pi_{d-n}(t^*)$ is the Pontryagin dual of $H_n(t)$. Since $U(1)$ is divisible, $\widehat{(-)}=\Hom(-,U(1))$ is exact, and (i) gives an isomorphism for $n\le m$ and an injection for $n=m+1$. With $j=d-n$, this is the claim on $\pi_j$. A map that is an isomorphism on $\pi_j$ for $j\ge d-m$ induces an equivalence of $(d-m)$-connective covers.
\end{proof}

Unlike Lemma~\ref{lem:truncated-charges}, the chain-level presentation of the structure map, which we need to compute the resolved dual of $\Ss_m$, requires choices. We now choose isomorphisms $H_n\cong\Z^{r_n}\oplus T_n$ for $n\le m$, with $T_n\cong\bigoplus_j\Z/e_{n,j}\Z$ finite, and the corresponding finite free resolutions of $H_n[n]$,
\begin{equation}\label{eq:hurewicz-resolution}
    F^{(n)}:=\Z^{r_n}[n]\oplus\bigoplus_j\left[\Z\xrightarrow{e_{n,j}}\Z\right][n],\qquad F:=\bigoplus_{n\le m}F^{(n)}.
\end{equation}
We then present $\Ss_m$ factorwise by the complexes of Definition~\ref{def:resolved-dual},
\begin{equation}\label{eq:hurewicz-presentation}
    P_{\Ss_m}:=\bigoplus_{n\le m}\left((\UUf)^{r_n}\oplus P_{\widehat{T_n}}\right),\qquad P_{\widehat{T_n}}:=\bigoplus_j\left[\Z\xrightarrow{e_{n,j}}\Z\right],
\end{equation}
with the $n$-th summand at level $d-n+1$, so that it presents the delooping $\B^{d-n}\left((\flat U(1))^{r_n}\times\Disc\widehat{T_n}\right)$, using $\bigoplus_j\widehat{\Z/e_{n,j}\Z}\cong\widehat{T_n}$.

\begin{lemma}[Chain-level structure map of $\Ss_m$]\label{lem:hurewicz-structure-map}
Let $b$ be the chain map given on the summands of \eqref{eq:hurewicz-presentation} by
\begin{equation}\label{eq:hurewicz-blocks}
    b:=\bigoplus_{n\le m}\left(\bigoplus_{z}i_z\oplus\bigoplus_ji_{e_{n,j}}\right),
\end{equation}
where $z$ runs over the generators of $\Z^{r_n}[n]$, $i_z$ is the free block of Appendix~\ref{app:dk-blocks}, and $i_{e_{n,j}}$ is the torsion block for the summand $\left[\Z\xrightarrow{e_{n,j}}\Z\right][n]$ of $F^{(n)}$. Let $\widetilde C_\bullet$ be the reduced normalized chain complex of $\mathsf{Y}$. There is a chain map $p:\widetilde C_\bullet\to F$ such that $H_n(p)$ is the chosen isomorphism for $n\le m$. The chain map which on the $n$-th summand is
\begin{equation}\label{eq:hurewicz-structure-map}
    i:=p^*\circ b:P_{\Ss_m}\longrightarrow\widetilde C^\bullet(\mathsf{Y};A_d)[n],
\end{equation}
with $p^*:\iHom^\bullet(F,A_d)[n]\to\widetilde C^\bullet(\mathsf{Y};A_d)[n]$ the precomposition with $p$, is a resolved structure map of $\Ss_m$ on the charges $\mathsf{Y}$. On $\pi_{d-n}$, the map $p^*$ induces the Pontryagin dual of $H_n(p)$.
\end{lemma}
\begin{proof}
Let $\widetilde C_\bullet\cong\bigoplus_nR^{(n)}$ be the splitting of \cite[Lemma 4.4]{PerezLona:magnetic}, with projections $\mathrm{pr}_n$. Each $R^{(n)}$ is a free resolution of $H_n[n]$, so the chosen isomorphism $H_n\cong\Z^{r_n}\oplus T_n$ lifts to a chain map $\phi_n:R^{(n)}\to F^{(n)}$. The map $p:=\bigoplus_{n\le m}\phi_n\,\mathrm{pr}_n$ has the sought effect on the homology.

By Lemma~\ref{lem:cochain-model}, applied to the $\infty$-groupoid underlying the discrete object $\mathsf{Y}$, the chain map $i$ is a resolved structure map of the map of stacks $s:=\chi_{\Disc\mathsf{Y}}\circ\DK(i):\DK(P_{\Ss_m})\to[\mathsf{Y},\T]_*$, and it remains to identify $s$ with the structure map of $\Ss_m$. On $\pi_{d-n}$, the blocks send $U(1)^{r_n}\times\widehat{T_n}$ isomorphically onto $\widehat{H_n(F)}$, the free block by $\theta\mapsto(z\mapsto(-1)^n\theta)$ and the torsion block by $\xi\mapsto\xi$. Composed with $p^*$, this is an isomorphism onto $\pi_{d-n}[\mathsf{Y},\T]_*\cong\widehat{H_n(\mathsf{Y})}$ for $n\le m$. The source of $s$ has homotopy only in degrees $d-n$ with $1\le n\le m$, so $s$ factors uniquely through $\tau_{\ge d-m}[\mathsf{Y},\T]_*$, and the factorization is an isomorphism on all homotopy sheaves. By Lemma~\ref{lem:truncated-charges}(ii), $s$ is the inclusion $\Ss_m\subset[\mathsf{Y},\T]_*$, up to the equivalence $\DK(P_{\Ss_m})\cong\Ss_m$ that it defines. This equivalence depends on the choices in \eqref{eq:hurewicz-resolution}.
\end{proof}

\begin{lemma}[Truncated Hurewicz map as magnetic map of $\Ss_m$]\label{lem:hurewicz-magnetic-map}
Let $i$ be the resolved structure map \eqref{eq:hurewicz-structure-map}. Then $\Hres(\Ss_m,\T)\cong\prod_{n\le m}\Disc(B^nH_n)$, and $H_n(i^t):\widetilde H_n(\mathsf{Y})\to\pi_n\Hres(\Ss_m,\T)$ is an isomorphism for $n\le m$. Hence the resolved magnetic map factors as
\begin{equation}\label{eq:hurewicz-factorization}
    \evt_{\Ss_m}\cong\left(\Omega^\infty\tau_{\le m}\Zt[\mathsf{Y}]\xrightarrow{\ w\ }\Hres(\Ss_m,\T)\right)\circ\tau_{\le m}\circ u,
\end{equation}
with $w$ an equivalence and $\pi_n(u)$ the Hurewicz map $\pi_n\mathsf{Y}\to H_n(\mathsf{Y})$. Every resolved structure map on $P_{\Ss_m}$ that presents the same map of stacks admits such a factorization, though possibly with another equivalence $w$.
\end{lemma}
\begin{proof}
The first claim is Proposition~\ref{prop:resolved-duals}(4), with $r_n=0$ and $T_n=0$ for $n>m$, and the chosen isomorphisms $H_n\cong\Z^{r_n}\oplus T_n$. In particular, $\Hres(\Ss_m,\T)$ is $m$-truncated.

The transpose of $i=p^*\circ b$ is $i^t=b^t\circ p$. On the free blocks, $b^t$ sends each generator $z$ to $\iota$, the generator of $H^0\iHom^\bullet(\UUf,A_d)\cong\Z$ (Proposition~\ref{prop:resolved-duals}(1)). On the torsion blocks, it sends $x$ to $\pm$ the evaluation, the generator of $H^0\iHom^\bullet(P_{\widehat T},A_d)\cong T$ (Proposition~\ref{prop:resolved-duals}(3)). Hence $H_n(b^t)$ is an isomorphism $H_n(F)\to\pi_n\Hres(\Ss_m,\T)$, and so is $H_n(i^t)=H_n(b^t)\circ H_n(p)$ for $n\le m$.

By Definition~\ref{def:resolved-coupling}, $\evt_{\Ss_m}=\DK_0(i^t)\circ u$, with $\DK_0\widetilde C_\bullet\cong\Omega^\infty\Zt[\mathsf{Y}]$ and $\pi_n\DK_0(i^t)=H_n(i^t)$. Since the target is $m$-truncated, $\DK_0(i^t)$ factors uniquely through $\tau_{\le m}$, and the factor $w$ is an isomorphism on every homotopy sheaf, hence an equivalence. The Dold--Thom unit $u$ is the Hurewicz map on homotopy (Appendix~\ref{app:dk-spectra}). For another resolved structure map $i'$ presenting the same map of stacks, Lemma~\ref{lem:robust}, applied factorwise, gives $H_n(i'^t)=H_n(i^t)$, and the same argument applies.
\end{proof}

We can now prove the main theorem of this subsection.

\begin{proof}[Proof of Theorem~\ref{thm:hurewicz}]
(a) By Lemma~\ref{lem:hurewicz-structure-map}, the structure map of $\Ss_m$ is presented on $P_{\Ss_m}$, so $\Ss_m^\vee=\Hres(\Ss_m,\T)$. Lemma~\ref{lem:hurewicz-magnetic-map} and Lemma~\ref{lem:truncated-charges}(i) give
\begin{equation}
    \Ss_m^\vee\cong\tau_{\le m}\Zt[\mathsf{Y}]\cong\tau_{\le m}\Zt[\shape\X]\cong\prod_{n\le m}\Disc(B^nH_n),
\end{equation}
where the last equivalence depends on the chosen isomorphisms $H_n\cong\Z^{r_n}\oplus T_n$. By \eqref{eq:hurewicz-factorization}, $\evt$ is the truncated Hurewicz map, up to the equivalence $w$.

(b) By (a), $\Ss_m^\vee$ is connected, since $\widetilde H_0(\shape\X)=0$. Looping the splitting of (a), which is an equivalence of $\HZ$-modules by Proposition~\ref{prop:resolved-duals}(4), gives $\Ghat\cong\prod_{n\le m}\Disc(B^{n-1}H_n)$ with canonical homotopy sheaves $\pi_{n-1}\Ghat\cong H_n(\shape\X)$. By Theorem~\ref{thm:duality}(1), $\X^{\Ss}\to\X$ is $\Ghat$-principal and $\X^{\Ss}\dslash\Ghat\cong\X$. The subgroup $\Disc(B^{n-1}H_n)$ is discrete, hence flat, so it acts on $\X^{\Ss}$ as a global electric $(n-1)$-form symmetry, dual to the magnetic $(d-n-1)$-form symmetry $\B^{d-n}\Disc\widehat{H_n}$ of \eqref{eq:factorization}.

(c) Since $w$ in \eqref{eq:hurewicz-factorization} is an equivalence, $\Kk\cong\fib(\tau_{\le m}\circ u)$, independently of $w$. The map $\tau_{\le m}\circ u$ is $\Disc(h)$ for the truncated Hurewicz map $h:\mathsf{Y}\to\Omega^\infty\tau_{\le m}\Zt[\mathsf{Y}]$ of connected $m$-truncated $\infty$-groupoids, so $\Kk\cong\Disc\fib(h)$. Hence $\Kk\cong*$ if and only if $\pi_n(h)$ is an isomorphism for $1\le n\le m$. The map $\pi_n(h)$ is the Hurewicz map of $\mathsf{Y}$, which agrees with that of $\shape\X$ for $n\le m$, by naturality and Lemma~\ref{lem:truncated-charges}(i).
\end{proof}

\begin{corollary}[Magnetic gauging of $\B G$]\label{cor:hurewicz-BG}
In Theorem~\ref{thm:hurewicz}, let $\X=\B G$ for a discrete group $G$ with finitely generated abelianization $G^{ab}$, and let $m=1$. Then $\X^{\Ss}\cong\B[G,G]$ and $\Ghat\cong G^{ab}$, and un-gauging holds if and only if $G$ is abelian.
\end{corollary}
\begin{proof}
Since $\X=\B G$ is discrete and $1$-truncated, $\eta^{\smallshape}_{\X}$ and $\corho$ are equivalences, $\mathsf{Y}\cong\X$, and $\X^{\Ss}\cong \Kk$. By Theorem~\ref{thm:hurewicz}(a), $\Ss_1^\vee\cong\B G^{ab}$ with no choice involved, and $\evt\cong\B\phi$ for a surjection $\phi:G\to G^{ab}$, the abelianization up to an automorphism of $G^{ab}$. Hence $\Kk\cong\B[G,G]$, and $\Ghat\cong G^{ab}$ by Theorem~\ref{thm:hurewicz}(b). For $\X=*\dslash G$, Theorem~\ref{thm:duality}(3) shows that un-gauging holds if and only if $\Kk\cong*$, that is, if and only if $G$ is abelian.
\end{proof}

\begin{remark}[$\Pic(\Rep G)$]\label{rmk:pic-rep}
Let $d=2$ and $G$ finite. Pure $G$ gauge theory has the non-invertible dual symmetry $\Rep(G)$, and gauging $\Rep(G)$ returns the theory before the $G$-gauging \cite[Sections 2.2 and 3.4.4]{Bhardwaj:2017xup}. The invertible objects of $\Rep(G)$ are its one-dimensional representations, so $\Pic(\Rep G)\cong\Hom(G,U(1))\cong\widehat{G^{ab}}$. This is the magnetic $0$-form symmetry $\Ss_1=\B\widehat{G^{ab}}$ of the corollary, so gauging it gives $[G,G]$ gauge theory, while gauging all of $\Rep(G)$ removes the gauge field. The magnetic kernel $\Kk\cong\B[G,G]$ thus consists of the holonomies that only the higher-dimensional representations can detect, and it vanishes exactly when all irreducible representations of $G$ are one-dimensional. At the other extreme, for $G$ perfect, such as $A_5$, $\Ss_1$ is trivial and only the trivial representation is invertible. We examine perfect gauge groups in \cite{PerezLona:applications}.
\end{remark}

\begin{remark}[The double dual as a split abelianization]\label{rmk:double-dual}
Since $\Ss_m$ consists of backgrounds for the charges, $\Ss_m^\vee$ is a double dual of $\mathsf{Y}$. As the pairing with $\T$ is $\HZ$-linear, we expect an abelianization of $\mathsf{Y}$ rather than $\mathsf{Y}$ itself. Theorem~\ref{thm:hurewicz}(a) confirms this: $\Ss_m^\vee\cong\tau_{\le m}\Zt[\shape\X]$ is the universal $m$-truncated $\HZ$-module under $\shape\X$, with unit given by $\evt$ composed with the truncation $\shape\X\to\mathsf{Y}$. The nonabelian part of $\pi_1$, the $\pi_1$-action on higher homotopy and the $k$-invariants of $\mathsf{Y}$ are lost in $\evt$. Each of these forces $\Kk\not\cong*$, since by part (c) $\Kk\cong*$ makes $\mathsf{Y}\cong \Ss_m^\vee$ split. Conversely, $\Kk\not\cong*$ can occur without any of them: for $\X=\B^2\Z_2$ and $m=4\le d$, the charges $\mathsf{Y}$ have a single homotopy group, but $H_4\cong\Z_4$ while $\pi_4=0$, so $\Kk\cong\B^3\Z_4$ (Remark~\ref{rmk:kernel-homotopy}). The $\pi_1$-action and the $k$-invariants that are not stable cohomology operations also obstruct an invertible Pontryagin-dual higher group built from the Postnikov data of $\mathsf{Y}$ \cite[Section IV]{Pace:2023mdo}, where the case of the $\pi_1$-action is stated as an expectation. Stable $k$-invariants do not, but they still force $\Kk\not\cong*$ here, because the dual is $\HZ$-linear (Remark~\ref{rmk:delooping-count}).

For the gauged theory, part (b) says that the dual electric symmetry is the loop object of the abelianization $\tau_{\le m}\Zt[\mathsf{Y}]$, and not $\Omega\mathsf{Y}$, which carries the $k$-invariants of $\mathsf{Y}$.
\end{remark}

\begin{remark}[Canonical versus split sub-symmetries]\label{rmk:canonical-sub}
The symmetry $\Ss_m=\tau_{\ge d-m}\Mag_\T(\X)$ is a connective cover and is therefore canonical, as are the Postnikov filtrations of $\Ss_m$ and $\Ghat$ with layers $\B^{d-n}\Disc\widehat{H_n}$ and $\Disc(B^{n-1}H_n)$, whereas their splittings into products in \eqref{eq:factorization} and Theorem~\ref{thm:hurewicz}(b) are not. Two splittings differ by an automorphism that is the identity on homotopy sheaves. Since $\Ext^{\ge2}_\Z=0$, its only nontrivial components are maps between adjacent factors, so the splittings of $\Ss_m$ form a torsor under $\bigoplus_{n=2}^m\Ext^1_\Z(\widehat{H_n},\widehat{H_{n-1}})$, and those of $\Ghat$ under $\bigoplus_{n=1}^{m-1}\Ext^1_\Z(H_n,H_{n+1})$. Both groups vanish if $H_k$ is torsion-free for $1\le k\le m-1$, since then $H_k$ is free and $\widehat{H_k}$ is divisible, hence injective. Only the top-degree factors, $\tau_{\ge d-1}\Ss_m$ and $\tau_{\ge m-1}\Ghat\cong\Disc(B^{m-1}H_m)$, are canonical subgroups. Even so, gauging all of $\Ss_m$ uses only the canonical map $\evt$, so $\Kk$, $\X^{\Ss}$ and the action of $\Ghat$ are independent of the splitting. A splitting is needed only to gauge a single factor of \eqref{eq:factorization}, or to single out the global $(n-1)$-form symmetry $\Disc(B^{n-1}H_n)$ inside $\Ghat$ for $n<m$.

Concretely, a splitting fixes the topological charge that each factor couples to. The charge of the $\widehat{H_n}$ factor is defined only up to torsion classes of degree $n$ arising from $H_{n-1}$. Gauging a single factor sets its charge to zero, so different splittings select different topological sectors. For instance, let $d\ge2$ and $\X=S^2\times\B\Z_2$, the $\mathbb{CP}^1$ model times $\Z_2$ gauge theory, with $S^2$ flux $c$ and $\Z_2$ holonomy $a$. The magnetic $U(1)$ $(d-3)$-form symmetry $\B^{d-2}\flat U(1)$ can couple to $c$ or to $c+\beta a$, with $\beta$ the Bockstein. Both choices split $\Ss_2$, since $\beta a$ vanishes on $H_2$. Gauging it keeps the sectors with $c=0$ in the first case, and those with $c=\beta a$ in the second. By Theorem~\ref{thm:duality}(2), the gauged shapes are the circle bundles over $\shape\X$ with Chern classes $c$ and $c+\beta a$. The first is $S^3\times B\Z_2$, with $H^4(-;\Z)\cong\Z_2$, while the second has $H^4(-;\Z)=0$ by the Gysin sequence.
\end{remark}

The following examples make the Hurewicz criterion explicit for finite abelian gauge theories, inside and beyond the range in which the gauging can be undone.

\begin{example}[Flat-mode gauging of finite abelian gauge theories]\label{ex:topological}
Let $\X=\B A$ with $A$ a nontrivial finite abelian group, so that $\pi_1=H_1=A$ and $\pi_n=0$ for $n\ge2$. All duals are torsion, so the derived and resolved duals agree (Proposition~\ref{prop:resolved-duals}(3)). By Theorem~\ref{thm:hurewicz}(c), $\Kk\cong*$, that is, un-gauging holds, if and only if $H_n(BA)=0$ for $2\le n\le m$. Since $H_2(BA)\cong\Lambda^2A$, and $H_3(BA)$ contains $H_3(B\Z_k)\cong\Z_k$ for every cyclic summand $\Z_k$ of $A$, this holds if and only if $m=1$, or $m=2$ and $A$ is cyclic. For $m=1$, $\Ss_1$ is the dual symmetry of Remark~\ref{rmk:quantum-symmetries}.
\end{example}

\begin{example}[Over-gauging $\Z_2$ gauge theory]\label{ex:over-gauging}
Let $\X=\B\Z_2$, $d\ge3$ and $m=3$. Then $H_1=H_3=\Z_2$ and $H_2=0$, so $\Ss_3$ is the product of the magnetic $(d-2)$-form $\Z_2$ symmetry and a magnetic $(d-4)$-form $\Z_2$ symmetry $\Ss^{(3)}:=\B^{d-3}\Disc\widehat{H_3}$, whose background $b$ couples to the $\Z_2$ gauge field $a$ through $\exp(\pi i\int b\cup a^3)$. For $d=3$, $b$ is the Dijkgraaf--Witten twist. Since $H_2=0$, the $\Ext$ groups of Remark~\ref{rmk:canonical-sub} vanish, so the splitting is unique and each factor can be gauged alone.

Gauging $\Ss^{(3)}$ alone is itself an electric gauging, since besides removing the sectors with $a^3\neq0$ it adds a gauge field. A gauged field carries a trivialization $a^3=\delta c$, with $c$ a $2$-cochain defined up to $2$-cocycles, which is a new $\Z_2$ $2$-form gauge field. Indeed, $\X^{\Ss^{(3)}}\cong\fib(a^3)$ is connected, so $\X^{\Ss^{(3)}}\cong\B\mathbb{G}=*\dslash\mathbb{G}$ for the $2$-group $\mathbb{G}:=\fib(\Omega a^3:\Z_2\to\B^2\Z_2)$, with $\pi_0\mathbb{G}=\pi_1\mathbb{G}=\Z_2$ and Postnikov class $a^3$. Gauging $\Ss^{(3)}$ thus replaces the gauge group $\Z_2$ by its extension $\mathbb{G}$. The dual symmetry $\Ghat\cong\B^2\Z_2$ shifts $c$ by cocycles, and gauging it electrically removes $c$ again, $\B\mathbb{G}\dslash\B^2\Z_2\cong\B\Z_2$ (Theorem~\ref{thm:duality}(1)).

Gauging all of $\Ss_3$ also imposes $a=\delta\lambda$. Then $c$ and the trivialization of $a^3$ induced by $\lambda$ differ by a $2$-cocycle, again a $2$-form gauge field, and $\X^{\Ss_3}\cong\Kk\cong\B^2\Z_2$ by Remark~\ref{rmk:kernel-homotopy}. Compared with the round trip of Example~\ref{ex:topological}, the $\Z_2$ gauge field is replaced by a $2$-form gauge field instead of being removed.
\end{example}

\begin{remark}[Un-gauging below the lowest Hurewicz failure]\label{rmk:hurewicz-degree}
The criterion of Theorem~\ref{thm:hurewicz}(c) is a condition on the whole symmetry $\Ss_m$, on the charges $\tau_{\le m}\shape\X$. If $n\ge2$ is the lowest degree in which the Hurewicz map is not an isomorphism, then $\Kk\cong*$ for $\Ss_{m'}$ with $1\le m'<n$, while $\Kk\not\cong*$ for $\Ss_m$ with $n\le m\le d$. When $\shape\X$ is already $m'$-truncated, a smaller symmetry $\Ss_{m'}$ can therefore un-gauge where a larger $\Ss_m$ over-gauges, as Examples~\ref{ex:topological} and~\ref{ex:over-gauging} showed for $\B\Z_2$ ($m'=1$ versus $m=3$). Similarly, for Maxwell theory $\X=\B_\nabla U(1)$ with $d\ge4$, the charges $\tau_{\le m}\shape\X\cong\B^2\Z$ do not depend on $m\ge2$, and the Hurewicz map is an isomorphism in degrees $\le3$. Hence the symmetry $\Ss_2$ of $c_1$ has $\Kk\cong*$ and yields the $\R$-connections of Example~\ref{ex:c1-extensions}(i), whereas $\Ss_4$ also includes the factor $\B^{d-4}\flat U(1)$ coupled to $c_1^2$ (for $d=4$, the constant $\theta$-angle of $c_1^2$), giving $\Kk\cong\B^3\Z$ since $H_4\cong\Z$ while $\pi_4=0$ (Remark~\ref{rmk:kernel-homotopy}).

By the same token, the un-gauging symmetry of Proposition~\ref{prop:ungauging-pontryagin} need not be of the form $\Ss_m$ at all. For $d\ge3$ and $\B\mathsf{H}=\B\Z_2\times\B^3\Z_2$, the Hurewicz map fails in degree $3$, where $\pi_3\cong\Z_2$ and $H_3\cong\Z_2^2$, so no $\Ss_m$ un-gauges the electric gauging by $\mathsf{H}$, whereas the proposition does so with a sub-symmetry of $\Ss_3$ determined by the $\HZ$-module structure $\varphi$.
\end{remark}

\subsection{Comparison with modified topological sectors}\label{ssec:modified-sectors}
To connect with other approaches in the literature, we now compare the flat-mode gauging with the modified topological sectors of \cite{Dierigl:2026sok}, which build on \cite{Seiberg:2010qd,Tanizaki:2019rbk}. There, a characteristic class $\alpha\in H^m(BG;A)$ of a gauge theory is trivialized by replacing $BG$ with the homotopy fiber \cite[Section 3.1]{Dierigl:2026sok}
\begin{equation}
    Q:=\fib\left(\alpha:BG\longrightarrow K(A,m)\right).
\end{equation}
In the Green--Schwarz mechanism, $Q$ with $A=\Z$ and $m=p+1$ is the classifying space of a gauge field together with a $p$-form field $H$ with modified Bianchi identity $dH=\alpha$ \cite[Section 2.2, Equations 2.8--2.9]{Saito:2025idl}, and $A=\Z_k$ corresponds to a discrete $\Z_k$-valued $p$-form field \cite[Section 6]{Saito:2025idl}. We show that $Q$ is the shape of the gauged fields of a canonical magnetic symmetry coupled to $\alpha$ (Proposition~\ref{prop:modified-sectors}). The gauged fields carry information that $Q$ does not see, such as the $\R$-connections of Example~\ref{ex:c1-extensions}, and for constraints of degree $d+1$ the converse holds (Remark~\ref{rmk:ms-dimension}). Throughout, $A$ is a finitely generated abelian group, and $\B^mA$ denotes the discrete object $\B^m\Disc A$.

\begin{proposition}[Modified topological sectors]\label{prop:modified-sectors}
Let $\T=\Bnab{d}$, $1\le m\le d$, and let $\alpha:\shape\X\to\B^mA$ be a magnetic co-symmetry. Let $\Ss_\alpha:=\tau_{\ge d-m}[\B^mA,\T]_*$, coupled to the charges $\B^mA$ by the inclusion, with the resolved dual. We write $\Kk$, $\Ghat$ and $\X^{\Ss}$ for its magnetic kernel, dual electric symmetry and gauged fields.
\begin{enumerate}[label=(\alph*)]
    \item $\Ss_\alpha^\vee\cong\B^mA$, the magnetic map is an equivalence, $\Kk\cong*$, and $\X^{\Ss}\cong\fib(\alpha\circ\eta^{\smallshape}_{\X}:\X\to\B^mA)$. In particular, $\shape(\X^{\Ss})\cong\fib(\alpha)$. If $\shape\X\cong BG$, this is the space $Q$.
    \item $\Ghat\cong\B^{m-1}A$, the map $\X^{\Ss}\to\X$ is $\Ghat$-principal, and $\X^{\Ss}\dslash\Ghat\cong\X$. Applying $\shape$ gives a principal fibration $K(A,m-1)\to\shape(\X^{\Ss})\to\shape\X$.
    \item Let $c:\shape\X\to\B^m\Z$ be a co-symmetry, so that $\Ss_c\cong\B^{d-m}\flat U(1)$. For $\alpha=n\cdot c$ with $n\ge1$, the $\Ss_\alpha$-gauged fields are the gauged fields of $\Ss_c$ coupled to $c$ through $\theta\mapsto n\theta$. For $\alpha$ the reduction of $c$ mod $n$, they are the gauged fields of the subgroup $\B^{d-m}\Disc\widehat{\Z_n}\subset\B^{d-m}\flat U(1)$, with $\widehat{\Z_n}\subset U(1)$ the $n$-th roots of unity, coupled to $c$.
\end{enumerate}
\end{proposition}
\begin{proof}
(a) The charges $\B^mA$ are discrete, connected and $m$-truncated, and the Hurewicz map of $K(A,m)$ is an isomorphism in degrees $k\le m$. Hence $\Ss_\alpha$ is the symmetry $\Ss_m$ of Theorem~\ref{thm:hurewicz} for the charges $\B^mA$, and parts (a) and (c) of the theorem give $\Ss_\alpha^\vee\cong\tau_{\le m}\Zt[\B^mA]\cong\B^mA$, with the truncated Hurewicz map as magnetic map, an equivalence, and $\Kk\cong*$. By Lemma~\ref{lem:pasting}, $\X^{\Ss}\cong\fib(\evt_{\Ss}\circ\alpha\circ\eta^{\smallshape}_{\X})\cong\fib(\alpha\circ\eta^{\smallshape}_{\X})$. As $\Ss_\alpha^\vee$ is discrete, Theorem~\ref{thm:duality}(2) gives $\shape(\X^{\Ss})\cong\fib(\alpha)$.

(b) By Theorem~\ref{thm:duality}(1), $\X^{\Ss}\to\X_0$ is $\Ghat$-principal with $\Ghat=\Omega \Ss_\alpha^\vee\cong\B^{m-1}A$, and $\X_0=\X$ since $\Ss_\alpha^\vee$ is connected. Since $\shape$ preserves homotopy quotients, $\shape(\X^{\Ss}\dslash\Ghat)\cong\shape(\X^{\Ss})\dslash\shape\Ghat$. With $\shape\Ghat\cong K(A,m-1)$, this gives the principal fibration.

(c) Write $\alpha=\B^mf\circ c$ with $f:\Z\to A$ either multiplication by $n$ or the reduction $\Z\to\Z_n$. Presenting $\B^mf$ by $f$ on constant complexes, Lemma~\ref{lem:X-level}(b) shows that the magnetic map of $\Ss_\alpha$ with the structure map $[\B^mf,\T]_*\circ i$ on the charges $\B^m\Z$ is $\evt_{\Ss_\alpha}\circ\B^mf$. Both descriptions therefore have the same map $q$, and Lemma~\ref{lem:pasting} identifies their gauged fields. The map $[\B^mf,\T]_*$ preserves the connective covers $\tau_{\ge d-m}$. On $\pi_{d-m}$ it is $\Hom(f,U(1))$, which is $\theta\mapsto n\theta$ on $U(1)$ for $f=n$, and the inclusion of the $n$-th roots of unity $\widehat{\Z_n}\hookrightarrow U(1)$ for the reduction.
\end{proof}

\begin{corollary}[Group extensions from gauged classifying stacks]\label{cor:extension}
In the setting of Proposition~\ref{prop:modified-sectors}, let $2\le m\le d$ and $\X=\B G$ for a group object $G$. Then $\X^{\Ss}\cong\B G'$ for an extension of group objects
\begin{equation}
    1\longrightarrow\B^{m-2}A\longrightarrow G'\longrightarrow G\longrightarrow1,
\end{equation}
and $\B G'\dslash\B^{m-1}A\cong\B G$.
\end{corollary}
\begin{proof}
Since $\B G$ is connected and $\pi_1\B^mA=0$ for $m\ge2$, the fiber $\X^{\Ss}$ of Proposition~\ref{prop:modified-sectors}(a) is connected, so $\X^{\Ss}\cong\B G'$ with $G':=\Omega\X^{\Ss}$. Looping the fiber sequence $\B^{m-1}A\to\B G'\to\B G$ gives the extension, as $\B^{m-1}A$ is connected, and part (b) of the proposition gives the quotient.
\end{proof}

\begin{example}[Gauging the magnetic symmetry of $c_1$]\label{ex:c1-extensions}
Let $d\ge2$ and $\X=\B_\nabla U(1)$, presented by the additive Deligne complex $A_1=[\Z\hookrightarrow\R\xrightarrow{d}\Omega^1]$ at level $2$, and let $\alpha=\B^2f\circ c_1$ for $f:\Z\to A$. The map $\alpha\circ\eta^{\smallshape}_{\X}$ is $\B^2f\circ I$, where $I$ is presented by the projection of $A_1$ onto its term $\Z$. We compute $\X^{\Ss}\cong\fib(\B^2f\circ I)$ of Proposition~\ref{prop:modified-sectors}(a) as the cocone of the corresponding map of complexes.
\begin{enumerate}[label=(\roman*),nosep]
    \item \textit{Times $1$}, $f=\mathrm{id}$. By Lemma~\ref{lem:I-refinement}, $\X^{\Ss}\cong\fib(I)\cong\B_\nabla\R$, the stack of $\R$-connections, presented by the kernel $[0\to\R\to\Omega^1]$ of the projection. Its shape is $*$, the space $Q\cong B\R\cong*$ of \cite[Equations 3.17--3.18]{Dierigl:2026sok}, where it is already noted that the theory is not trivial because it still contains these topologically trivial gauge fields. The dual electric symmetry $\Ghat\cong\B\Z$ acts, and $\B_\nabla\R\dslash\B\Z\cong\B_\nabla U(1)$ by Proposition~\ref{prop:modified-sectors}(b). This addresses the point of \cite[Footnote 24]{Dierigl:2026sok} on calling topologically trivial fields $\R$ gauge fields. The $\R$-connections have no topological sectors and no large gauge transformations of their own, and the large gauge transformations of $\B_\nabla U(1)$ act on them through $\Ghat$. On a manifold $\Sigma$, a gauge transformation $g:\Sigma\to U(1)$ of nonzero winding identifies the $\R$-connections $a$ and $a+\frac{1}{2\pi i}d\log g$, and these windings form $\pi_0[\Sigma,\Ghat]\cong H^1(\Sigma;\Z)$. Gauging $\Ghat$ restores these identifications together with the nontrivial bundles.
    \item \textit{Times $n$}, $f=n$. The cocone is $[\Z\xrightarrow{(\iota,n)}\R\oplus\Z\xrightarrow{(d,0)}\Omega^1]$. The automorphism $(r,k)\mapsto(r-k/n,k)$ of $\R\oplus\Z$, with $k/n$ a constant function, identifies it with $[0\to\R\to\Omega^1]\oplus[\Z\xrightarrow{n}\Z]$. Hence $\X^{\Ss}\cong\B_\nabla\R\times\B\Z_n$, a topologically trivial $\R$-connection together with a flat $\Z_n$ gauge field, with $\Ghat\cong\B\Z$. Equivalently, this is $\B_\nabla$ of the group $\R\times_{U(1)}U(1)\cong\R\times\Z_n$, the fiber product along the $n$-th power map, mapping to $\X$ via $(r,\zeta)\mapsto\zeta e^{2\pi ir/n}$. Its shape is $\B\Z_n$ \cite[Equation 3.21 and Footnote 9]{Dierigl:2026sok}, and the product decomposition makes precise the heuristic there that every allowed configuration is continuously connected to a flat one, which need not be topologically trivial.
    \item \textit{Mod $n$}, $f$ the reduction. The projection to $\Z_n$ is degreewise surjective, with kernel $[n\Z\to\R\to\Omega^1]$. Dividing by $n$ identifies the kernel with $A_1$ and the map to $\X$ with multiplication by $n$. Hence $\X^{\Ss}\cong\B_\nabla U(1)$, with $\Ghat\cong\B\Z_n$, mapping to $\X$ by $a\mapsto na$, the connections for the $n$-fold cover of $U(1)$ \cite[Equation 3.31]{Dierigl:2026sok}.
\end{enumerate}
For the compact boson $\X=U(1)$, presented by $[\Z\hookrightarrow\R]$ at level $1$, the same computations with $m=1$ give $\R$, $\R\times\Z_n$ and the $n$-fold cover of $U(1)$, whose shapes $*$, $\Z_n$ and $S^1$ are those of \cite[Equations 3.5--3.12]{Dierigl:2026sok}. For $f=\mathrm{id}$, $\Ghat\cong\Z$ and $\R\dslash\Z\cong U(1)$, so gauging $\Ghat$ electrically returns the compact boson. In all three cases, the gauged fields are connections for these extensions $G'$ of $U(1)$ (or $G'$-valued scalars for $m=1$, and the extensions $\B G'$ of Corollary~\ref{cor:extension} for $\X=\B U(1)$), while passing to the shape forgets the $\R$-factors. The two-dimensional compact boson, including its momentum symmetry and the quantization of these gauged theories, is studied further in \cite{PerezLona:applications}.
\end{example}

\begin{remark}[Further comparison with \cite{Dierigl:2026sok}]\label{rmk:dierigl-contact}
Part (c) of Proposition~\ref{prop:modified-sectors} makes precise the readings of \cite[Section 2.3]{Dierigl:2026sok}. The ``times $n$'' constraint $n\,c=0$ gauges the whole $U(1)$ magnetic symmetry of $c$, through $\theta\mapsto n\theta$, which is trivial on the subgroup $\widehat{\Z_n}$ of $n$-th roots of unity. The ``mod $n$'' constraint gauges this subgroup instead. For $m=d$, the backgrounds $\Ss_c\cong\flat U(1)$ are the constant $\theta$-angles of the factorization theorem. The target $K(\Z,m)$ of the ``times $n$'' constraint \cite[Section 3.1]{Dierigl:2026sok}, which gauges the whole $U(1)$, is the shape of the resolved dual $\B^m\Z$ of $\Ss_c$ (Proposition~\ref{prop:resolved-duals}(2)), singled out by continuous Pontryagin duality, mirroring the perfect pairing on a fixed spacetime in \cite[Equation A.7]{Dierigl:2026sok}.

Part (b) identifies the fibration $K(A,m-1)\to Q\to BG$ of \cite[Equations 3.8--3.9]{Dierigl:2026sok} as the shape of a principal bundle for the dual electric symmetry $\Ghat$. The new characteristic classes of $Q$ coming from the fiber therefore do not descend to $BG\cong Q\dslash\shape\Ghat$, that is, they are not invariant under the $\shape\Ghat$-action. For $Q$ of finite type, the universal coefficient theorem shows that the integral cohomology of $Q$ determines $H_\bullet(Q)$. When $Q$ is connected, this in turn fixes the magnetic symmetries $\Mag_\T(\X^{\Ss})$ through the factorization theorem, and their relation to those of $\X$ is Corollary~\ref{cor:mag-after}. The Leray--Serre computations of \cite[Sections 3.2--3.4]{Dierigl:2026sok} obtain this cohomology in low degrees.
\end{remark}

\begin{remark}[Commuting gaugings of product co-symmetries]\label{rmk:multiple-constraints}
Let $\alpha_j:\shape\X\to\B^{m_j}A_j$ with $1\le m_j\le d$, for $j=1,2$, and couple $\Ss_{\alpha_1}\times \Ss_{\alpha_2}$ to $\B^{m_1}A_1\times\B^{m_2}A_2$ through the two projections. Resolved duals of finite products are products, so the magnetic map is $\evt_{\Ss_{\alpha_1}}\times\evt_{\Ss_{\alpha_2}}$, and by Proposition~\ref{prop:modified-sectors}(a) the gauged fields sit in the diagram
\begin{equation}\label{eq:multiple-constraints}
\begin{tikzcd}[column sep=large,row sep=large]
    \X^{\Ss_{\alpha_1}\times\Ss_{\alpha_2}} \arrow[r] \arrow[d] & \X^{\Ss_{\alpha_2}} \arrow[r] \arrow[d] & * \arrow[d] \\
    \X^{\Ss_{\alpha_1}} \arrow[r] \arrow[d] & \X \arrow[r,"\alpha_2\circ\eta^{\smallshape}_{\X}"] \arrow[d,"\alpha_1\circ\eta^{\smallshape}_{\X}"'] & \B^{m_2}A_2 \\
    * \arrow[r] & \B^{m_1}A_1 &
\end{tikzcd}
\end{equation}
of homotopy pullbacks. By the pasting law, gauging $\Ss_{\alpha_1}\times\Ss_{\alpha_2}$ amounts to gauging $\Ss_{\alpha_1}$ and then $\Ss_{\alpha_2}$, in either order. Applying $\shape$ recovers \cite[Equation 3.84]{Dierigl:2026sok}.
\end{remark}

\begin{remark}[Constraints of degree $d+1$]\label{rmk:ms-dimension}
The construction of \cite{Dierigl:2026sok} does not depend on the dimension $d$ of spacetime. Ours depends on it through $\T=\Bnab{d}$, and Proposition~\ref{prop:modified-sectors} requires $m\le d$. For $m=d+1$, the object $\B^{d+1}A$ is $d$-connected while $\T=\Bnab{d}$ is $d$-truncated, so $[\B^{d+1}A,\T]_*\cong*$ by Proposition~\ref{prop:connected-charges-flat}, and no magnetic symmetry couples to $\alpha$. Then $\Ss=0$ and $\X^{\Ss}\cong\X$. On a closed $d$-manifold, the constraint $\alpha=0$ is automatically satisfied, whereas maps into $Q$ still carry the additional data of the fiber $K(A,d)$.
\end{remark}

\subsection{Successive gaugings along the Postnikov tower}\label{ssec:iterated}
For a single higher Pontryagin gauging on discrete charges, the dual electric symmetry splits non-canonically as a product of deloopings, so such a gauging cannot undo the electric gauging by a higher group with a nonzero Postnikov class (Remark~\ref{rmk:delooping-count}). This may seem to render the examples we can treat almost too simple. The crucial observation, however, is that this restriction applies only to a \textit{single} gauging. Indeed, we can bypass it by gauging one homotopy group of the charges at a time. At each step, we gauge a co-symmetry of the gauged fields from the previous step, and the resulting dual electric symmetries assemble into a higher group.

\begin{proposition}[Gauging along the Postnikov tower]\label{prop:iterated-gauging}
Let $\T=\Bnab{d}$, and let $\corho:\shape\X\to\mathsf{Y}$ be a magnetic co-symmetry in the flat mode, with $\widehat{\corho}:=\corho\circ\eta^{\smallshape}_{\X}:\X\to\mathsf{Y}$, where $\mathsf{Y}$ is connected and $d$-truncated, $\pi_1\mathsf{Y}$ is abelian, and every $\pi_n\mathsf{Y}$ is finitely generated. Let $\X^{(n)}:=\X\times_{\tau_{\le n}\mathsf{Y}}*$ for $0\le n\le d$, so that $\X^{(0)}=\X$. Then the following hold.
\begin{enumerate}[label=(\alph*)]
    \item For $1\le n\le d$, the trivialization of $\X^{(n-1)}\to\tau_{\le n-1}\mathsf{Y}$ induces a map from $\X^{(n-1)}$ to the fiber $\B^n\Disc\pi_n\mathsf{Y}$ of $\tau_{\le n}\mathsf{Y}\to\tau_{\le n-1}\mathsf{Y}$, and hence a co-symmetry $\alpha_n:\shape\X^{(n-1)}\to\B^n\Disc\pi_n\mathsf{Y}$. Gauging $\Ss_{\alpha_n}$ on $\X^{(n-1)}$ has trivial magnetic kernel, gauged fields $\X^{(n)}$ and dual electric symmetry $\B^{n-1}\Disc\pi_n\mathsf{Y}$.
    \item The map $\X^{(d)}\cong\X\times_{\mathsf{Y}}*\to\X$ is a principal bundle for the flat group $\mathsf{H}:=\Omega\mathsf{Y}$, with $\X^{(d)}\dslash\mathsf{H}\cong\X$ and $\shape\X^{(d)}\cong\fib(\corho:\shape\X\to\mathsf{Y})$. The layers of the Postnikov filtration of $\mathsf{H}$ are the dual electric symmetries $\B^{n-1}\Disc\pi_n\mathsf{Y}$ of (a).
    \item If $\X=\mathcal{Z}\dslash\mathsf{H}$ carries its canonical co-symmetry to $\mathsf{Y}=\B\mathsf{H}$, then $\X^{(d)}\cong\mathcal{Z}$.
\end{enumerate}
\end{proposition}
\begin{proof}
Let $F_n$ be the fiber of $\tau_{\le n}\mathsf{Y}\to\tau_{\le n-1}\mathsf{Y}$, so that $F_n\cong\B^n\Disc\pi_n\mathsf{Y}$, with $F_1=\tau_{\le1}\mathsf{Y}$ since $\mathsf{Y}$ is connected. By the pasting law, $\X^{(n-1)}\cong\X\times_{\tau_{\le n}\mathsf{Y}}F_n$ and hence $\X^{(n)}\cong\X^{(n-1)}\times_{F_n}*$. Now, since $F_n$ is discrete, the map $\X^{(n-1)}\to F_n$ factors through $\eta^{\smallshape}_{\X^{(n-1)}}$ as $\alpha_n\circ\eta^{\smallshape}_{\X^{(n-1)}}$, and because $\pi_n\mathsf{Y}$ is finitely generated abelian with $n\le d$, Proposition~\ref{prop:modified-sectors} gives (a). As $\mathsf{Y}$ is $d$-truncated, $\tau_{\le d}\mathsf{Y}=\mathsf{Y}$. The map $\X\times_{\mathsf{Y}}*\to\X$ is pulled back from the principal $\mathsf{H}$-bundle $*\to\mathsf{Y}$, which gives the quotient. The shape preserves fiber products over the discrete $\mathsf{Y}$. Looping the fiber sequences $F_n\to\tau_{\le n}\mathsf{Y}\to\tau_{\le n-1}\mathsf{Y}$ gives the layers $\Omega F_n\cong\B^{n-1}\Disc\pi_n\mathsf{Y}$ of $\mathsf{H}$. Part (c) is \eqref{eq:flat-electric-gauging}.
\end{proof}

Contrast this with Remark~\ref{rmk:multiple-constraints}, where both co-symmetries are defined on $\X$, the gaugings commute and the dual electric symmetries form a product. Here, $\alpha_n$ with $n\ge2$ is in general \textit{defined only on} $\X^{(n-1)}$, and the dual electric symmetries assemble into an iterated extension, determined by the Postnikov classes of $\mathsf{Y}$ together with the action of $\pi_1\mathsf{Y}$ on the higher homotopy groups. For the $3$-group $\mathsf{H}$ of Remark~\ref{rmk:delooping-count} with $d\ge3$, for instance, only the steps $n=2$ and $n=3$ are nontrivial. The first gauges a magnetic $(d-3)$-form $\Z_2$ symmetry, producing the dual electric symmetry $\B\Disc\Z_2$ with background $C_2$, while the second gauges a magnetic $(d-4)$-form $\Z_2$ symmetry of its gauged fields, with dual $\B^2\Disc\Z_2$ and background $C_3$. The Postnikov class $Sq^2\iota_2$ of $\B\mathsf{H}$, which enforces $\delta C_3=Sq^2C_2$, glues these two duals into $\mathsf{H}$.

For connected $\shape\X$ and charges $\mathsf{Y}=\tau_{\le m}\shape\X$ ($1\le m\le d$) with $\pi_1\mathsf{Y}$ abelian and every $\pi_n\mathsf{Y}$ finitely generated, the shape of $\X^{(m)}$ is the $m$-connected cover of $\shape\X$. A single gauging on these charges, by the symmetry $\Ss_m$ of Theorem~\ref{thm:hurewicz}, produces this $m$-connected cover over $\shape\X$ precisely when the Hurewicz criterion holds. Applications of successive magnetic gaugings to four-dimensional gauge theories and to the charges of M-theory and type IIA string theory are developed in the upcoming \cite{PerezLona:applications} and \cite{PerezLona:cyclified}, respectively.

\subsection{Differential charges: constant versus smooth \texorpdfstring{$\theta$}{theta}}\label{ssec:differential}
Recall that on connected topological charges, the higher Pontryagin magnetic symmetries are flat by the factorization theorem \eqref{eq:factorization}, so the $\theta$-angles gauged so far are necessarily constant. By contrast, a $\theta$-term whose angle varies over spacetime, sometimes called an axion term, requires charges that remember field strengths. In this last subsection, we gauge magnetic symmetries of such differential charges. These are the charges $\Y=\B^{n-1}_\nabla U(1)$ of the continuous refinement $I:\B^{n-1}_\nabla U(1)\to\B^n\Z$ of Example~\ref{ex:refinements}(b), with refined co-symmetries $\widehat{\corho}:\X\to\B^{n-1}_\nabla U(1)$ and $\T=\Bnab{n}$ ($d=n$ throughout), which carry non-flat backgrounds (Remark~\ref{rmk:field-strengths}). We first construct the smooth $\theta$-angle as a continuously refined magnetic symmetry with a chain-level resolved structure map (Proposition~\ref{prop:smooth-theta}), and show that the magnetic symmetry backgrounds on differential charges are exactly the smooth $\theta$-angles for $n\ge2$ (Proposition~\ref{prop:differential-backgrounds}). Our main result, Theorem~\ref{thm:theta}, identifies the flat and continuous gaugings of $\theta$ on a refined co-symmetry $\widehat{\corho}$ as the homotopy fibers of its underlying integral class and of $\widehat{\corho}$ itself, making the Chern--Weil current exact and zero, respectively (Remark~\ref{rmk:chern-weil-currents}). We close with a second gauging of constant $\theta$, through the underlying gerbe (Proposition~\ref{prop:theta-gerbe}), which produces String 2-connections from the $\theta$-angle of four-dimensional gauge theory (Remark~\ref{rmk:string-connections}).

\begin{proposition}[Smooth $\theta$ as a continuously refined magnetic symmetry]\label{prop:smooth-theta}
The Beilinson--Deligne product defines an $\HZ$-linear map
\begin{equation}
    \Theta:U(1)\longrightarrow[\Bnab{n-1},\Bnab{n}]_*,\qquad \theta\longmapsto(a\mapsto\theta\cdot a),
\end{equation}
with $U(1)$ the smooth circle. Its restriction along $\flat U(1)\to U(1)$ factors through
\begin{equation}
    \Mag_\T(\Bnab{n-1})=[\shape\Bnab{n-1},\Bnab{n}]_*\cong\flat U(1),
\end{equation}
by a map that is the identity on $\pi_0=\R/\Z$. Both maps are given by resolved structure maps (Definition~\ref{def:resolved-coupling}), with resolved magnetic maps $\DK_n(\nu'^t)$ and $\DK_n(\nu^t)$, for the Beilinson--Deligne pairing $\nu'$ and $\nu:=\nu'\circ(1\otimes q^\flat)$ of Appendix~\ref{app:dk-pairing}.
\end{proposition}
\begin{proof}
Through the Alexander--Whitney map (Appendix~\ref{app:dk-spectra}), $\nu'$ induces
\begin{equation}
    \DK_n(A_{n-1})\times\DK_1(\UU)\to\DK\left(A_{n-1}[n]\otimes \UU[1]\right)\xrightarrow{\DK(\nu')}\DK(A_n[n+1])=\Bnab{n}.
\end{equation}
There is no truncation involved, and the map is pointed and bilinear, since it factors through the levelwise tensor product of simplicial abelian groups. Currying gives a map $\Theta:U(1)\to[\B^{n-1}_\nabla U(1),\Bnab{n}]_*$, which is $\HZ$-linear by bilinearity.

For the second statement, let $\theta\in\R^\delta$. Then $d\theta=0$, so $\nu'(x\otimes\theta)=x\theta$ if $x$ has degree $0$, and zero otherwise. Thus $\nu'$ restricted to $A_{n-1}\otimes[\Z\to\R^\delta]$ equals $\mu\circ(p\otimes1)$, with $p:A_{n-1}\to\Z[0]$ the projection onto the degree-$0$ term and $\mu:\Z[0]\otimes[\Z\to\R^\delta]\to A_n$ given by $k\otimes\theta\mapsto k\theta$. Hence the restriction factors through $\DK_n(p)=I$. By Lemma~\ref{lem:I-refinement}, $I$ is the unit $\eta^{\smallshape}_{\B^{n-1}_\nabla U(1)}$ up to the identification $\shape\B^{n-1}_\nabla U(1)\cong\B^n\Z$. The transpose of $\mu$ agrees up to sign with the free block of Appendix~\ref{app:dk-blocks}, with $[\Z\to\R^\delta]$ in place of $\UUf$. By the factorization theorem, $\Mag_\T(\B^{n-1}_\nabla U(1))\cong\flat U(1)$, since $\widetilde H_\bullet(K(\Z,n))$ vanishes below degree $n$ and is $\Z$ in degree $n$, and the induced map is the identity on $\pi_0=\R/\Z$.

For the third statement, write $\Y=\DK_n(A_{n-1})$, let $\varepsilon:\widetilde\Z_\bullet(\Y)\to\tau^{\le n}A_{n-1}[n]$ be the counit \eqref{eq:chain-counit}, and let $i$ be the transpose of $\nu'\circ(\varepsilon\otimes1)$. By naturality of $\mathrm{AW}$ and $\DK_0(\varepsilon)\circ u=\mathrm{id}_\Y$, the pairing $\DK(\mathrm{ev}\circ(1\otimes i))\circ\mathrm{AW}\circ(u\times\mathrm{id})$ induced by $i$ is $\DK(\nu')\circ\mathrm{AW}$, which defines $\Theta$, so $\chi_\Y\circ\DK_1(i)=\Theta$. Since $\varepsilon$ has degree $0$, $i^t=\nu'^t\circ\varepsilon$ (Appendix~\ref{app:dk-conventions}), and the resolved magnetic map is $\DK_n(\nu'^t)\circ\DK_0(\varepsilon)\circ u=\DK_n(\nu'^t)$. The same argument with $\nu$ in place of $\nu'$ applies to the restriction.
\end{proof}

In fact, for $n\ge2$, the smooth $\theta$-angles exhaust all magnetic symmetry backgrounds on $\B^{n-1}_\nabla U(1)$, refining the flat-mode equivalence $\Mag_\T(\B^n\Z)\cong\flat U(1)$ of \cite[Equations 4.2.4 and 4.2.5]{PerezLona:magnetic}.
\begin{proposition}[Magnetic symmetry backgrounds on differential charges]\label{prop:differential-backgrounds}
For $n\ge2$, the structure map of Proposition~\ref{prop:smooth-theta} is an equivalence of $\HZ$-module stacks
\begin{equation}\label{eq:differential-backgrounds}
    \Theta:U(1)\xrightarrow{\ \cong\ }[\B^{n-1}_\nabla U(1),\Bnab{n}]_*.
\end{equation}
Under \eqref{eq:differential-backgrounds} and $\Mag_\T(\B^{n-1}_\nabla U(1))\cong\flat U(1)$, the map $[\eta^{\smallshape}_{\X},\T]_*$ of \eqref{eq:refined-backgrounds}, for $\X=\B^{n-1}_\nabla U(1)$, is the counit $\epsilon^\flat_{U(1)}:\flat U(1)\to U(1)$.
\end{proposition}
\begin{proof}
Write $\Y=\B^{n-1}_\nabla U(1)$, so that $\shape\Y\cong\B^n\Z$. Since $\Theta$ is $\HZ$-linear (Proposition~\ref{prop:smooth-theta}), it suffices to show that it induces isomorphisms on the homotopy groups of sections over every contractible $U$.

For $1\le k\le n$, $\Omega^k\Bnab{n}\cong\flat\B^{n-k}U(1)$ by \eqref{eq:pontryagin-loops}, and $\Omega^k\Bnab{n}\cong*$ for $k>n$. Maps from $U_+\wedge\Y$ into these discrete objects factor through $\shape\Y\cong K(\Z,n)$, as in the last step of the proof of Proposition~\ref{prop:connected-charges-flat}. Hence
\begin{equation}
    \pi_k\left([\Y,\Bnab{n}]_*(U)\right)\cong\widetilde H^{n-k}(K(\Z,n);\R/\Z)=0,\qquad k\ge1,
\end{equation}
and $[\Y,\Bnab{n}]_*$ is $0$-truncated, as is $U(1)$.

For $\pi_0$, we apply $[\Y,-]_*$ to the curvature fiber sequence $\flat\B^nU(1)\to\Bnab{n}\to\Omega^{n+1}_{\mathrm{cl}}$. The same shape argument gives $\pi_0\left([\Y,\flat\B^nU(1)]_*(U)\right)\cong\widetilde H^n(K(\Z,n);\R/\Z)\cong\R/\Z$.

Since $\Omega^{n+1}_{\mathrm{cl}}$ is $0$-truncated, so is $[\Y,\Omega^{n+1}_{\mathrm{cl}}]_*$. A section over $U$ is a map $y(U)\times\Y\to\Omega^{n+1}_{\mathrm{cl}}$ vanishing on $y(U)\times\{*\}$, where $y(U)$ is the sheaf represented by $U$. Since $\Omega^{n+1}_{\mathrm{cl}}$ is $0$-truncated and $\pi_0\Y\cong\Omega^n_{\mathrm{cl}}$ via curvature, such a section is uniquely a map of sheaves $\Phi:y(U)\times\Omega^n_{\mathrm{cl}}\to\Omega^{n+1}_{\mathrm{cl}}$ vanishing on $y(U)\times\{0\}$. Its value at a Cartesian space $M$ is a form $\Phi(g,F)\in\Omega^{n+1}_{\mathrm{cl}}(M)$ for $g:M\to U$ and $F\in\Omega^n_{\mathrm{cl}}(M)$. By naturality along $(g,\mathrm{id}):M\to U\times M$, $\Phi$ is determined by
\begin{equation}
    \widetilde\Phi(F):=\Phi(\mathrm{pr}_U,\mathrm{pr}_M^*F)\in\Omega^{n+1}_{\mathrm{cl}}(U\times M),\qquad \Phi(g,F)=(g,\mathrm{id})^*\widetilde\Phi(F),
\end{equation}
which is natural in $M$ along the maps $\mathrm{id}_U\times f$.

Decompose $\widetilde\Phi(F)$ into components of bidegree $(p,q)$ on $U\times M$, with $p+q=n+1$, and fix $u\in U$ with $v_1,\dots,v_p\in T_uU$. Contracting the $(p,q)$-component of $\widetilde\Phi(F)$ with $v_1,\dots,v_p$ and restricting to $\{u\}\times M$ gives a natural operation $\Omega^n_{\mathrm{cl}}\to\Omega^q$ on Cartesian spaces $M$. Composed with $d:\Omega^{n-1}\to\Omega^n_{\mathrm{cl}}$ (surjective on $\CartSp$), it becomes a natural operation $\Omega^{n-1}\to\Omega^q$ extending to all manifolds because both sides are sheaves. Since $n-1\ge1$, it has the form $\eta\mapsto P(\eta,d\eta)$ for a polynomial $P$ (depending on $u$ and $v_1,\dots,v_p$, with real coefficients constant on $M$) in anticommuting variables of degrees $n-1$ and $n$ \cite[Theorem 4.3]{navarro2015natural}. Because the operation factors through $d$, subtracting a closed form from $\eta$ leaves it unchanged. At any $x\in M$, subtracting the constant-coefficient form on $M$ matching $\eta_x$ leaves $(d\eta)_x$ unchanged and sends $\eta_x$ to $0$, so pointwise evaluation gives $P(0,(d\eta)_x)$. The operation is therefore $F\mapsto P(0,F)$, a real-coefficient polynomial with no constant term since $\widetilde\Phi(0)=0$. A monomial $F^m$ with $m\ge1$ has degree $q=mn\le n+1$, forcing $m=1$ for $n\ge2$. Only the $(1,n)$-component therefore survives, with one leg along $U$ and $n$ legs along $M$, equaling $c(u,v_1)\,F$ for a scalar $c(u,v_1)\in\R$ linear in $v_1$ and independent of $M$ and $F$. Thus $\widetilde\Phi(F)=\mathrm{pr}_M^*F\wedge\mathrm{pr}_U^*\omega$ for a unique $1$-form $\omega$ on $U$. Taking $M=\R^n$ with $F$ its volume form, smoothness and closedness of $\widetilde\Phi(F)$ on $U\times\R^n$ show that $\omega\in\Omega^1_{\mathrm{cl}}(U)$. Conversely, every $\omega\in\Omega^1_{\mathrm{cl}}(U)$ defines such a $\Phi$, so $[\Y,\Omega^{n+1}_{\mathrm{cl}}]_*(U)\cong\Omega^1_{\mathrm{cl}}(U)$ via $\Phi(g,F)=F\wedge g^*\omega$.

The map $\Theta$ sends $\theta:U\to U(1)$ to $a\mapsto\theta\cdot a$, whose curvature is $F_a\wedge\frac{1}{2\pi i}d\log\theta$. Together with the curvatures, it gives the commutative diagram
\begin{equation}\label{eq:differential-backgrounds-diagram}
\begin{tikzcd}
    0 \arrow[r] & \R/\Z \arrow[r] \arrow[d,equal] & C^\infty(U,U(1)) \arrow[r,"\frac{1}{2\pi i}d\log"] \arrow[d,"\Theta"] & \Omega^1_{\mathrm{cl}}(U) \arrow[r] \arrow[d,equal] & 0\\
    0 \arrow[r] & \R/\Z \arrow[r] & \pi_0\left([\Y,\Bnab{n}]_*(U)\right) \arrow[r] & \Omega^1_{\mathrm{cl}}(U) &
\end{tikzcd}.
\end{equation}
The left square commutes by the second statement of Proposition~\ref{prop:smooth-theta}. The top row is exact because $U$ is contractible, and the bottom row is the exact sequence of the curvature fiber sequence. Since the top right map is surjective, so is the bottom one, and the five lemma shows that $\Theta$ is an isomorphism on $\pi_0$. Hence $\Theta$ is an equivalence, and the last statement follows.
\end{proof}
\begin{remark}[Non-flatness of $\Theta$ on a spacetime]\label{rmk:theta-not-flat}
By Proposition~\ref{prop:differential-backgrounds}, the structure map $\Theta$ is not of flat type, since the counit $\epsilon^\flat_{U(1)}:\flat U(1)\to U(1)$ has no section. On any smooth manifold $\Sigma$, the sections of $\epsilon^\flat_{U(1)}$ sit in the short exact sequence
\begin{equation}
    0\longrightarrow H^0(\Sigma;U(1))\longrightarrow C^\infty(\Sigma,U(1))\xrightarrow{\ \frac{1}{2\pi i}d\log\ }\Omega^1_{\mathrm{cl},\Z}(\Sigma)\longrightarrow 0,
\end{equation}
where $\Omega^1_{\mathrm{cl},\Z}(\Sigma)$ is the group of closed $1$-forms with integer periods and $C^\infty(\Sigma,U(1))\cong\check H^1(\Sigma)$. This is the exact sequence of differential cohomology \cite[Equation A.5]{Dierigl:2026sok} in degree $k=1$, the degree of the Lagrange multiplier when $d=n$, on which the contrast between flat and full gauging rests in \cite[Appendices A.1 and A.2]{Dierigl:2026sok}.
\end{remark}

\begin{remark}[The case $n=1$]\label{rmk:differential-d1}
For $n=1$, the charges $\Y=\B^0_\nabla U(1)$ are the smooth circle, which is $0$-truncated with $\pi_0\Y\cong U(1)$ rather than $\Omega^1_{\mathrm{cl}}$, and the computation of $[\Y,\Omega^{n+1}_{\mathrm{cl}}]_*$ in the proof fails. Over $U=\R$ with coordinate $u$, a section of $[\Y,\Bnab{1}]_*$ is a line bundle with connection on $\R\times U(1)$, trivialized on $\R\times\{1\}$. With $t$ the angle coordinate, the connection $u\,f(t)\,dt$ with $f$ nonconstant has curvature $f(t)\,du\wedge dt$, not of the form $\omega\wedge dt$ with $\omega$ independent of $t$, so $\Theta$ is not surjective. The resolved dual of Theorem~\ref{thm:theta}(b) only sees $\HZ$-linear maps and is not affected.
\end{remark}

\begin{remark}[Differential cohomology operations on $\B^k_\nabla U(1)$]\label{rmk:grady-sati}
On global points, Proposition~\ref{prop:differential-backgrounds} recovers the case $k=n-1$ of the characterization theorem \cite[Theorem 6]{grady2018primary}:
every differential operation $\B^{n-1}_\nabla U(1)\to\Bnab{n}$ is of the form $a\mapsto\theta\cdot a$ with $\theta$ constant, that is, a flat operation applied to the underlying class. Operations in \cite[Definition 4]{grady2018primary} are homotopy classes of unpointed maps, which for $n\ge2$ agree with those of pointed maps, since the global points of $\Bnab{n}$ form the simply connected $\infty$-groupoid $K(\R/\Z,n)$. Global points, however, cannot distinguish $U(1)$ from $\flat U(1)$: the smooth structure is visible only on the mapping stack, which is why the parameter $U$ is needed.

For $k<n-1$, the operations $\B^k_\nabla U(1)\to\Bnab{n}$ are also characterized by \cite[Theorem 6]{grady2018primary}, and every differential cohomology operation refines an integral operation and an operation on forms \cite[Proposition 5]{grady2018primary}. The integral operations involve the classes of $H^{n+1}(K(\Z,k+1);\Z)$, which include torsion classes such as those of integral Steenrod operations \cite[Section 3]{grady2018primary}. They also include $x^2\in H^4(K(\Z,2);\Z)$ for $k=1$ and $n=3$, refined by the Deligne cup square $a\mapsto a\cup a$ \cite[Example 2]{grady2018primary}. This Chern--Simons term is pointed, since the cup product is bilinear, and has curvature $F\wedge F$. Its nonzero integer multiples, the nonzero Chern--Simons levels, have nonzero curvature and hence do not factor through $\B^2\Z$, so $\flat[r,\T]_*$ is not an equivalence for $r:\B_\nabla U(1)\to\B^2\Z$, and the flat gauging of the levels need not be a flat-mode gauging. We do not compute the mapping stacks $[\B^k_\nabla U(1),\Bnab{n}]_*$ for general $k<n-1$.
\end{remark}

We now come to the main result of this subsection. On differential charges, the constant and the smooth $\theta$-angle are the magnetic symmetries $\flat U(1)$ and $U(1)$, related by the counit of Proposition~\ref{prop:differential-backgrounds}. Parts (a) and (b) compute the resolved duals through the Beilinson--Deligne pairing, and parts (c) and (d) deduce the resulting dual electric symmetries, magnetic kernels and gauged fields.
\begin{theorem}[Constant versus smooth $\theta$]\label{thm:theta}
Let $\nu:A_{n-1}\otimes \UUf\to A_n$ and $\nu':A_{n-1}\otimes \UU\to A_n$ be the Beilinson--Deligne pairings of Appendix~\ref{app:dk-pairing}, with the flat and the smooth circle complex respectively, let $I:\B^{n-1}_\nabla U(1)\to\B^n\Z$ be the underlying-class map, and let $\widehat{\corho}:\X\to\B^{n-1}_\nabla U(1)$ be a refined co-symmetry, with gauged fields $\X^{\flat U(1)}$ and $\X^{U(1)}$ of the flat and of the continuous gauging. Then the following hold.
\begin{enumerate}[label=(\alph*)]
    \item For $n\ge1$, the transpose of $\nu$ is homotopic to $I$, as a map
    \begin{equation}
        \B^{n-1}_\nabla U(1)\longrightarrow\B^n\Z\cong\Hres(\flat U(1),\Bnab{n}).
    \end{equation}
    \item For $n\ge1$, the transpose of $\nu'$ is a quasi-isomorphism. Hence there is an equivalence
    \begin{equation}
        \Hres(U(1),\Bnab{n})\cong\B^{n-1}_\nabla U(1),
    \end{equation}
    and restriction along $\flat U(1)\to U(1)$ on duals is $I$.
    \item Let $n\ge2$. For constant $\theta$, the resolved dual is $\Sdual\cong\B^n\Z$, with $\Ghat\cong\B^{n-1}\Z$, $\Kk\cong\B^{n-1}_\nabla\R$ and $\X^{\flat U(1)}\dslash\Ghat\cong\X$. For smooth $\theta$, the resolved dual is $\Sdual\cong\B^{n-1}_\nabla U(1)$, with $\Ghat\cong\flat\B^{n-2}U(1)$, $\Kk\cong*$ and $\X^{U(1)}\dslash\Ghat\cong\X_0$, the flat-charge sector. In both cases, $\Ghat$ is flat, hence a global electric symmetry.
    \item Let $n\ge2$. The gauged fields are the homotopy fibers of the integral and of the differential class,
    \begin{equation}
        \X^{\flat U(1)}\cong\fib(I\circ\widehat{\corho}),\qquad \X^{U(1)}\cong\fib(\widehat{\corho}).
    \end{equation}
\end{enumerate}
\end{theorem}
\begin{proof}
Part (a) is Proposition~\ref{prop:bd-homotopy}, and part (b) is Proposition~\ref{prop:smooth-circle-dual}, including $n=1$.

(c) For constant $\theta$, Proposition~\ref{prop:resolved-duals}(2) gives $\Sdual\cong\B^n\Z$, so $\Ghat\cong\B^{n-1}\Z$. The resolved magnetic map is $\DK_n(\nu^t)\cong I$ (Proposition~\ref{prop:smooth-theta} and part (a)), so $\Kk\cong\fib(I)\cong\B^{n-1}_\nabla\R$ by Lemma~\ref{lem:I-refinement}. Since $\B^n\Z$ is connected, Theorem~\ref{thm:duality}(1) gives $\X^{\flat U(1)}\dslash\Ghat\cong\X$. For smooth $\theta$, $\Sdual\cong\B^{n-1}_\nabla U(1)$ by part (b), and the resolved magnetic map $\DK_n(\nu'^t)$ is an equivalence, so $\Kk\cong*$. By \eqref{eq:pontryagin-loops} with $n-1\ge1$ in place of $d$, $\Ghat\cong\flat\B^{n-2}U(1)$, so the neutral component $\B\Ghat$ of $\Sdual$ is $\flat\B^{n-1}U(1)$, the fiber of the curvature. Thus $\X_0$ is the sector on which the curvature of $\widehat{\corho}$ vanishes, and $\X^{U(1)}\dslash\Ghat\cong\X_0$. In both cases $\Ghat$ is flat and hence global (Remark~\ref{rmk:dual-flat}).

(d) In the diagrams
\begin{equation}
\begin{tikzcd}
	{\X^{\flat U(1)}} & {\B^{n-1}_\nabla\R} & {*} \\
	{\X} & {\B^{n-1}_\nabla U(1)} & {\B^n\Z}
	\arrow[from=1-1, to=1-2]
	\arrow[from=1-2, to=1-3]
	\arrow[from=1-1, to=2-1]
	\arrow[from=1-2, to=2-2]
	\arrow[from=1-3, to=2-3]
	\arrow["{\widehat{\corho}}"', from=2-1, to=2-2]
	\arrow["I"', from=2-2, to=2-3]
\end{tikzcd}
\qquad\qquad
\begin{tikzcd}
	{\X^{U(1)}} & {*} \\
	{\X} & {\B^{n-1}_\nabla U(1)}
	\arrow[from=1-1, to=1-2]
	\arrow[from=1-1, to=2-1]
	\arrow[from=1-2, to=2-2]
	\arrow["{\widehat{\corho}}"', from=2-1, to=2-2]
\end{tikzcd},
\end{equation}
all squares are pullbacks. On the left, this is Lemma~\ref{lem:pasting} with $\evt_{\Ss}\cong I$ and its kernel $\B^{n-1}_\nabla\R$, as in (c). On the right, $\evt_{\Ss}$ is the equivalence of part (b), so the kernel is $*$. Hence $\X^{\flat U(1)}\cong\fib(I\circ\widehat{\corho})$ and $\X^{U(1)}\cong\fib(\widehat{\corho})$.
\end{proof}
For $\X=\B_\nabla G$, with $G$ a Lie group, and $\widehat{\corho}=\widehat c$ a differential refinement of $c\in H^n(BG;\Z)$, the bottom row of the left diagram factors through the map $\B_\nabla G\to\B G$ that forgets the connection, since $I\circ\widehat c\cong c\circ\eta^{\smallshape}_{\B_\nabla G}$ and $\shape\B_\nabla G\cong\shape\B G$. Pasting with the pullback of Corollary~\ref{cor:extension}, for $\X=\B G$, $A=\Z$ and $m=n$, gives
\begin{equation}
    \X^{\flat U(1)}\cong\B_\nabla G\times_{\B G}\B G',\qquad 1\longrightarrow\B^{n-2}\Z\longrightarrow G'\longrightarrow G\longrightarrow1.
\end{equation}
A gauged field is a $G'$-bundle with a connection on its underlying $G$-bundle. Since the kernel $\B^{n-2}\Z$ is discrete, the connection forms are those of $G$, and only the global data change. The continuous gauging has no such description: $\widehat c$ factors through $\B G$ only when its Chern--Weil form vanishes, and $\X^{U(1)}$ is already restricted to the sector $\X_0$ where it does.

\begin{remark}[Chern--Weil currents and the two gaugings of $\theta$]\label{rmk:chern-weil-currents}
Let $d=n\ge2$, and let $\widehat{\corho}:\X\to\B^{n-1}_\nabla U(1)$ be a differential refinement of a top-degree integral characteristic class of the fields, such as $c_1^2$ in $d=4$ (for a current of degree $n<d$, the Lagrange multiplier is a higher-form field and Theorem~\ref{thm:theta} does not apply). Its curvature $F$ is the corresponding Chern--Weil current. Locally, a charge has a top component $C\in\Omega^{n-1}=A_{n-1}^n$ with $F=dC$, and $\theta$ has a real lift $\tilde\lambda$. By Appendix~\ref{app:dk-pairing}, the Beilinson--Deligne coupling is
\begin{equation}\label{eq:C-field}
    \nu'(C\otimes\tilde\lambda)=C\wedge d\tilde\lambda=(-1)^n\left(\tilde\lambda\,F-d(\tilde\lambda C)\right),
\end{equation}
the familiar coupling of $\theta$ to the current up to the sign $(-1)^n$ and an exact term. Unlike $\tilde\lambda\,F$, it does not depend on the lift, since only $d\tilde\lambda$ enters. This is the non-flat trivialization of the product by a lift of one factor \cite[Remark 5.26]{Cordova:2019jnf}. Globally, $\theta$ may wind, and the coupling is then glued from these local expressions, as in \cite[Equation 4.11]{Cordova:2019jnf} for $n=2$. Theorem~\ref{thm:theta} thus recovers the two inequivalent meanings of gauging the magnetic symmetry of a Chern--Weil current, compared at the level of Lagrangians in \cite[Footnote 6]{Antinucci:2026wii} and \cite[Appendix A]{Dierigl:2026sok}.
\begin{remarkparts}
    \item The flat gauging uses constant $\theta$. By Proposition~\ref{prop:flat-refined}(c), it is the flat-mode gauging of the integral class. The gauged fields trivialize the integral class, and the magnetic kernel $\B^{n-1}_\nabla\R$ makes the local $C$ global, as an $\R$-valued $(n-1)$-connection with $F=dC$. This matches the statement of \cite[Section 2.1]{Heidenreich:2020pkc} that gauging makes the current exact, derived there from the equation of motion of a dynamical gauge field \cite[Equation 2.11]{Heidenreich:2020pkc}. In our setting, the current is exact on the nose, as in the Bianchi identity of \cite[Equations A.12--A.14]{Dierigl:2026sok}, obtained there by adding a differential cochain $\check H$ by hand to the full gauging. Moreover, $C$ is already part of the gauged fields and carries no local degrees of freedom of its own, since $\X^{\flat U(1)}\to\X$ has the discrete fibers $\Ghat\cong\B^{n-1}\Z$. Like the flat gauging of \cite[Appendix A.1, Equation A.6]{Dierigl:2026sok}, it imposes the topological constraint and no local one. Physically, on a closed, connected and oriented $n$-dimensional spacetime, summing over constant $\theta$ restricts to charges with trivial integral class, whose $C$ is then a global $(n-1)$-form. In two-dimensional Maxwell theory, this is the restriction to vanishing vortex number \cite[Section 4.3.2, Equation 4.16]{Perez-Lona:2025add}, as in the Schwinger model \cite[Footnote 6]{Antinucci:2026wii}.
    \item The continuous gauging uses $\theta(x)$, and $\X^{U(1)}\cong\fib(\widehat{\corho})$. A gauged field is a field $f$ together with an equivalence $\widehat{\corho}(f)\cong0$ in $\B^{n-1}_\nabla U(1)$. As $\pi_0\B^{n-1}_\nabla U(1)\cong\Omega^n_{\mathrm{cl}}$ via curvature, such an equivalence exists only if the current vanishes identically, which is the constraint \cite[Equations A.10--A.11]{Dierigl:2026sok} of the full gauging.\footnote{In the Lagrangian approach, summing over $\theta(x)$ makes it a compact scalar field, the gauge field of the $(-1)$-form symmetry \cite[Footnote 6 and Equation 2.14]{Aloni:2024jpb}. Its winding symmetry in $n$ dimensions is a $U(1)$ $(n-2)$-form symmetry, as is $\Ghat\cong\flat\B^{n-2}U(1)$.}
\end{remarkparts}
\end{remark}

\begin{example}[Two gaugings with the same shape]\label{ex:maxwell-two-gaugings}
Let $d=n=2$, $\X=\B_\nabla U(1)$ and $\widehat{\corho}=\mathrm{id}$, which is two-dimensional Maxwell theory with its $\theta$-term. By Theorem~\ref{thm:theta}(d), the flat gauging gives $\X^{\flat U(1)}\cong\fib(I)\cong\B_\nabla\R$ (Example~\ref{ex:c1-extensions}(i)), the case $G=U(1)$, $G'=\R$ of the identification after the proof of Theorem~\ref{thm:theta}, with $\Ghat\cong\B\Z$. The continuous gauging gives $\X^{U(1)}\cong\fib(\mathrm{id})\cong*$, with $\Ghat\cong\flat U(1)$. In the second case, the selected sector is $\X_0\cong\flat\B U(1)$, the neutral component of $\B_\nabla U(1)$, since $\Omega\B_\nabla U(1)\cong\flat U(1)$ by \eqref{eq:pontryagin-loops}, and indeed $*\dslash\flat U(1)\cong\flat\B U(1)$. Both gauged fields have shape $*$, although the flat gauging keeps the topologically trivial gauge fields and the continuous gauging leaves no field.

These results match several computations in the literature. The dual electric symmetry $\Ghat\cong\B\Z$, a $\Z$ $(d-1)$-form symmetry, agrees with the dual symmetry of the flat gauging of a $U(1)$ $(-1)$-form symmetry in \cite[Reference 18 and Section II, item (g)]{Antinucci:2024zjp}. The same pair of dual symmetries, $\Z$ for constant and $U(1)$ for varying $\theta$, also appears in the Schwinger model (two-dimensional Maxwell theory with a charged fermion) \cite[Remark 3.3]{Antinucci:2026wii}, where a kinetic term for $\theta(x)$ may be added in the second case \cite[Footnote 6]{Antinucci:2026wii}. Likewise, the flat-gauged fields $\B_\nabla\R$ reproduce the $\R$ gauge theory obtained by a topological gauging of the $(-1)$-form symmetry in \cite[Section 4.3.2, Equation 4.20]{Perez-Lona:2025add}.
\end{example}

The flat gauging of Theorem~\ref{thm:theta}(d) is, however, \textit{not} the only gauging of the constant $\theta$-angle $\Ss=\flat U(1)$ on differential charges, since Definition~\ref{def:gauged-fields} allows any factorization of the magnetic map. Let $\mathrm{fgt}:\B^{n-1}_\nabla U(1)\to\B^{n-1}U(1)$ forget the connection, with $U(1)$ the smooth circle, and let $\beta:\B^{n-1}U(1)\to\B^n\Z$ be the connecting map of $\Z\to\R\to U(1)$.
\begin{proposition}[Constant $\theta$ through the underlying gerbe]\label{prop:theta-gerbe}
Let $n\ge2$, and let $\widehat{\corho}:\X\to\B^{n-1}_\nabla U(1)$ be a refined co-symmetry.
\begin{enumerate}[label=(\alph*),nosep]
    \item The resolved magnetic map $\evt_{\Ss}\cong I$ of the constant $\theta$-angle factors as $I=\beta\circ \mathrm{fgt}$, so $(\mathrm{fgt},\varpi_{\Ss}\circ\beta)$ is a factorization of the magnetic map. Its kernel is $\fib(\mathrm{fgt})$, and its gauged fields are $\fib(\mathrm{fgt}\circ\widehat{\corho})$.
    \item The inclusions of kernels induce maps $\X^{U(1)}\to\fib(\mathrm{fgt}\circ\widehat{\corho})\to\X^{\flat U(1)}$ over $\X$. The second is a principal bundle for the smooth $\B^{n-2}\R$, and it induces an equivalence on shapes. For every manifold $\Sigma$, it induces a bijection on $\pi_k$ of field $\infty$-groupoids for $k\le n-3$.
\end{enumerate}
\end{proposition}
\begin{proof}
(a) The maps $I$, $\mathrm{fgt}$ and $\beta$ are presented by the projections of $A_{n-1}$ onto $\Z[0]$ and onto $\UU$, and of $\UU$ onto $\Z[0]$, so $I=\beta\circ \mathrm{fgt}$. By Theorem~\ref{thm:theta}(a), and by Lemma~\ref{lem:resolved-ev-factor} for the resolved structure map of Proposition~\ref{prop:smooth-theta}, $\varpi_{\Ss}\circ\beta\circ \mathrm{fgt}\cong\varpi_{\Ss}\circ\evt_{\Ss}\cong\ev_{\Ss}$, and Lemma~\ref{lem:pasting} gives the gauged fields.

(b) Since $I=\beta\circ \mathrm{fgt}$, $\fib(\mathrm{fgt}\circ\widehat{\corho})$ is the fiber of the induced map $\fib(I\circ\widehat{\corho})\to\fib(\beta)$. The fiber $\fib(\beta)$ is the smooth $\B^{n-1}\R$, presented by the kernel $\R[-1]$ of $\UU\to\Z[0]$. Hence the map $\fib(\mathrm{fgt}\circ\widehat{\corho})\to\fib(I\circ\widehat{\corho})$ is a principal bundle for $\Omega\B^{n-1}\R\cong\B^{n-2}\R$ \cite[Proposition 3.8]{Nikolaus:2014pb}. This group is $\shape$-contractible, as in Lemma~\ref{lem:I-refinement}, and $\shape$ preserves homotopy quotients, which gives the shapes. On $\Sigma$, $\pi_k[\Sigma,\B^{n-1}\R]\cong H^{n-1-k}(\Sigma;C^\infty)$ vanishes for $k\neq n-1$, since $C^\infty$ is fine, and the long exact sequence gives the last claim.
\end{proof}
The fiber of $\fib(\mathrm{fgt}\circ\widehat{\corho})\to\X$ is the \textit{smooth} $\B^{n-2}U(1)$, \textit{not flat}. This gauging therefore differs from the flat gauging of Theorem~\ref{thm:theta}(d), whose fiber is the flat, hence global, $\Ghat\cong\B^{n-1}\Z$.

\begin{remark}[String 2-connections from the $\theta$-angle of four-dimensional gauge theory]\label{rmk:string-connections}
For $n=4$, let $G$ be a compact, simple and simply connected Lie group, such as $SU(N)$, and let $\widehat c:\B_\nabla G\to\B^3_\nabla U(1)$ be the Chern--Simons refinement of the generator of $H^4(BG;\Z)\cong\Z$ \cite[Example 5.1.5 and Corollary 5.3.1]{FSS12}. Then $\fib(\mathrm{fgt}\circ\widehat c)$ is the stack $\B\mathrm{String}(G)_{\mathrm{conn}}$ of String 2-connections \cite[Equations 3.7.14 and 3.7.16]{Fiorenza:2012tb}, stated there for $G=\mathrm{Spin}$.
The continuous gauging $\fib(\widehat c)$ is the stricter notion set aside in op.\ cit.\ before Equation 3.7.14. By Proposition~\ref{prop:theta-gerbe}(b), $\B\mathrm{String}(G)_{\mathrm{conn}}$ maps to the flat gauging $\fib(I\circ\widehat c)$ by a map that is bijective on $\pi_0$ and $\pi_1$ of fields on every four-manifold and induces an equivalence on shapes, both having shape $B\mathrm{String}(G)$, the $4$-connected cover of $BG$ (the classifying space of the $3$-connected cover of $G$). Since $BG$ is already $3$-connected with $\pi_4BG\cong\Z$, the Hurewicz criterion holds up to degree $4$, so this connected cover is reached in a single gauging rather than requiring the successive steps of Section~\ref{ssec:iterated}. Up to the higher gauge transformations of the smooth $\B^2\R$, the flat gauging of the $\theta$-angle of four-dimensional $G$ gauge theory therefore produces String 2-connections in the sense of op.\ cit. Their $3$-form $H$, with $dH$ the curvature of $\widehat c$, is defined globally up to exact $3$-forms, since global $2$-forms are $1$-morphisms of the kernel $\fib(\mathrm{fgt})$. Physically, String 2-connections are the configurations of the gauge field together with the $3$-form field $H$ of the Green--Schwarz mechanism with modified Bianchi identity $dH\propto\mathrm{tr}\,F^2$. At the topological level, the authors of \cite[Sections 2.2 and 2.3]{Saito:2025idl} describe these configurations by the homotopy fiber $Q$ of the generator $BG\to K(\Z,4)$, namely $B\mathrm{String}(G)$, and use $Q$ to decide which global anomalies of the gauge theory the field $H$ cancels, as in \cite[Section 3.1]{Saito:2025idl} for $G=SU(2)$. The flat gauging refines $Q$ by the connection and by the globally defined $H$. With the gravitational term of the heterotic string, $dH\propto\mathrm{tr}\,F^2-\mathrm{tr}\,R^2$, the space $Q$ is replaced by twisted String structures on spacetime \cite[Sections 2.4 and 3.2]{Saito:2025idl}, which lie outside our setting. Further applications of Theorem~\ref{thm:theta} and Remark~\ref{rmk:chern-weil-currents} to four-dimensional gauge theories are taken up in \cite{PerezLona:applications}.
\end{remark}

\section{Frontiers of the framework}\label{sec:beyond}
In this article, continuing \cite{PerezLona:magnetic}, we have extended our higher-geometric framework to magnetic gauging at the pre-quantum level, realizing it as the op-dual of electric gauging: a homotopy limit over the co-action on the charges in place of the homotopy quotient by an action (Definition~\ref{def:gauged-fields}). The construction needs only a pointed moduli stack $\T$ of TFT's, with no monoidal structure and in particular no grouplike $E_\infty$-structure, and its gauged fields universally trivialize the coupled TFT's (Proposition~\ref{prop:trivialization}). Connected charges support only flat backgrounds when $\Omega\T$ is flat, so varying backgrounds require non-connected charges such as differential ones, where gauging splits into flat and continuous variants (Proposition~\ref{prop:connected-charges-flat} and Definition~\ref{def:flat-continuous}). After specializing to the $\HZ$-linear setting, we derived structural results on when an electric and a magnetic gauging undo each other (Theorem~\ref{thm:duality}). Our computations take $\T=\Bnab{d}$, on topological charges, both in a single step and successively along Postnikov towers, and on differential charges (Theorem~\ref{thm:hurewicz}, Propositions~\ref{prop:modified-sectors} and~\ref{prop:iterated-gauging}, and Theorem~\ref{thm:theta}). We highlight that these hypotheses restrict only the particular results, not the framework as such, so that going further means choosing other targets in a construction that is already in place.

In this final section, we explore the boundary of our hypotheses and the new questions raised by gauging, building on the general remarks of \cite[Section 5]{PerezLona:magnetic} on the scope of the framework. Our $\HZ$-linear results have a definite reach: they capture only the invertible part $\Pic(\Rep G)$ of $\Rep(G)$ in two-dimensional $G$ gauge theory, and a single $\HZ$-linear gauging cannot un-gauge a higher group with nontrivial Postnikov invariants. Section~\ref{ssec:invertible-boundary} discusses the dualizing targets needed to go beyond these limitations. Section~\ref{ssec:stabilization} then places magnetic and electric gauging in a single cofiber sequence, explaining the selected sector of the duality theorem through electric $(-1)$-form symmetries. Finally, Section~\ref{ssec:further} collects several remaining open questions.

\subsection{Limitations of \texorpdfstring{$\HZ$}{HZ}-linear gauging}\label{ssec:invertible-boundary}
\paragraph{The non-invertible remainder.} For pure $G$ gauge theory with $d=2$ and $G$ finite, the magnetic kernel $\B[G,G]$ of the invertible part $\Ss_1$ of $\Rep(G)$ (Remark~\ref{rmk:pic-rep}) is the part of the charges that the invertible backgrounds $\Pic(\Rep G)$ do not detect. By \cite[Section 5, item (ii)]{PerezLona:magnetic}, grouplike $E_\infty$ dualizing objects produce only invertible backgrounds, and non-invertible ones may re-enter through the non-monoidal targets that \cite[Definition 3.3]{PerezLona:magnetic} allows. Gauging shows that this is not enough on connected charges such as $\B G$. There, a pointed target $\T$ enters only through its neutral component $\T^\circ\cong\B\Omega\T$ (Section~\ref{ssec:flatness}), so a composition law on $\T$, invertible or not, adds nothing. Higher-dimensional representations sit in other components of $\T$, outside $\T^\circ$, and their fusion requires non-invertible morphisms. Capturing them therefore calls for maps relative to a reference object $\T_0\to\T$ \cite[Definition 3.3]{PerezLona:magnetic} or a smooth higher categorical target \cite[Section 5, item (i)]{PerezLona:magnetic}.

\paragraph{Beyond $\HZ$-linear duals.} Among invertible symmetries, $\HZ$-linearity is a restriction as well. Whenever $\B\mathsf{H}$ underlies a connective, $d$-truncated $\HZ$-module with finitely generated homotopy groups, the electric gauging by $\mathsf{H}$ is un-gauged by a higher Pontryagin magnetic symmetry (Proposition~\ref{prop:ungauging-pontryagin}). Conversely, no single $\HZ$-linear magnetic symmetry un-gauges a flat $E_\infty$-group $\mathsf{H}$ whose delooping has a nonzero Postnikov class, such as the $3$-group of $\Z_2$ gauge theory with a fermionic Wilson line (Remark~\ref{rmk:delooping-count}), although successive ones do when $\B\mathsf{H}$ is $d$-truncated with finitely generated homotopy groups (Proposition~\ref{prop:iterated-gauging}). Dualizing as $E_\infty$-maps (not necessarily $\HZ$-linear) instead lets the backgrounds couple through stable cohomology operations such as $Sq^2$, but for $\Bnab{d}$ this breaks biduality (Remark~\ref{rmk:Einfty}). Both failures stem from $\Bnab{d}$ being an $\HZ$-module, presented by the Deligne complex, and not from its $d$-truncation.

A candidate beyond $\HZ$-modules comes from Brown--Comenetz duality, which is reflexive on spectra whose homotopy groups are all finite \cite[Corollary 2.6]{BrownComenetz:1976}. Op.\ cit.\ dualizes into $\R/\Z$. We use the dualizing spectrum $I_{\mathbb{Q}/\Z}$ normalized with $\mathbb{Q}/\Z$ \cite[Appendix B.1]{hopkins2005quadratic}, which gives the same duality on spectra with finite homotopy groups and has homotopy groups $\pi_{-k}I_{\mathbb{Q}/\Z}\cong\Hom(\pi_k\mathbb{S},\mathbb{Q}/\Z)$ only in non-positive degrees. The connective cover $\mathbb{J}_d:=\tau_{\ge0}\Sigma^dI_{\mathbb{Q}/\Z}$ is thus $d$-truncated, as \cite[Definition 3.3 and Remark 3.4(f)]{PerezLona:magnetic} requires, and biduality against it holds for connective spectra with finite homotopy groups in degrees at most $d$. As a consistency check, on $\HZ$-modules it gives back the $\HZ$-linear dual against $\Sigma^dH\mathbb{Q}/\Z$, since $\RHom_{\mathbb{S}}(H\Z,I_{\mathbb{Q}/\Z})\cong H\mathbb{Q}/\Z$. We therefore expect that $\Disc\,\Omega^\infty\mathbb{J}_d$, or a differential refinement of it compatible with $\Bnab{d}$, un-gauges the electric gauging by every flat $(d-1)$-truncated $E_\infty$-group with finite homotopy groups in a single step, in the sense of Theorem~\ref{thm:duality}(3). Constructing such a differential refinement explicitly and verifying this expectation is left to future work.

Using a target built from $I_{\mathbb{Q}/\Z}$, however, comes at a price in the phases: a class of degree $d$ on $\Sigma$ with values in $I_{\mathbb{Q}/\Z}$ is a character of the stable homotopy group $\pi^s_d(\Sigma_+)$ \cite[Appendix B.1]{hopkins2005quadratic}. Turning backgrounds into phases therefore requires a fundamental class in \textit{stable framed bordism}, supplied by a stable framing of $\Sigma$ via the Pontryagin--Thom construction, rather than an orientation. Tangential structure enters in the same way for the invertible spin symmetries of \cite[Remark 4.11 and Section 5]{PerezLona:magnetic}, where Anderson duals were proposed as targets, and single-step un-gauging gives a further reason to consider them. A similar need arises from generalized cohomology: following \cite{Chen:2023czk}, the authors of \cite[Footnote 4]{Dierigl:2026sok} propose constraints valued in a generalized cohomology theory $E$, with the classifying space of $E^m$ in place of $K(A,m)$, whose single-step gauging would likewise require a dualizing object that is not an $\HZ$-module.

\subsection{Stabilization and the \texorpdfstring{$(-1)$}{(-1)}-form origin of sector selection}\label{ssec:stabilization}
In \cite[Section 5]{PerezLona:magnetic}, we already discussed the advantages and trade-offs of passing to the stable setting. For gauging, a central advantage is that \textit{fiber and cofiber sequences coincide, automatically placing magnetic and electric gauging in one sequence}. Suppose that $q=\evt_{\Ss}\circ\widehat{\corho}:\X\to\Sdual$ lifts along $\Omega^\infty$ to a map $\tilde q:\X\to\Sdual$ in $\Mod_{\HZ}(\textbf{H})$, for connective $\HZ$-module structures on $\X$ and $\Sdual$, denoted by the same letters. This holds, for instance, for abelian higher gauge theories and compact bosons, $\X=\B^p_\nabla U(1)$, with $\HZ$-linear co-symmetries. Let $F:=\fib(\tilde q)$ in the stable $\infty$-category $\Mod_{\HZ}(\textbf{H})$. Since $\Omega^\infty$ preserves limits, $\Omega^\infty F\cong\X^{\Ss}$. This fiber sequence gives the cofiber sequence
\begin{equation}\label{eq:stable-triangle}
    \Sigma^{-1}\Sdual\longrightarrow F\longrightarrow\X\xrightarrow{\ \tilde q\ }\Sdual.
\end{equation}
Read from the right, this sequence is magnetic gauging, the fiber of $\tilde q$. Read from the left, it is electric gauging by $\Sigma^{-1}\Sdual$, whose underlying group is $\Omega^\infty\Sigma^{-1}\Sdual\cong\Ghat$, and the cofiber of its action is $\X$. In $\Mod_{\HZ}(\textbf{H})$, the two gaugings are thus manifestly inverse to each other, for the non-connective electric symmetry $\Sigma^{-1}\Sdual$. For Maxwell theory, both readings are familiar operations (Example~\ref{ex:maxwell-triangle}).

\begin{example}[Maxwell theory as one cofiber sequence]\label{ex:maxwell-triangle}
Let $d=4$, $\X=\B_\nabla U(1)$ and $N\ge2$. Multiplication by $N$ on the presentation $A_1$ of Example~\ref{ex:c1-extensions} gives a cofiber sequence of $\HZ$-modules
\begin{equation}\label{eq:maxwell-triangle}
    \B_\nabla U(1)\xrightarrow{\ N\ }\B_\nabla U(1)\xrightarrow{\ r\ }\B^2\Disc\Z_N,
\end{equation}
where $r$ is the reduction mod $N$ of the integral class. Read from the left, the first map is the quotient by the electric $\Z_N$ $1$-form symmetry $\B\Disc\Z_N$ of the first term, so the middle term is its electric gauging. Read from the right, $r$ is the map $q$ of the magnetic $\Z_N$ $1$-form symmetry $\Ss_\alpha\cong\B^2\Disc\widehat{\Z_N}$ of Proposition~\ref{prop:modified-sectors} with $\alpha=r$, up to biduality, and its fiber gives the gauged fields of Example~\ref{ex:c1-extensions}(iii). Since $\Sdual\cong\B^2\Disc\Z_N$ is connected, $\X_0=\X$, and the two gaugings are inverse to each other. Both return Maxwell theory, with the normalization of the charges changed by $N$.
\end{example}

The stable reading differs from the duality theorem in two ways. First, it does not give un-gauging (Theorem~\ref{thm:duality}(3)) by itself. For an electric gauging by an $\HZ$-linear translation action $\mathsf{H}\to\mathcal{Z}$, the cofiber sequence $\mathsf{H}\to\mathcal{Z}\to\X\to\Sigma\mathsf{H}$ returns $\mathcal{Z}$ as the fiber of the connecting map, but this map arises as the map $q$ of a magnetic symmetry only when $\Sigma\mathsf{H}$ is the dual of some $\Ss$, which requires a reflexivity result such as Proposition~\ref{prop:resolved-duals}(4). Second, the stable reading recovers all of $\X$, whereas the electric gauging of $\X^{\Ss}$ by $\Ghat$ recovers only the selected sector $\X_0$. The reason is that $\Sigma^{-1}\Sdual$ is not connective in general, with $\pi_{-1}\Sigma^{-1}\Sdual\cong\pi_0\Sdual$ serving as the sheaf of parameters for an electric $(-1)$-form symmetry. Because $\Omega^\infty$ preserves geometric realizations of connective $\HZ$-modules, $\X^{\Ss}\dslash\Ghat$ is $\Omega^\infty$ of the cofiber of $\tau_{\ge0}\Sigma^{-1}\Sdual\to\tau_{\ge0}F$, which uses only the connective part $\Ghat$ and discards both $\pi_{-1}\Sigma^{-1}\Sdual$ and $\pi_{-1}F\cong\mathrm{coker}(\pi_0\tilde q)$. Passing to connective covers thus leaves $\ker(\pi_0\tilde q)$ in place of $\pi_0\X$, producing $\X_0$. The two agree precisely when $\pi_0\tilde q=0$, for instance when $\Sdual$ is connected, as in Example~\ref{ex:maxwell-triangle}.

Outside the stable setting, the $(-1)$-form part can be restored without any linear structure on $\X$, by replacing the basepoint of $\Sdual$ with a family $p:\mathcal{P}\to\Sdual$. The gauged fields relative to $p$ are $\X_p:=\X\times_{\Sdual}\mathcal{P}$, in analogy with the relative maps of \cite[Definition 3.3 and Remark 3.4(b)]{PerezLona:magnetic}. They carry an electric $(-1)$-form symmetry given by the \v{C}ech nerve of $\X_p\to\X$, pulled back from that of $p$, which identifies parameters in $\mathcal{P}$ with the same image in $\Sdual$. Since colimits in $\textbf{H}$ are universal \cite[Theorem 6.1.0.6]{lurie-htt}, its quotient is $\X\times_{\Sdual}\mathrm{im}(p)$, the part of $\X$ over the image $\mathrm{im}(p)$ of $p$ \cite[Proposition 6.2.3.4]{lurie-htt}. When $p$ is the basepoint, this quotient is $\X^{\Ss}\dslash\Ghat\cong\X_0$, whereas when $p$ is an effective epimorphism (surjective on $\pi_0$), it recovers all of $\X$. Restricting to the selected sector is thus an artifact of working with the pointed magnetic kernel, which sees only the basepoint of $\Sdual$. We leave electric $(-1)$-form gaugings and relative kernels to future work, alongside non-effective magnetic symmetries and decomposition.

\subsection{Open questions}\label{ssec:further}

\begin{enumerate}[label=(\roman*)]
\item \textit{A continuous round trip.} By Theorem~\ref{thm:theta}(c) with $n=d$, gauging smooth $\theta$ gives the \textit{flat} dual symmetry $\Ghat=\flat\B^{d-2}U(1)$, and its electric gauging returns only the flat-charge sector $\X_0$. The dual $\Sdual\cong\B^{d-1}_\nabla U(1)$ is itself connection-valued, with neutral component $\B\Ghat$, and its components $\pi_0\Sdual\cong\Omega^d_{\mathrm{cl}}$ are the parameters of the $(-1)$-form part that the electric gauging by $\Ghat$ discards (Section~\ref{ssec:stabilization}). Keeping the magnetic gauging unchanged, recovering all of $\X$ should require a connection-valued electric gauging of the $(d-2)$-form $U(1)$ symmetry refining $\Ghat$, which we do not define here (Remark~\ref{rmk:dynamical}), whereas the relative gauged fields $\X_p$ recover $\X$ by modifying the magnetic gauging instead. The form degrees match the dynamical gauging of \cite[Equation 1.3 and Section 4.1]{Antinucci:2026rsw}, which sends a $U(1)$ $p$-form symmetry to a $U(1)$ $(d-p-3)$-form symmetry for $0\le p\le d-2$, returning the $\theta$-angle $(-1)$-form symmetry at $p=d-2$. A candidate framework for such connection-valued electric gaugings is provided by the derived higher symmetry groups of \cite{Bunk:2026bha}, where for $\X=\B^nU(1)$ and a \v{C}ech cocycle $x$ on a good open cover the derived $p$-form connections on $x$ agree canonically with the \v{C}ech--Deligne ones \cite[Theorem 5.20]{Bunk:2026bha}. The same open question applies to continuous gaugings of other refined magnetic symmetries, including Chern--Weil currents of degree $n<d$ outside Theorem~\ref{thm:theta} (Remark~\ref{rmk:chern-weil-currents}), and to continuous round trips with smooth $\mathsf{H}$.

\item \textit{Differential cochains and gauged fields.} Both the field $C$ of our flat gauging and the differential cochain $\check H$ that \cite[Appendix A.2]{Dierigl:2026sok} adds by hand make a Chern--Weil current exact (Remark~\ref{rmk:chern-weil-currents}(a)). The open question is the relation between $\check H$ and $C$, and whether the theory with $\check H$ can be cast in terms of a homotopy pullback in $\textbf{H}$.

\item \textit{Presentation independence of resolved gauging.} Let $\mathbf{Gau}_\T$ be the $\infty$-category of gauging data $(\widehat{\corho}:\X\to\Y,\,i:\Ss\to[\Y,\T]_*)$, with $\Ss$ a connective $\HZ$-module and $i$ $\HZ$-linear. A morphism $(\widehat{\corho},i)\to(\widehat{\corho}',i')$ consists of maps $\X\to\X'$ and $g:\Y\to\Y'$ that commute with the refined co-symmetries, together with an $\HZ$-linear map $h:\Ss'\to\Ss$ such that $i\circ h\cong[g,\T]_*\circ i'$. For the derived dual, \eqref{eq:transpose-chain} is natural in $\Y$ and in $\Ss$, so that $h^\vee\circ\evt_{\Ss}\cong\evt_{\Ss'}\circ g$, and the gauged fields form a functor
\begin{equation}
    \mathbf{Gau}_\T\longrightarrow\textbf{H},\qquad(\widehat{\corho},i)\longmapsto\X^{\Ss}=\fib\left(\evt_{\Ss}\circ\widehat{\corho}\right),
\end{equation}
which depends only on the structure map $c$ pulled back to $\X$. For the resolved dual, the same formula defines a functor only on presented data, namely pointed simplicial presheaves presenting $\widehat{\corho}$, complexes $P_{\Ss}$ as in Definition~\ref{def:resolved-dual}, and resolved structure maps, with chain maps as morphisms. This functor does not invert all quasi-isomorphisms of presentations (Remark~\ref{rmk:presentation}), and the open question is which ones it inverts. A presentation has three ingredients: the co-symmetry and the charges, the chain-level structure map, and the complex $P_{\Ss}$. We know only part of the answer for the first two. Regarding the charges, the gauged fields depend only on the resolved structure map pulled back to $\X$ (Lemma~\ref{lem:X-level}(b)). As for the structure map, on discrete charges with presentations (i) and (ii) of Definition~\ref{def:resolved-dual}, the homotopy sheaves of the resolved magnetic map do not depend on the chain-level lift (Lemma~\ref{lem:robust}), whereas on differential charges Theorem~\ref{thm:theta} uses the Beilinson--Deligne pairings and we do not yet have an analogous independence result. Turning to the complex $P_{\Ss}$, the conjecture below is the first case to test.

\begin{conjecture}[Presentation comparison]\label{conj:presentation}
Let $2\le k\le d$, and present $\flat\B^kU(1)$ by the de Rham complex $[\Z\hookrightarrow\R\xrightarrow{d}\Omega^1\to\cdots\to\Omega^k_{\mathrm{cl}}]$. Then its resolved dual against $\Bnab{d}$ is $\B^{d-k}\Z$, compatibly with the quasi-isomorphism from the presentation by $\UUf$ at level $k+1$ of Proposition~\ref{prop:resolved-duals}(2).
\end{conjecture}
A proof would in particular need the Hom sheaves $\iHom(\Omega^j,\Omega^m)$ for $j\ge1$ and $\iHom(\Omega^j_{\mathrm{cl}},\Omega^m)$ for $j\ge2$, beyond those of Lemma~\ref{lem:hom-sheaves}.

\item \textit{Bordism and anomalies of the gauged theories.} The bordism groups and anomalies of modified topological sectors are computed in \cite[Section 4]{Dierigl:2026sok}. Extending this anomaly analysis beyond the topological spaces $Q$ to the full gauged field stacks of this article, including differential data such as the $\R$-connections of Example~\ref{ex:c1-extensions}, and to the anomalies of their dual electric symmetries $\Ghat$ is left open. A related question concerns the extension \eqref{eq:mag-after}. By Corollary~\ref{cor:mag-after}, the magnetic symmetry backgrounds with a mixed anomaly with $\Ghat$ do not descend to $\X_0$, and those that descend are extended by the magnetic symmetries $[\B\shape\Ghat,\T]_*$ dual to $\Ghat$. On the electric side, a $0$-form symmetry $G$ with a mixed anomaly linear in the background of a gauged finite abelian $0$-form symmetry survives the gauging as a (higher-group) extension of $G$ by the dual symmetry \cite[Section 2.3]{Tachikawa:2017gyf}. We do not know whether the extension class of this sequence is the magnetic counterpart of these extensions, and which mixed anomalies of the gauged theories it records.
\item \textit{Un-gauging and symmetry TFT's.} We expect the pre-quantum dualities of this article to have counterparts in symmetry TFT's (SymTFT's). For a global electric $p$-form symmetry $\mathsf{H}=\B^p\Disc A$ ($0\le p\le d-1$) with $A$ finite abelian, the un-gauging of Remark~\ref{rmk:quantum-symmetries} relates the charges $\B\mathsf{H}=\B^{p+1}\Disc A$ of the gauged theory and the magnetic symmetry $\Ss=\B^{d-p-1}\Disc\widehat A$. In the language of \cite[Sections 3.4--3.5, Definition 3.33 and Proposition 3.36]{Freed:2022qnc}, their underlying spaces $K(A,p+1)$ and $K(\widehat A,d-p-1)$ are the target spaces of the $(d+1)$-dimensional finite homotopy theory of the $\pi$-finite spectrum $\Sigma^{p+1}HA$ and of its electromagnetic dual $\Sigma^{d-p-1}H\widehat A$, and the duality exchanges their Dirichlet and Neumann boundary conditions. We expect that un-gauging is the pre-quantum counterpart of this exchange. For $U(1)$ symmetries, the SymTFT's before and after dynamical gauging are two topological limits of one bulk (higher-form) Maxwell theory \cite[Section 1 and Equation 1.4]{Antinucci:2026rsw}, with the degrees of item (i), and we do not know a pre-quantum counterpart of these limits.
\end{enumerate}

\section*{Acknowledgments}
We thank Markus Dierigl for comments on a draft of this article and for pointing out \cite{Saito:2025idl}. We are grateful to Severin Bunk, Hyungrok Kim, Urs Schreiber and Eric Sharpe for discussions and correspondence related to this work. For hospitality and the opportunity to present these results, we thank Luigi Alfonsi and Charles A.S.~Young at the University of Hertfordshire (Department of Physics, Astronomy and Mathematics), Iñaki García Etxebarria at Durham University (Department of Mathematics), and the Department of Physics at Leipzig University. We also thank the audiences of those seminars for their questions.

Proofreading and presentation refinement were assisted by Anthropic Claude. We retain full responsibility for the manuscript's contents.

\appendix
\section{Dold--Kan levels, linear duals and Hom-sheaf computations}\label{app:dk}
Continuing the conventions of \cite[Appendix A]{PerezLona:magnetic}, this appendix collects the functors and chain-level computations behind Sections~\ref{sec:linear-gauging} and~\ref{sec:pontryagin-gauging}, in the order in which they are used. Throughout, all complexes are cochain complexes of sheaves of abelian groups on $\CartSp$, except the chain complexes of presheaves $\widetilde\Z_\bullet(\Y)$ of Appendix~\ref{app:dk-spectra} and the homology resolutions $F$ of Appendix~\ref{app:dk-blocks}. Thus $\R$ stands for the sheaf $\Cinf(-,\R)$, $\Z$ for the constant sheaf, and $\Omega^k$ for the sheaf of $k$-forms, with $\Omega^{-1}:=0$. Appendices~\ref{app:dk-conventions} and~\ref{app:dk-spectra} fix the Dold--Kan levels, sign conventions, $\HZ$-module functors and chain-level models used in Section~\ref{sec:linear-gauging}. Appendix~\ref{app:dk-hom-sheaves} computes the basic Hom sheaves between terms of our complexes, which Appendices~\ref{app:dk-flat-circle} and~\ref{app:dk-resolved} use to obtain the resolved duals of flat and torsion symmetries (Proposition~\ref{prop:resolved-duals}). Appendix~\ref{app:dk-blocks} constructs explicit resolved structure maps on discrete charges for Sections~\ref{ssec:pontryagin-duals} and~\ref{ssec:topological}, and Appendices~\ref{app:dk-pairing} and~\ref{app:dk-smooth-circle} treat the Beilinson--Deligne pairing and the smooth circle behind Theorem~\ref{thm:theta}.

\subsection{Dold--Kan levels, complexes and signs}\label{app:dk-conventions}
For good and brutal truncations, Hom complexes and the Dold--Kan correspondence, we follow \cite[Items 1.2.7 and 2.7.4, and Theorem 8.4.1]{Weibel_1994} and \cite[Definition A.31]{PerezLona:magnetic}, with the shift and sign conventions fixed below. Presentations of smooth stacks by complexes of sheaves on $\CartSp$, including the Deligne complexes, follow \cite[Section 3.2.3]{FSS12}.

\paragraph{Dold--Kan levels.} For a cochain complex $C$ and an integer $r\ge0$, we set
\begin{equation}
    \DK_r(C):=\DK\left((\tau^{\le r}C)[r]\right),\qquad \pi_j\DK_r(C)\cong H^{r-j}(C)\quad (j\ge0),
\end{equation}
and call $r$ the \textit{level} at which $C$ presents $\DK_r(C)$. Here, $\tau^{\le r}$ is the good truncation in cochain degrees (written with a superscript to distinguish it from the Postnikov truncation $\tau_{\le n}$ of objects of $\textbf{H}$), $\DK$ is applied objectwise to the resulting connective chain complex, and $H^m(C)$ is the cohomology sheaf, the sheafification of $U\mapsto H^m(C(U))$. Under $\DK_r$, cochain degrees $\le r$ thus correspond to homotopy degrees $\ge0$. When $\tau^{\le r}C$ is bounded with terms acyclic on Cartesian spaces, the objectwise $\DK$ already satisfies descent, as in the proof of \cite[Lemma 4.9]{PerezLona:magnetic}.

A closed morphism $C\to D$ of cochain degree $s-r$ induces a map $\DK_r(C)\to\DK_s(D)$, cochain homotopies induce homotopies \cite[Theorem 8.4.1]{Weibel_1994}, and quasi-isomorphisms on every Cartesian space induce equivalences \cite[Proposition 3.2.14]{FSS12}. For shifts and loopings, if $H^j(C)=0$ for $j>t$ with $t\le r$, then $C[r]$ has no homology in chain degrees below $r-t$ and $\DK_r(C)\cong\B^{r-t}\DK_t(C)$, while $\Omega^k\DK_r(C)\cong\DK_{r-k}(C)$ holds for every $C$ and $k\le r$.

\paragraph{The complexes $A_n$, $\UUf$ and $\UU$.}
\begin{itemize}
\item The \textit{additive Deligne complex} $A_n=[\Z\hookrightarrow\R\xrightarrow{d}\Omega^1\xrightarrow{d}\cdots\xrightarrow{d}\Omega^n]$ sits in cochain degrees $0,\dots,n+1$, with $A^0=\Z$, $A^1=\R$ and $A^j=\Omega^{j-1}$ for $2\le j\le n+1$. Then $\Bnab{n}=\DK_{n+1}(A_n)$. This is the complex of \cite[Lemma 4.9]{PerezLona:magnetic}, where $A_n$ is regraded as a connective chain complex with $\Z$ in chain degree $n+1$ and $\Omega^j$ in chain degree $n-j$. Thus $\DK_{n+1}(A_n)$ here is $\DK(C)$ there. The projection $p:A_{n-1}\to\Z[0]$ onto the degree-$0$ term is a chain map, and $\DK_n(p):\B^{n-1}_\nabla U(1)\to\B^n\Z$ is the underlying-class map $I$. 
\item The \textit{flat circle complex} is $\UUf=[\Z\hookrightarrow\R\xrightarrow{d}\Omega^1_{\mathrm{cl}}]$ in degrees $0,1,2$, with the canonical inclusion $\iota:\UUf\hookrightarrow A_n$ for $n\ge1$ (identity on $\Z$ and $\R$, and $\Omega^1_{\mathrm{cl}}\subset\Omega^1$). 
\item The \textit{smooth circle complex} is $\UU=[\Z\hookrightarrow\R]$ in degrees $0,1$, with the quotient $q^{\flat}:\UUf\to \UU$ killing $\Omega^1_{\mathrm{cl}}$. At level $1$, $\tau^{\le1}\UUf=[\Z\hookrightarrow\R^\delta]$ presents $\flat U(1)$ (Appendix~\ref{app:dk-resolved}), and $q^{\flat}$ presents the flat counit $\epsilon^\flat_{U(1)}:\flat U(1)\to U(1)$, since it is the identity on global sections.
\end{itemize}
\paragraph{Hom complexes and signs.} The internal Hom complex is
\begin{equation}
    \iHom^m(P,Q)=\prod_j\iHom(P^j,Q^{j+m}),\qquad Df=d_Qf-(-1)^mf\,d_P,
\end{equation}
with the indexing and the sign of \cite[Tag 0A8H]{stacks-project}, there for complexes of modules, here with the Hom sheaves as terms. This complex is underived, and the canonical map $\iHom^\bullet(P,Q)\to\iRHom(P,Q)$ is an equivalence whenever $P$ is bounded with terms finite sums of $\Z$. Indeed, both sides take the degreewise split short exact sequences of the brutal truncations of $P$ to fiber sequences, so by induction on the length of $P$ it suffices to take $P=\Z[m]$, where both sides are $Q[-m]$ since $\iHom(\Z,-)$ is the identity and $\Z$ is the tensor unit.

Shifts are written $(C[n])^m=C^{m+n}$ with $d_{C[n]}=(-1)^nd_C$ \cite[Tag 011G]{stacks-project}, and the identity map identifies $\iHom^\bullet(C,A)[n]$ with $\iHom^\bullet(C,A[n])$ as complexes. Under the tensor--Hom adjunction, a chain map $i:P\to\iHom^\bullet(C,A)[n]$ corresponds to its \textit{transpose} $i^t:C\to\iHom^\bullet(P,A)[n]$, $i^t(\sigma)(p)=(-1)^{|p||\sigma|}i(p)(\sigma)$, sending chain maps to chain maps and chain homotopies to chain homotopies. Both evaluation maps $\iHom^\bullet(P,Q)\otimes P\to Q$, $f\otimes p\mapsto f(p)$, and $P\otimes\iHom^\bullet(P,Q)\to Q$, $p\otimes f\mapsto(-1)^{|p||f|}f(p)$, are chain maps. Because the sign in $i^t$ matches this Koszul sign, evaluation composed with $i^t\otimes1$ and evaluation composed with $1\otimes i$ give the same pairing $C\otimes P\to A[n]$, namely $\sigma\otimes p\mapsto i^t(\sigma)(p)$. Transposition commutes with precomposition by degree-$0$ chain maps $g:P'\to P$ and $h:C'\to C$, that is, $(i\circ g)^t=\iHom^\bullet(g,A)[n]\circ i^t$ and $\left(\iHom^\bullet(h,A)[n]\circ i\right)^t=i^t\circ h$, while for maps of nonzero degree these identities hold up to a Koszul sign. Any other fixed choice of sign conventions alters the maps below only by degree-dependent signs, which are automorphisms and leave every quasi-isomorphism and equivalence unaffected.

\subsection{Spectrum objects, \texorpdfstring{$\HZ$}{HZ}-modules and the Dold--Thom unit}\label{app:dk-spectra}
We collect the functors relating pointed objects of $\textbf{H}$ to $\HZ$-module objects, and their presentations by complexes. Let $\mathrm{Sp}(\textbf{H})$ be the stable $\infty$-category of spectrum objects in $\textbf{H}$ \cite[Definition A.23]{PerezLona:magnetic}, and $\Mod_{\HZ}:=\Mod_{\HZ}(\mathrm{Sp}(\textbf{H}))$ its $\infty$-category of $\HZ$-modules \cite[Remark A.32]{PerezLona:magnetic}, with tensor product $\otimes_{\HZ}$ and internal Hom $\iRHom_{\HZ}$. We identify connective $\HZ$-modules with connective complexes of abelian sheaves (op.\ cit.). There is an adjunction
\begin{equation}\label{eq:Zt-adjunction}
\Zt[-]:=\HZ\otimes\Sigma^\infty(-):\textbf{H}_{*/}\longrightarrow\Mod_{\HZ},\qquad\Omega^\infty:\Mod_{\HZ}\longrightarrow\textbf{H}_{*/},\qquad\Zt\dashv\Omega^\infty,
\end{equation}
where $\Omega^\infty$ forgets the $\HZ$-module structure and takes the zeroth object $E_0$ of the underlying spectrum object. It is the composite of two adjunctions. The first is $\Sigma^\infty\dashv\Omega^\infty$ between $\textbf{H}_{*/}$ and $\mathrm{Sp}(\textbf{H})$ \cite[Proposition 1.4.4.4, statement (2$'$) of the proof]{lurie2017higher}, where $\Sigma^\infty\Y$ is the suspension spectrum object of $\Y$. The second is the free $\HZ$-module functor $\HZ\otimes-:\mathrm{Sp}(\textbf{H})\to\Mod_{\HZ}$, left adjoint to the functor that forgets the module structure \cite[Corollaries 4.2.4.8 and 4.5.1.6]{lurie2017higher}. The functor $\Zt$ lands in connective modules. Under the equivalence between connective spectrum objects and grouplike $E_\infty$-objects of $\textbf{H}$ \cite[Remark A.30]{PerezLona:magnetic}, $\Omega^\infty$ of a connective module is the underlying object of the corresponding grouplike $E_\infty$-object.

\paragraph{Smash products and tensor products.} The functor $\Zt$ turns the smash product \eqref{eq:smash} into the tensor product of $\HZ$-modules. Concretely, we have equivalences
\begin{equation}\label{eq:Zt-monoidal}
    \Zt[\mathcal{W}\wedge\mathcal{W}']\cong\Zt[\mathcal{W}]\otimes_{\HZ}\Zt[\mathcal{W}'],
\end{equation}
natural in the pointed objects $\mathcal{W}$ and $\mathcal{W}'$, which make $\Zt$ symmetric monoidal. They are the composite of two symmetric monoidal structures, one on each factor of $\Zt=\HZ\otimes\Sigma^\infty$.
\begin{itemize}
\item The free module functor is symmetric monoidal from the smash product $\otimes$ of spectrum objects to $\otimes_{\HZ}$, that is, $\HZ\otimes(E\otimes E')\cong(\HZ\otimes E)\otimes_{\HZ}(\HZ\otimes E')$. Let $\mathbb{S}$ be the sphere spectrum object, the unit of $\otimes$, so that $\mathrm{Sp}(\textbf{H})\cong\Mod_{\mathbb{S}}(\mathrm{Sp}(\textbf{H}))$ as symmetric monoidal $\infty$-categories \cite[Proposition 3.4.2.1 and Example 3.3.1.12]{lurie2017higher}. The free module functor is then the base change $\HZ\otimes_{\mathbb{S}}-$ along the unit map $\mathbb{S}\to\HZ$, and base change along a map of commutative algebras is symmetric monoidal \cite[Theorem 4.5.3.1 and Remark 4.5.3.2]{lurie2017higher}. The product of $\HZ$ enters through the module structure of $\HZ\otimes E$ and through the equivalence $(\HZ\otimes E)\otimes_{\HZ}\HZ\cong\HZ\otimes E$ behind the displayed one.
\item The functor $\Sigma^\infty$ is symmetric monoidal from $\wedge$ to $\otimes$, that is, $\Sigma^\infty(\mathcal{W}\wedge\mathcal{W}')\cong\Sigma^\infty\mathcal{W}\otimes\Sigma^\infty\mathcal{W}'$. To see this, let $\mathrm{Pr}^{\mathrm{L}}$ be the $\infty$-category of presentable $\infty$-categories and colimit-preserving functors \cite[Definition 5.5.3.1]{lurie-htt}, with the tensor product of \cite[Proposition 4.8.1.15]{lurie2017higher}. Its commutative algebras are the presentable $\infty$-categories with a symmetric monoidal structure that preserves colimits separately in each variable \cite[Remark 4.8.1.9]{lurie2017higher}, such as $\textbf{H}$ with the Cartesian product. Let $\mathcal{S}_*$ be the $\infty$-category of pointed $\infty$-groupoids and $\mathrm{Sp}$ that of spectra. Then $\textbf{H}_{*/}\cong\textbf{H}\otimes\mathcal{S}_*$ and $\mathrm{Sp}(\textbf{H})\cong\textbf{H}\otimes\mathrm{Sp}$ \cite[Examples 4.8.1.21 and 4.8.1.23]{lurie2017higher}, and under these equivalences $\Sigma^\infty$ is $\textbf{H}\otimes\Sigma^\infty$. Both $\mathcal{S}_*$ and $\mathrm{Sp}$ are idempotent commutative algebras in $\mathrm{Pr}^{\mathrm{L}}$, with units $S^0$ and the sphere spectrum, so that $\Sigma^\infty:\mathcal{S}_*\to\mathrm{Sp}$ is a map of commutative algebras \cite[Propositions 4.8.2.9, 4.8.2.11 and 4.8.2.18]{lurie2017higher}. Tensor products of commutative algebras are their coproducts \cite[Proposition 3.2.4.7]{lurie2017higher}, so $\textbf{H}\otimes\Sigma^\infty$ is again a map of commutative algebras, that is, a symmetric monoidal functor. The tensor product that $\textbf{H}_{*/}$ obtains in this way is the smash product, as for pointed $\infty$-groupoids \cite[Remark 4.8.2.14]{lurie2017higher}. Indeed, both preserve colimits separately in each variable, both send $(\mathcal{A}_+,\mathcal{B}_+)$ to $(\mathcal{A}\times\mathcal{B})_+$, and every pointed object is the cofiber $\mathcal{W}\cong\cofib(*_+\to\mathcal{W}_+)$.
\end{itemize}

\paragraph{The Dold--Thom unit.} Recall that for a pointed connected CW complex $X$, the infinite symmetric product $\mathrm{SP}^\infty(X)$ is the free commutative topological monoid on $X$ with unit the basepoint. The Dold--Thom theorem states that $\pi_k\mathrm{SP}^\infty(X)\cong H_k(X;\Z)$ for $k\ge1$, and that the inclusion $X\to\mathrm{SP}^\infty(X)$ induces the Hurewicz map \cite[Section 4K, Theorem 4K.6 and subsequent paragraph]{hatcher2002algebraic}. In $\textbf{H}$, the object $\Omega^\infty\Zt[\Y]$ and the unit of \eqref{eq:Zt-adjunction}, a natural pointed map, take the roles of $\mathrm{SP}^\infty$ and of this inclusion. We therefore call the unit
\begin{equation}\label{eq:dold-thom}
    u_\Y:\Y\longrightarrow\Omega^\infty\Zt[\Y],
\end{equation}
the \textit{Dold--Thom unit}. Its homotopy sheaves are computed by a chain-level model, as follows.

Let $\Y$ be presented by a pointed simplicial presheaf. We use the free--forgetful adjunction between pointed simplicial presheaves and simplicial abelian presheaves. The left adjoint sends $\Y$ to the levelwise reduced free abelian presheaf $\Z\Y/\Z*$, the right adjoint forgets the group structure while pointing by $0$, and the unit sends each simplex to the corresponding generator. Let $\widetilde\Z_\bullet(\Y)$ be the normalized chain complex of $\Z\Y/\Z*$, the reduced normalized chains of $\Y$, regarded as a complex of presheaves in cochain degrees $\le0$. Then $\Zt[\Y]$ corresponds to the sheafification of $\widetilde\Z_\bullet(\Y)$, so that
\begin{equation}
    \Omega^\infty\Zt[\Y]\cong\DK_0\widetilde\Z_\bullet(\Y),
\end{equation}
and the unit of the free--forgetful adjunction presents the Dold--Thom unit, $u:\Y\to\DK_0\widetilde\Z_\bullet(\Y)$. Indeed, objectwise, the forgetful functor creates weak equivalences and fibrations \cite[Theorem III.2.8]{GoerssJardine:1999}, and the free functor preserves weak equivalences \cite[Proposition III.2.16]{GoerssJardine:1999}, hence so does its natural retract $\widetilde\Z_\bullet$. The resulting Quillen adjunction of projective model structures descends to the local ones, which are combinatorial, and a Quillen adjunction of combinatorial model categories induces an adjunction of the underlying $\infty$-categories \cite[Corollary 1.3.4.26 and Remark 1.3.4.27]{lurie2017higher}. Under the Dold--Kan correspondence, its right adjoint is $\Omega^\infty$, so its left adjoint is $\Zt$.

The homotopy sheaves of $\Omega^\infty\Zt[\Y]$ are therefore the homology sheaves of $\widetilde\Z_\bullet(\Y)$, the sheafified reduced homology of $\Y$. This is the sheaf version of the fact that smashing with the Eilenberg--MacLane spectrum $\HZ$ computes reduced integral homology. For a pointed connected Kan complex, the map induced by the unit on homotopy groups is the Hurewicz map \cite[Section III.3]{GoerssJardine:1999}. For a discrete object $\Y=\Disc\mathsf{Y}$, with $\mathsf{Y}$ a pointed connected Kan complex, we write $\widetilde C_\bullet:=\widetilde\Z_\bullet(\Disc\mathsf{Y})$, the reduced normalized chain complex of $\mathsf{Y}$, with $\widetilde C_q$ in cochain degree $-q$. It is a complex of constant free sheaves. Hence the homotopy sheaves of $\Omega^\infty\Zt[\Disc\mathsf{Y}]$ are the constant sheaves $\widetilde H_k(\mathsf{Y})$, and $\pi_k(u_{\Disc\mathsf{Y}})$ is the Hurewicz map $\pi_k\mathsf{Y}\to\widetilde H_k(\mathsf{Y})$. For a complex of abelian sheaves $A$, we write $\widetilde C^\bullet(\mathsf{Y};A):=\iHom^\bullet(\widetilde C_\bullet,A)$ for the reduced cochains of $\mathsf{Y}$ with coefficients in $A$.

\paragraph{Pairings into $\T$ and the Alexander--Whitney map.} The resolved duals and resolved structure maps of Sections~\ref{ssec:resolved-dual} and~\ref{ssec:kernel} are defined on presentations. The target $\T\cong\DK_{d+1}(A_\T)$ is obtained by Dold--Kan from the complex $A_\T$, and the symmetry is $\Ss\cong\DK_\ell(P_{\Ss})$ (Definition~\ref{def:resolved-dual}). Maps into $\T$ are therefore written as chain maps into $A_\T$, and pairings with values in $\T$ as chain maps out of tensor products of complexes. The functor $\DK$ turns such pairings into maps of stacks through the Alexander--Whitney map \cite[Item 8.5.4]{Weibel_1994}, which makes $\DK$ lax monoidal \cite[Section 2.3, Equation 2.8]{SchwedeShipley:2003}. At Dold--Kan levels, it is a natural map
\begin{equation}
    \mathrm{AW}:\DK_a(C)\times\DK_b(C')\longrightarrow\DK_{a+b}(C\otimes C'),
\end{equation}
which is bilinear in each simplicial degree, and so sends $\DK_a(C)\vee\DK_b(C')$ to $0$. The presentation map $\chi_\Y$ of \eqref{eq:comparison-maps} is the adjoint of the pairing
\begin{equation}\label{eq:presentation-pairing-chi}
\begin{split}
    &\Y\times\DK_{d+1}\iHom^\bullet\left(\widetilde\Z_\bullet(\Y),A_\T\right)\xrightarrow{\ u\times1\ }\DK_0\widetilde\Z_\bullet(\Y)\times\DK_{d+1}\iHom^\bullet\left(\widetilde\Z_\bullet(\Y),A_\T\right)\\
    &\qquad\xrightarrow{\ \mathrm{AW}\ }\DK_{d+1}\left(\widetilde\Z_\bullet(\Y)\otimes\iHom^\bullet\left(\widetilde\Z_\bullet(\Y),A_\T\right)\right)\xrightarrow{\ \DK_{d+1}(\mathrm{ev})\ }\DK_{d+1}(A_\T)\cong\T,
\end{split}
\end{equation}
and the presentation map $\varpi_{\Ss}$ is the adjoint of the pairing
\begin{equation}\label{eq:presentation-pairing-varpi}
\begin{split}
    &\Hres(\Ss,\T)\times\Ss\cong\DK_{d+1-\ell}\iHom^\bullet(P_{\Ss},A_\T)\times\DK_\ell(P_{\Ss})\\
    &\qquad\xrightarrow{\ \mathrm{AW}\ }\DK_{d+1}\left(\iHom^\bullet(P_{\Ss},A_\T)\otimes P_{\Ss}\right)\xrightarrow{\ \DK_{d+1}(\mathrm{ev})\ }\DK_{d+1}(A_\T)\cong\T,
\end{split}
\end{equation}
with the two evaluations of Appendix~\ref{app:dk-conventions}. Since $\mathrm{AW}$ is bilinear and $u$ is pointed, both pairings send the wedge to the basepoint, so they factor through the smash product, and their adjoints land in the pointed mapping objects. They are natural in maps of presentations.

\paragraph{The chain counit.} Let $\Y$ be the stack $\DK_r(C)$, presented by the simplicial abelian presheaf $\DK((\tau^{\le r}C)[r])$. The counit of the free--forgetful adjunction is the map of simplicial abelian presheaves $\Z\Y/\Z*\to\Y$ that sends a formal sum of simplices to their sum in the group of simplices. Its normalization, composed with the Dold--Kan isomorphism $N\circ\DK\cong\mathrm{id}$, is a chain map
\begin{equation}\label{eq:chain-counit}
    \varepsilon:\widetilde\Z_\bullet(\Y)\longrightarrow(\tau^{\le r}C)[r]
\end{equation}
of degree $0$ between complexes in cochain degrees $\le0$. Since $\DK_0((\tau^{\le r}C)[r])=\DK_r(C)=\Y$, the triangle identities for the free--forgetful adjunction and the Dold--Kan equivalence give $\DK_0(\varepsilon)\circ u=\mathrm{id}_\Y$ as maps of simplicial presheaves, and not only up to homotopy.

\subsection{Hom sheaves}\label{app:dk-hom-sheaves}
The Hom complexes built from $A_n$, $\UUf$ and $\UU$ have the following Hom sheaves as their components.
\begin{lemma}[Hom sheaves]\label{lem:hom-sheaves}
There are isomorphisms of sheaves on $\CartSp$
\begin{enumerate}[label=(\roman*),nosep]
    \item $\iHom(\Z,B)\cong B$ for every sheaf $B$,
    \item $\iHom(\R,\Omega^k)\cong\Omega^k\oplus\Omega^{k-1}$, via $(\beta,\alpha)\mapsto(f\mapsto f\beta+df\wedge\alpha)$, and in particular $\iHom(\R,\R)\cong\Omega^0$ acting by multiplication,
    \item $\iHom(\R,\Z)=0$,
    \item $\iHom(\Omega^1_{\mathrm{cl}},\Omega^k)\cong\Omega^{k-1}$, via $\gamma\mapsto(\omega\mapsto\omega\wedge\gamma)$,
    \item $\iHom(\Omega^1_{\mathrm{cl}},\R)=\iHom(\Omega^1_{\mathrm{cl}},\Z)=0$.
\end{enumerate}
\end{lemma}
\begin{proof}
A section of $\iHom(F,B)$ over $U$ is a morphism $F|_U\to B|_U$ of sheaves of abelian groups on $\CartSp_{/U}$. Part (i) is the Yoneda lemma, since $\Z|_U$ is free on the terminal object.
For (ii) and (iii), $\R|_U$ is represented as a sheaf of sets by $U\times\R\to U$, so a morphism $\R|_U\to B|_U$ of sheaves of sets is an element $\omega\in B(U\times\R)$, with $\varphi_V(f)=(\pi,f)^*\omega$. It is additive if and only if $\mu^*\omega=\mathrm{pr}_1^*\omega+\mathrm{pr}_2^*\omega$ in $B(U\times\R^2)$, with $\mu(u,s,t)=(u,s+t)$. For $B=\Z$, this reads $n=2n$. For $B=\Omega^k$, write $\omega=\omega_0+dt\wedge\omega_1$ with $\omega_0,\omega_1$ free of $dt$. The identity says that $\omega_1$ is independent of $t$ and that $\omega_0$ is smooth and additive in $t$, so $\omega_0=t\beta$ and $\omega_1=\alpha$ with $(\beta,\alpha)\in\Omega^k(U)\oplus\Omega^{k-1}(U)$, and $\varphi_V(f)=f\beta+df\wedge\alpha$.
For (iv) and (v), the sequence $0\to\R^\delta\to\R\xrightarrow{d}\Omega^1_{\mathrm{cl}}\to0$ is exact on every Cartesian space by the Poincar\'e lemma, hence exact as a sequence of sheaves. Since $\iHom(-,B)$ is left exact, $\iHom(\Omega^1_{\mathrm{cl}},B)$ is the kernel of the restriction $\iHom(\R,B)\to\iHom(\R^\delta,B)$, that is, the subsheaf of maps vanishing on constants. By (ii) and (iii), this means $\beta=0$ for $B=\Omega^k$, and it gives zero for $B=\R$ and $B=\Z$.
\end{proof}

\subsection{The flat circle}\label{app:dk-flat-circle}
Let $E_n:=\iHom^\bullet(\UUf,A_n)$ be the Hom complex from the flat circle complex $\UUf$ to the additive Deligne complex $A_n$. By Lemma~\ref{lem:hom-sheaves}, a degree-$m$ element has three components, one for each term $(\UUf)^j$:
\begin{itemize}[nosep]
    \item $j=0$: $A\in A^m$,
    \item $j=1$: $(\beta,\alpha)\in\iHom(\R,A^{m+1})$, which is $0$ for $m=-1$, $\beta\in\Omega^0$ for $m=0$, $(\beta,\alpha)\in\Omega^m\oplus\Omega^{m-1}$ for $1\le m\le n$, and absent for $m\ge n+1$,
    \item $j=2$: $\gamma\in\iHom(\Omega^1_{\mathrm{cl}},A^{m+2})\cong\Omega^m$ for $0\le m\le n-1$, and $0$ otherwise.
\end{itemize}
Hence $E_n^m=0$ for $m<0$ and $m>n+1$, $E_n^0=\Z\oplus\Omega^0\oplus\Omega^0$, $E_n^m=A^m\oplus(\Omega^m\oplus\Omega^{m-1})\oplus\Omega^m$ for $1\le m\le n-1$, $E_n^n=A^n\oplus(\Omega^n\oplus\Omega^{n-1})$, and $E_n^{n+1}=\Omega^n$. We write elements as $(A;\beta,\alpha;\gamma)$.

\begin{lemma}[Differential of $E_n$]\label{lem:flat-circle-differential}
The differential of $E_n$ is
\begin{equation}\label{eq:flat-circle-differential}
    D(A;\beta,\alpha;\gamma)=\left(dA-(-1)^m\beta;\ d\beta,\ \beta-d\alpha-(-1)^m\gamma;\ -d\gamma\right),
\end{equation}
where any component whose slot is absent in $E_n^{m+1}$ is dropped, and for $m=0$, $dA$ is the image of $A$ under the inclusion $\Z\hookrightarrow\R$.
\end{lemma}
\begin{proof}
Evaluate $Df=d_Af-(-1)^mf\,d_{\UUf}$ on each $(\UUf)^j$. On $(\UUf)^0$, $d_{\UUf}(1)=1\in\R$ and $f(1)=\beta$, which gives $dA-(-1)^m\beta$. On $(\UUf)^1$, for $g\in\R$ one has $d(g\beta+dg\wedge\alpha)=g\,d\beta+dg\wedge(\beta-d\alpha)$, while the $\gamma$-component contributes $dg\wedge\gamma$. This gives $(d\beta,\ \beta-d\alpha-(-1)^m\gamma)$. On $(\UUf)^2$, for $\omega$ closed, $d(\omega\wedge\gamma)=-\omega\wedge d\gamma$, which gives $-d\gamma$.
\end{proof}

\begin{proof}[Proof of Proposition~\ref{prop:resolved-duals}(1)]
We first let $n\ge2$.

\textit{Degree $0$.} An element $(A;\beta;\gamma)\in E_n^0$ is a cocycle if and only if $A=\beta$ as functions, $d\beta=0$, $\beta=\gamma$ and $d\gamma=0$. Hence $A=\beta=\gamma\in\Z$, and the cocycles form the constant sheaf $\Z$, generated by $\iota=(1;1;1)$. Since $E_n^{-1}=0$, $H^0(E_n)\cong\Z$.

\textit{Degrees $1\le m\le n$.} Let $f=(A;\beta,\alpha;\gamma)\in E_n^m$ be a cocycle, with no $\gamma$ if $m=n$. The first component of $Df=0$ gives $\beta=(-1)^mdA$. Set
\begin{equation}
    \psi:=\left(0;\ (-1)^mA,\ 0;\ (-1)^m\alpha-A\right)\in E_n^{m-1},
\end{equation}
where for $m=1$ the $\alpha$-slot of $E_n^0$ is absent and set to zero. The slots match, since $A\in A^m$, and $\alpha$ and the new $\gamma$-component are in $\Omega^{m-1}$, the latter existing because $m\le n$. By \eqref{eq:flat-circle-differential}, the components of $D\psi$ are $A$, then $(-1)^mdA=\beta$, then $(-1)^mA-(-1)^{m-1}((-1)^m\alpha-A)=\alpha$, and, when present, $dA-(-1)^md\alpha$. The last cocycle condition gives $\gamma=(-1)^m(\beta-d\alpha)=dA-(-1)^md\alpha$. Hence $f=D\psi$.

\textit{Degree $n+1$.} Every $A\in E_n^{n+1}=\Omega^n$ equals $D\left(0;(-1)^{n+1}A,0\right)$.

\textit{The case $n=1$.} Here, $E_1^0=\Z\oplus\Omega^0\oplus\Omega^0$, and $E_1^1=\R\oplus(\Omega^1\oplus\Omega^0)$ has no $\gamma$-slot, so the condition $d\gamma=0$ is absent in degree $0$. The only middle degree is $m=n=1$, where $f=(A;\beta,\alpha)$ and $\psi=(0;-A;-\alpha-A)$, with last entry in the $\gamma$-slot of $E_1^0$. Degree $2$ is as above.

The primitives are given by universal formulas, hence are natural in $U$, and $\Z[0]\to E_n$, $1\mapsto\iota$, is a quasi-isomorphism of complexes of sheaves for every $n\ge1$.
\end{proof}

\subsection{Level shift, torsion and perfectness}\label{app:dk-resolved}
We prove parts (2)--(4) of Proposition~\ref{prop:resolved-duals}, using part (1).
\begin{proof}[Proof of Proposition~\ref{prop:resolved-duals}(2)--(4)]
For the first claim of (2), the inclusion $[\Z\hookrightarrow\R^\delta]\subset\UUf$ is a quasi-isomorphism on every $U\in\mathrm{ob}\,\CartSp$, since $H^2(\UUf(U))=\Omega^1_{\mathrm{cl}}(U)/d\Omega^0(U)=0$ by the Poincar\'e lemma. For $k\ge1$, $\tau^{\le k+1}\UUf=\UUf$, while for $k=0$, $\tau^{\le1}\UUf=[\Z\hookrightarrow\R^\delta]$ itself. In both cases, $\DK_{k+1}(\UUf)\cong\DK_{k+1}([\Z\hookrightarrow\R^\delta])\cong\flat\B^kU(1)$, as constant presheaves on $\CartSp$ are sheaves.

With $\ell=k+1$ and $\T=\DK_{d+1}(A_d)$, Definition~\ref{def:resolved-dual} and part (1) give
\begin{equation}
    \Hres(\flat\B^kU(1),\Bnab{d})=\DK_{d-k}\,E_d\cong\DK_{d-k}(\Z[0])=\B^{d-k}\Z.
\end{equation}

For the level shift in (2), if $H^j(P_{\Ss})=0$ for $j>\ell$, then $P_{\Ss}$ at level $\ell+k$ presents $\B^k\Ss$, and $\Hres(\B^k\Ss,\T)\cong\Omega^k\Hres(\Ss,\T)$ (Appendix~\ref{app:dk-conventions}).

For (3), let $P_T=[\Z^a\xrightarrow{M}\Z^b]$ in degrees $0,1$ be a free resolution of $T[-1]$. At level $k+1$ it has $\pi_k=H^1(P_T)=T$, constant in $U$, and no other homotopy, so it presents $\B^k\Disc T$. Since $P_T$ is bounded with terms finite sums of $\Z$, $\iHom^\bullet(P_T,A_d)$ computes the derived dual, which is $\B^{d-k}\Disc\Hom(T,U(1))$ by Proposition~\ref{prop:derived-pointwise}(1).

For (4), the product is finite. By (2) with $k=d-n$ and (3) with $T=\widehat{T_n}$ and $\Hom(\widehat{T_n},U(1))\cong T_n$, the factors of the dual are $\B^n\Z^{r_n}$ and $\B^n\Disc T_n$.

The pairing is perfect on the free factors. Indeed, $\iota:\UUf\otimes\Z\to A_d$ has transpose $\Z\to E_d$, $1\mapsto\iota$, a quasi-isomorphism by (1). Its other transpose is $\iota:\UUf\to\iHom^\bullet(\Z[0],A_d)=A_d$, which at levels $k+1$ on both sides induces $\DK_{k+1}(\UUf)\to\DK_{k+1}(A_d)$. Now $\pi_j\DK_{k+1}(A_d)=H^{k+1-j}(A_d)$ is the constant sheaf $\R/\Z$ for $j=k$ and zero otherwise, provided $k+1-j\neq d+1$ for all $j\ge0$, that is, $k\le d-1$. In that range $\iota$ is the identity on $H^1=\R/\Z$, so this transpose is an equivalence. Since $n\ge1$ forces $k=d-n\le d-1$, this covers every free factor. For $k=d$, which would come from $n=0$, the curvature term $\Omega^d/d\Omega^{d-1}$ would enter.

On the torsion factors, perfectness is Pontryagin duality for finite abelian groups, via (3). Hence $\Ss$ is the resolved dual of $\Hres(\Ss,\Bnab{d})$.
\end{proof}

\subsection{Free and torsion blocks}\label{app:dk-blocks}
With the resolved duals at hand, we construct resolved structure maps on discrete charges explicitly, and show that the homotopy of the resulting magnetic map does not depend on the chain-level lift. Throughout, $\T=\Bnab{d}$ and $\mathsf{Y}$ is a pointed connected Kan complex. Recall that a resolved structure map of $\Ss\cong\DK_\ell(P_{\Ss})$ on the charges $\Disc\mathsf{Y}$ is a chain map $i:P_{\Ss}\to\widetilde C^\bullet(\mathsf{Y};A_d)[d+1-\ell]$, which presents the structure map $\chi_{\Disc\mathsf{Y}}\circ\DK_\ell(i):\Ss\to[\Disc\mathsf{Y},\T]_*$ (Definition~\ref{def:resolved-coupling} and Lemma~\ref{lem:cochain-model}). Its transpose $i^t:\widetilde C_\bullet\to\iHom^\bullet(P_{\Ss},A_d)[d+1-\ell]$ defines the resolved magnetic map.

The blocks lift the structure maps of the factorization theorem to chain level. If $H_n(\mathsf{Y})$ is finitely generated, the factorization theorem gives a factor $\B^{d-n}\Disc\widehat{H_n(\mathsf{Y})}$ of $[\Disc\mathsf{Y},\T]_*$, non-canonically, whose structure map evaluates characters on homology classes of degree $n$. A choice of isomorphism $H_n(\mathsf{Y})\cong\Z^r\oplus\bigoplus_i\Z/e_i\Z$ splits this factor further into $r$ flat circles $\B^{d-n}\flat U(1)$ and the finite factors $\B^{d-n}\Disc\mu_{e_i}$, with $\mu_e:=\Hom(\Z/e\Z,U(1))$. We present the flat circles by $\UUf$ and the finite factors by $\left[\Z\xrightarrow{e_i}\Z\right]$, as in Definition~\ref{def:resolved-dual}(i) and (ii). By Proposition~\ref{prop:resolved-duals}(3), the resolved dual of a finite factor agrees with the derived dual, so it does not depend on this choice of resolution. On the side of the charges, $H_n(\mathsf{Y})[n]$ is resolved by the corresponding sum of $\Z[n]$ and $\left[\Z\xrightarrow{e_i}\Z\right][n]$. Below, we fix $n\ge1$, write $\Z\langle z\rangle$ for the constant free sheaf on a generator $z$, and construct the \textit{free} and \textit{torsion blocks} for a chain complex $F$ resolving a single summand of $H_n(\mathsf{Y})[n]$, presenting character evaluation on a free or cyclic generator. In Proposition~\ref{prop:ungauging-pontryagin} and Lemma~\ref{lem:hurewicz-structure-map}, these blocks are pulled back along a chain map $\widetilde C_\bullet\to F$.

\paragraph{Free block.} Let $F=\Z\langle z\rangle$ with $z$ a cycle in homological degree $n$, and let $\UUf$ sit at level $d-n+1$, so that it presents $\B^{d-n}\flat U(1)$ and $d+1-\ell=n$. The free block $i_z:\UUf\to\iHom^\bullet(F,A_d)[n]$ is the transpose of the map $i_z^t:F\to\iHom^\bullet(\UUf,A_d)[n]$, $i_z^t(z)=\iota$, which sends $z$ to the inclusion $\iota:\UUf\hookrightarrow A_d$, the generator of $H^0\iHom^\bullet(\UUf,A_d)\cong\Z$ (Proposition~\ref{prop:resolved-duals}(1)). With the Koszul sign of the transpose (Appendix~\ref{app:dk-conventions}), $i_z(g)(z)=(-1)^{na}\iota(g)$ for $g\in (\UUf)^a$. Since $\partial z=0$, one has $(D\,i_z(g))(z)=(-1)^{na}\iota(dg)$, so $(-1)^nD\,i_z(g)=i_z(dg)$ and $i_z$ is a chain map.

\paragraph{Torsion block.} Let $F=\left[\Z\langle x'\rangle\xrightarrow{e}\Z\langle x\rangle\right]$ with $x'$ in degree $n+1$, $x$ in degree $n$ and $\partial x'=ex$. Let $P=\left[\Z\langle y'\rangle\xrightarrow{e}\Z\langle y\rangle\right]$ in cochain degrees $0,1$ at level $d-n+1$. It presents $\B^{d-n}\Disc\mu_e$, with $y$ corresponding to the generator $\xi$ of $\mu_e$ given by $\xi(x)=1/e\bmod\Z$. Define $i_e:P\to\iHom^\bullet(F,A_d)[n]$ by
\begin{equation}
    i_e(y')(x)=(-1)^n\in A^0,\qquad i_e(y)(x)=\tfrac1e\in A^1,\qquad i_e(y)(x')=-(-1)^n\in A^0,
\end{equation}
with all other components zero. This lifts $\xi$ to chain level: $i_e(y)(x)=\frac1e\in\R=A^1$ is a real lift of $\xi(x)$, and since $\partial x'=ex$ and $e\cdot\frac1e=1$, this term alone is not a cocycle, which the integer entry $i_e(y)(x')\in A^0=\Z$ corrects. Likewise, $i_e(y')(x)\in A^0$ makes $i_e$ compatible with $d_Py'=ey$. Evaluating $D\,i_e$ on the generators gives
\begin{equation}
\begin{aligned}
    (D\,i_e(y'))(x)&=(-1)^n, & (D\,i_e(y'))(x')&=-e,\\
    (D\,i_e(y))(x)&=d\left(\tfrac1e\right)=0, & (D\,i_e(y))(x')&=-(-1)^n-(-1)^{n+1}e\cdot\tfrac1e=0.
\end{aligned}
\end{equation}
Hence $(-1)^nD\,i_e(y')=e\,i_e(y)=i_e(d_Py')$ and $D\,i_e(y)=0=i_e(d_Py)$, so $i_e$ is a chain map, and $i_e(y)$ represents the $U(1)$-cocycle $x\mapsto1/e$, that is, $\xi$. The transpose $i_e^t:F\to\iHom^\bullet(P,A_d)[n]$ sends $x$ to the degree-$0$ map
\begin{equation}
    i_e^t(x):\quad y'\longmapsto(-1)^n,\qquad y\longmapsto\tfrac{(-1)^n}{e},
\end{equation}
which is $(-1)^n$ times the cocycle representing evaluation $\xi\mapsto\xi(x)$ in $H^0\iHom^\bullet(P,A_d)\cong\Hom(\mu_e,\R/\Z)$ (Proposition~\ref{prop:resolved-duals}(3)).

\begin{lemma}[Independence of the chain-level lift]\label{lem:robust}
Let $1\le n\le d$, and let $P$ at level $d-n+1$ be $\UUf$, or bounded with terms finite sums of $\Z$ and $H^\bullet(P)=H^1(P)$ finite. Let $i,i'$ be resolved structure maps of $\DK_{d-n+1}(P)$ on $\Disc\mathsf{Y}$ inducing the same map $H^1(P)\to\widetilde H^n(\mathsf{Y};U(1))$ on homotopy sheaves. Then $H_n(i^t)=H_n(i'^t):\widetilde H_n(\mathsf{Y})\to H^0\iHom^\bullet(P,A_d)$.
\end{lemma}
\begin{proof}
For a cycle $\sigma$, $i^t(\sigma)$ is a degree-$0$ cocycle $P\to A_d$. The map $H^0\iHom^\bullet(P,A_d)\to\Hom(H^1P,H^1A_d)$ is injective. For $P=\UUf$, $H^0=\Z\langle\iota\rangle$ maps to multiplication by integers (Proposition~\ref{prop:resolved-duals}(1)). For $P$ torsion, it is the isomorphism $H^0\iHom^\bullet(P,A_d)\cong\Hom(H^1P,\R/\Z)$ given by Proposition~\ref{prop:resolved-duals}(3) and Proposition~\ref{prop:derived-pointwise}(1). The image of $[i^t(\sigma)]$ is $\theta\mapsto(-1)^n\langle i_*\theta,[\sigma]\rangle$, which depends only on $i_*$.
\end{proof}
For these presentations, $\iHom^\bullet(P,A_d)$ has cohomology only in degree $0$, so $H_n(i^t)$ is the only nonzero map that the resolved magnetic map induces on homotopy sheaves.

\subsection{The Beilinson--Deligne pairing}\label{app:dk-pairing}
The remaining subsections concern the differential charges of Section~\ref{ssec:differential}, which couple to $\theta$-angles through the Beilinson--Deligne product.
The Beilinson--Deligne product $A_p\otimes A_q\to A_{p+q+1}$ \cite{beilinsonHigherRegulatorsValues1985}, \cite[Equation 1-36 and Proposition 1.5.8]{Brylinski:1993}, for $q=0$ and $A_0=\UU$, is the map $\nu':A_{n-1}\otimes \UU\to A_n$ given, for $x\in A^a_{n-1}$ and $g\in \UU$, by
\begin{equation}
    \nu'(x\otimes g)=\begin{cases}x\,g, & a=0,\\ x\wedge dg, & a>0,\ g\in\R,\\ 0, & \text{otherwise,}\end{cases}
\end{equation}
and we set $\nu:=\nu'\circ(1\otimes q^{\flat}):A_{n-1}\otimes \UUf\to A_n$. Being the Deligne product, $\nu'$ is a chain map. The transpose of $\nu$ is the chain map $\nu^t:A_{n-1}\to E_n=\iHom^\bullet(\UUf,A_n)$ of degree $0$, $\nu^t(x)(g)=\nu(x\otimes g)$ (Appendix~\ref{app:dk-conventions}). We compare it with the composite chain map
\begin{equation}
    \iota\,p:A_{n-1}\xrightarrow{\ p\ }\Z[0]\xrightarrow{\ \iota\ }E_n
\end{equation}
of the projection $p$ onto the degree-$0$ term and the quasi-isomorphism $1\mapsto\iota$ of Proposition~\ref{prop:resolved-duals}(1), denoted by the same letter as the inclusion $\iota:\UUf\hookrightarrow A_n$. For $x\in A^a_{n-1}$, in the slots $(A;\beta,\alpha;\gamma)$ of $E_n$ (Appendix~\ref{app:dk-flat-circle}), with components in absent slots dropped, one finds
\begin{equation}
    \nu^t(x)=\begin{cases}(x;\ x;\ 0), & a=0,\\ (0;\ 0,(-1)^{a-1}x;\ 0), & a\ge1,\end{cases}\qquad
    \iota\,p(x)=\begin{cases}(x;x;x), & a=0,\\ 0, & a\ge1,\end{cases}
\end{equation}
using $x\wedge dg=(-1)^{a-1}dg\wedge x$ for $a\ge1$.

\begin{proposition}[Homotopy between $\nu^t$ and the underlying class]\label{prop:bd-homotopy}
Let $n\ge1$, and let $h(x):=(0;0,0;-x)\in E_n^{a-1}$ for $x\in A^a_{n-1}$ with $a\ge1$, and $h=0$ on $A^0_{n-1}$. Then $Dh+hd=\nu^t-\iota\,p$. Hence $\nu^t\cong\iota\circ p$.
\end{proposition}
\begin{proof}
Since $A_{n-1}$ sits in degrees $\le n$, the $\gamma$-slot of $E_n^{a-1}$ exists for every $a\ge1$, also for $n=1$, so $h$ is well defined. For $a=0$, $(Dh+hd)(x)=h(x)$ with $x$ viewed in $A^1=\R$, which is $(0;0;-x)=(x;x;0)-(x;x;x)$. For $1\le a\le n$, \eqref{eq:flat-circle-differential} gives $D(0;0,0;-x)=(0;\ 0,(-1)^{a-1}x;\ dx)$, with the last component dropped for $a=n$. Next, $h(dx)=(0;0,0;-dx)$ for $a<n$ and $0$ for $a=n$. The sum is $(0;0,(-1)^{a-1}x;0)=\nu^t(x)$. Applying $\DK_n$, $\DK_n(\iota\circ p)=\DK_n(\iota)\circ I$, where $\DK_n(\iota):\B^n\Z\to\Hres(\flat U(1),\Bnab{n})$ is the equivalence of Proposition~\ref{prop:resolved-duals}(1) and~(2).
\end{proof}

\begin{lemma}[The underlying-class map as a continuous refinement]\label{lem:I-refinement}
For $n\ge1$, the fiber sequence $\B^{n-1}_\nabla\R\to\B^{n-1}_\nabla U(1)\xrightarrow{I}\B^n\Z$ exhibits $I$ as a $\B^{n-1}_\nabla\R$-principal bundle. Moreover, $\B^{n-1}_\nabla\R$ is $\shape$-contractible but not contractible, and $\shape I$ is an equivalence.
\end{lemma}
\begin{proof}
The sequence is induced by the short exact sequence of complexes $0\to[\R\to\Omega^1\to\cdots\to\Omega^{n-1}]\to A_{n-1}\xrightarrow{p}\Z[0]\to0$. As a fiber sequence of abelian group objects, it exhibits $\B^n\Z\cong\B^{n-1}_\nabla U(1)\dslash\B^{n-1}_\nabla\R$ \cite[Definition 3.4 and Proposition 3.8]{Nikolaus:2014pb}.
The stack $\B^{n-1}_\nabla\R$ is presented at level $n$ by the kernel $K$ of $p$, so it is the colimit over $\Delta^{\mathrm{op}}$ of the simplicial sheaf $\DK(K[n])$, whose terms are finite products of the sheaves $\R$ and $\Omega^k$. Scaling $\R\times\Omega^k\to\Omega^k$, $(t,\omega)\mapsto t\omega$, is an $\R$-parameterized homotopy of sheaves of sets from $0$ to the identity, and $\shape$ inverts the projection $\Omega^k\times\R\to\Omega^k$, since it preserves finite products and $\shape\R\cong*$. Hence every term is $\shape$-contractible, and since $\shape$ preserves colimits, $\shape\B^{n-1}_\nabla\R\cong*$. Since $\shape$ preserves homotopy quotients, $\shape\B^n\Z\cong\shape\B^{n-1}_\nabla U(1)\dslash\shape\B^{n-1}_\nabla\R\cong\shape\B^{n-1}_\nabla U(1)$, so $\shape I$ is an equivalence. The stack $\B^{n-1}_\nabla\R$ is not contractible, since $\pi_0\B^{n-1}_\nabla\R\cong\Omega^{n-1}/d\Omega^{n-2}\neq0$.
\end{proof}

\subsection{The smooth circle}\label{app:dk-smooth-circle}
For the smoothly varying $\theta$-angles, the flat circle complex is replaced by the smooth circle complex, and the computation of Appendix~\ref{app:dk-flat-circle} simplifies.
Let $E'_n:=\iHom^\bullet(\UU,A_n)$. Its elements are $(A;\beta,\alpha)$ with $A\in A^m$ and $(\beta,\alpha)\in\iHom(\R,A^{m+1})$, and its differential is $D(A;\beta,\alpha)=(dA-(-1)^m\beta;\ d\beta,\ \beta-d\alpha)$, with no $\gamma$-term since $d_{\UU}=0$ on $\R$. Explicitly, $E'^0_n=\Z\oplus\Omega^0$, $E'^m_n=A^m\oplus\Omega^m\oplus\Omega^{m-1}$ for $1\le m\le n$, and $E'^{n+1}_n=\Omega^n$.

\begin{lemma}[Cohomology of $E'_n$]\label{lem:smooth-circle}
On contractible $U$:
\begin{enumerate}[label=(\roman*),nosep]
    \item For $n\ge2$, $H^1(E'_n)\cong\R/\Z$ (constants), represented by $(A;\beta,\alpha)\mapsto A+\alpha$, and $H^n(E'_n)\cong\Omega^{n-1}/d\Omega^{n-2}$, via $(-1)^nA-\alpha$, and all other cohomology vanishes.
    \item For $n=1$, $H^1(E'_1)\cong\Cinf(U)/\Z$, the smooth circle, via $A+\alpha$, and all other cohomology vanishes.
\end{enumerate}
\end{lemma}
\begin{proof}
In degree $0$, cocycles satisfy $A=\beta$ and $\beta=0$, so $H^0=0$. For $m=1<n$, the cocycle conditions are $\beta=-dA$ and $\beta=d\alpha$, so $A+\alpha$ is a constant. Coboundaries are $D(A_0;\beta_0)=(A_0-\beta_0;\ d\beta_0,\ \beta_0)$, for which $A+\alpha=A_0\in\Z$, and a cocycle with $A+\alpha=k\in\Z$ is $D(k;\alpha)$. For $2\le m\le n-1$, the conditions $dA=(-1)^m\beta=(-1)^md\alpha$ make $A-(-1)^m\alpha$ a closed $(m-1)$-form with $m-1\ge1$, hence exact, say $dA_0$, and then $(A;\beta,\alpha)=D(A_0;\alpha,0)$. For $m=n\ge2$, the only condition is $\beta=(-1)^ndA$, and coboundaries change $(-1)^nA-\alpha$ by $(-1)^ndA_0+d\alpha_0\in d\Omega^{n-2}$, with every value attained. A cocycle with $(-1)^nA-\alpha=d\alpha_0$ is $D(0;(-1)^nA,\alpha_0)$. In degree $n+1$, every element is $D(0;(-1)^{n+1}A,0)$. For $n=1$, the degree-$1$ cocycle condition is only $\beta=-dA$, and the coboundaries are exactly the elements with $A+\alpha\in\Z$, so $H^1=\Cinf(U)/\Z$.
\end{proof}

\begin{proposition}[Resolved dual of the smooth circle]\label{prop:smooth-circle-dual}
For $n\ge1$, the transpose $\nu'^t:A_{n-1}\to E'_n$, $\nu'^t(x)=(x;x)$ for $a=0$ and $(0;0,(-1)^{a-1}x)$ for $a\ge1$, is a quasi-isomorphism. Hence $\Hres(U(1),\Bnab{n})=\DK_n(E'_n)\cong\B^{n-1}_\nabla U(1)$, with $U(1)=\DK_1(\UU)$ the smooth circle, and $(q^{\flat})^*\circ\nu'^t=\nu^t$.
\end{proposition}
\begin{proof}
On contractible $U$, $A_{n-1}$ has $H^1=\R/\Z$ and $H^n=\Omega^{n-1}/d\Omega^{n-2}$ for $n\ge2$, and $H^1=\Cinf(U)/\Z$ for $n=1$, represented by elements $x$ of degree $1$ and $n$ respectively. By Lemma~\ref{lem:smooth-circle}, on $H^1$ one has $x\mapsto(0;0,x)$ with invariant $A+\alpha=x$, and on $H^n$ one has $x\mapsto(0;0,(-1)^{n-1}x)$ with invariant $(-1)^nA-\alpha=(-1)^nx$. Both are isomorphisms, and all other cohomology vanishes on both sides. The identity $(q^{\flat})^*\circ\nu'^t=\nu^t$ holds by definition of $\nu$. Combined with Proposition~\ref{prop:bd-homotopy}, restriction of duals along $\flat U(1)\to U(1)$ is $I$.
\end{proof}

\bibliographystyle{utphys}
\bibliography{draft}

\end{document}